\documentclass[a4paper,11pt]{amsart}
\usepackage[T1]{fontenc}
\usepackage{lmodern,amsmath,amssymb,amsthm,mathtools}
\usepackage[margin=28mm]{geometry}
\usepackage{microtype,booktabs,array,graphicx}
\usepackage[hidelinks,pdfusetitle]{hyperref}
\makeatletter
\newcommand{\introsubsection}{\@startsection{subsection}{2}%
  \z@{.5\linespacing\@plus.7\linespacing}{.3\linespacing}%
  {\normalfont\bfseries}}
\renewcommand{\paragraph}{\@startsection{paragraph}{4}%
  \z@\z@{-\fontdimen2\font}{\normalfont\bfseries}}
\makeatother
\numberwithin{equation}{section}
\theoremstyle{plain}
\newtheorem{theorem}{Theorem}[section]
\newtheorem{proposition}[theorem]{Proposition}
\newtheorem{lemma}[theorem]{Lemma}
\newtheorem{corollary}[theorem]{Corollary}
\theoremstyle{definition}
\newtheorem{remark}[theorem]{Remark}
\newcommand{\R}{\mathbb R}
\newcommand{\C}{\mathbb C}
\newcommand{\D}{\mathbb D}
\newcommand{\Hcl}{H_0^2}
\newcommand{\dd}{\,\mathrm d}
\newcommand{\trspec}{\sigma_{\mathrm{tr}}}
\newcommand{\CompRepo}{https://github.com/MColbrook/transmission-shape-optimisation}
\newcommand{\CompTag}{v1.0.0}
\edef\CompRelease{\CompRepo/releases/tag/\CompTag}
\newcommand{\CompFile}[2]{\href{\CompRepo/blob/\CompTag/#1}{#2}}
\newcommand{\CompSupplement}{\CompFile{mathematical_supplement.pdf}{mathematical supplement}}
\DeclareMathOperator{\Rea}{Re}

\DeclareMathOperator{\cof}{cof}

\DeclareMathOperator{\dist}{dist}

\title[Shape optimisation of transmission eigenvalues]
{Shape optimisation of the\\least-modulus transmission eigenvalue}
\author[Matthew J. Colbrook]{Matthew J. Colbrook\textsuperscript{*}}
\address[Matthew J. Colbrook]{Centre for Mathematical Sciences,
  University of Cambridge, Wilberforce Road, Cambridge CB3 0WA,
  United Kingdom}
\email{m.colbrook@damtp.cam.ac.uk}
\thanks{\textsuperscript{*}Corresponding author.}
\author{Catherine Drysdale}
\address[Catherine Drysdale]{School of Mathematical Sciences,
  Lancaster University, Fylde College, Bailrigg, Lancaster LA1 4YF,
  United Kingdom}
\email{c.drysdale@lancaster.ac.uk}
\hypersetup{pdfauthor={Matthew J. Colbrook and Catherine Drysdale}}
\date{22 November 2026}

\begin{document}
\raggedbottom
\begin{abstract}
We study the minimisation of the least modulus of the interior transmission spectrum over bounded planar open sets of prescribed area at contrast \(n>1\). At the radial resonance \(N=j_{0,2}^2/j_{0,1}^2\), where \(j_{0,k}\) is the \(k\)-th positive zero of \(J_0\), equal-area ellipses arbitrarily close to the disk have smaller least modulus. This disproves Kleefeld’s conjecture that the disk is optimal for all \(n>1\). Above resonance, the disk minimises exactly when \(n\ge n_{\mathrm c}\) and is the unique minimiser up to translation for \(n>n_{\mathrm c}\). This threshold is independent of area. We certify that one explicit competitor beats the disk throughout \(n\in[5.18,5.281738]\), and hence \(n_{\mathrm c}>5.281738\).

The disk is a strict local minimiser up to translation for \(n>1\) with \(n\ne N\), and for the clamped pencil at \(n=1\). For centred equal-area \(C^{2,\vartheta}\) graphs with \(0<\vartheta<1\), the stability radius is of order \(|n-N|^{1/3}\) on both sides of resonance. On the disk, a nonreal conjugate pair attains the least modulus for \(1\le n<N\), and a positive real eigenvalue attains it for \(n>N\). For \(n\ne N\) close to \(N\), the least modulus along small equal-area ellipse deformations rises to a maximum where an inversion-odd mode attains it, then falls below the disk value.

Above resonance, the disk minimises the first positive real eigenvalue exactly when \(n\ge n_{\mathrm{c,R}}\), where \(N<n_{\mathrm{c,R}}\le n_{\mathrm c}\). In this range, the disk gives the sharp lower bound on positive nonscattering wavenumbers for homogeneous Lipschitz inclusions of prescribed area with connected exterior. A sharp free-boundary trace estimate shows that disk optimality for the first positive real eigenvalue persists as the contrast increases. The real variational comparison also gives a lower bound on the second clamped-plate eigenvalue. Together with a bound on the first, this gives the product bound that lets us follow nonreal competitors back to the real threshold and prove the transition for the least modulus.
\end{abstract}

\maketitle

\section{Introduction}
\label{sec:status}

Inverse scattering problems involve recovering the shape and material parameters of an inclusion from measurements of scattered waves. Such data can be related to the internal spectral problem in the inclusion via transmission eigenvalues \cite{CCH2023}. For the non-absorbing case, \cite[Theorem~3.2]{CCH2010} provides conditions ensuring that a regularised far-field indicator becomes unbounded at real
transmission frequencies. Applications include estimating
the refractive index \cite{CCM2007} and detecting cavities in
dielectric materials \cite{CCC2008}.

What wavenumbers can be ruled out using only area and material contrast? Lower bound estimates of a transmission eigenvalue in terms of just area and contrast allow for ruling out an inclusion before knowing its shape. For the first Dirichlet eigenvalue, the Faber--Krahn inequality shows that the disk is optimal for fixed area \cite{BDV2015}. We examine the question of how close to zero a transmission eigenvalue can be. For the resonance of the first two radial Dirichlet wavenumbers, equal area ellipses arbitrarily close to the disk can beat the disk. Above resonance, there is a threshold at which the disk becomes globally optimal again.

Let \(\Omega\) be any bounded planar open set of area \(A>0\),
let \(k\) be the exterior wavenumber and let the contrast
\(n>1\) be the ratio of the squared interior and exterior wavenumbers.
Set \(\lambda=k^2\), and let \(\Hcl(\Omega)\) be the closure of
\(C_c^\infty(\Omega)\) in \(H^2(\Omega)\).

A nonzero \(\lambda\in\C\) belongs to the
transmission spectrum \(\trspec(\Omega,n)\) if there are
\(v,w\in L^2(\Omega)\), not both zero, satisfying
\begin{equation}\label{eq:transmission}
 \Delta w+n\lambda w=0,\qquad \Delta v+\lambda v=0,\qquad
 w-v\in\Hcl(\Omega).
\end{equation}
In this case, the equations are considered in the sense of distributions. The boundary conditions link two Helmholtz equations together, while solving for \(w\) and \(v\) leads to a quadratic problem for \(w-v\). The smallest eigenvalue, even on the disk, may not be real \cite{PK2024}, so we compare their moduli. Define
\[
 \rho(\Omega,n)=\min_{\lambda\in\trspec(\Omega,n)}|\lambda|,
 \qquad
 m_A(n)=\inf_{\substack{\Omega\text{ bounded, smooth, and open}\\|\Omega|=A}}
             \rho(\Omega,n).
\]
We allow disconnected sets in the infimum. Let \(B_A\) be the centred
disk of area \(A\) and denote the unit disk by \(\D=D=B_\pi\).

\subsection{The global transition}
Kleefeld conjectured that the disk minimises the least modulus at
prescribed area for every \(n>1\) \cite[Section~1.3]{Kleefeld}.
Let \(j_{m,k}\) be the \(k\)-th positive zero of the Bessel function
\(J_m\) of the first kind. Define
\begin{equation}\label{eq:resonance}
 \alpha=j_{0,1}^2,\qquad \beta=j_{1,1}^2,\qquad \zeta=j_{0,2}^2,\qquad
 N=\frac{\zeta}{\alpha}=5.2689404316\ldots .
\end{equation}
At \(n=N\) and \(\lambda=\alpha\), the exterior and interior
wavenumbers are the first and second radial Dirichlet wavenumbers
of the unit disk, respectively. We call \(N\) the resonant contrast.

\begin{theorem}[A single transition above resonance]
\label{thm:st-full-transition}
There is a finite contrast \(n_{\mathrm c}>5.281738\), independent of
\(A\), such that for every \(A>0\) and \(n>N\),
\[
 m_A(n)=\rho(B_A,n) \quad\Longleftrightarrow\quad n\ge n_{\mathrm c}.
\]
The infimum is the same over all bounded open sets of area \(A\).
For \(n>n_{\mathrm c}\), only translates of \(B_A\) attain it.
\end{theorem}

The lower estimate for \(n_{\mathrm c}\) is obtained from a single explicit competitor which outperforms the disk on an interval around \(N\) (Theorem~\ref{main:local-global}). For \(N < n < n_{\mathrm c}\), the disk is a strict local minimiser (Theorem~\ref{main:local}).

Above resonance, a positive real eigenvalue attains the least modulus on the disk. How can a comparison between real eigenvalues help us when a nonreal eigenvalue on another domain lies closer to zero? Once the disk minimises the first positive real eigenvalue, the real variational inequality gives a lower bound on the second clamped-plate eigenvalue of the competing domain. The plate bounds ensure that the competing nonreal eigenvalue is simple. After a common rescaling, its modulus decreases as we lower the contrast, while the disk’s increases. We can follow the eigenvalue on the same domain back to the real threshold. Between resonance and that threshold, the real problem already gives a strict improvement. Thus the contrasts above resonance at which the disk can be beaten form a single interval.

\subsection{The sharp nonscattering bound}
For nonscattering we need the first positive real transmission
eigenvalue \(\lambda_{\mathrm R}(\Omega,n)\). Let \(M_A(n)\) be
its infimum over the same class of smooth open sets.
Section~\ref{sec:pencil} establishes existence of this eigenvalue
and of the least modulus for \(n>1\).
For existence and discreteness in more general media, see \cite{CGH}.

For Lipschitz domains the lower bound
\(k^2\ge\lambda_1^{\mathrm D}(\Omega)/n\) uses the first Dirichlet
eigenvalue of \(\Omega\) \cite[Proposition~2.2]{CV2026}.
Faber--Krahn then gives \(Ak^2\ge\pi\alpha/n\).
The comparison in \cite[Corollary~2.6]{CGH} uses first real
transmission values of inscribed and circumscribed balls.
We compare with the disk of area \(A\).

For \(n>N\), set \(\ell(n)=\lambda_{\mathrm R}(\D,n)\), which equals
\(\rho(\D,n)\) by Lemma~\ref{lem:disk-above-resonance}.
The real problem has its own threshold \(n_{\mathrm{c,R}}>N\)
(Theorem~\ref{thm:st-real-transition}). Since
\(\rho(\Omega,n)\le\lambda_{\mathrm R}(\Omega,n)\) and equality holds
on the disk for \(n>N\), we have \(n_{\mathrm{c,R}}\le n_{\mathrm c}\).
By the real transition, the exact relaxation in
Theorem~\ref{thm:real-attainment}, and dilation
(Proposition~\ref{prop:connected}), every positive real transmission
wavenumber \(k\) of a bounded open set \(\Omega\) of area \(A\) satisfies
\[
 Ak^2\ge A\lambda_{\mathrm R}(\Omega,n)\ge\pi\ell(n)
 \qquad(n\ge n_{\mathrm{c,R}}).
\]
The same bound holds for every positive real nonscattering
wavenumber of a bounded homogeneous Lipschitz inclusion with
connected exterior. If a nonzero entire incident wave gives zero
far field, Rellich's lemma and unique continuation show that the
total and incident fields agree throughout
\(\R^2\setminus\overline\Omega\) \cite[Section~1.4]{SS2021}.
Their difference has a locally \(L^2\) distributional Laplacian
and hence is locally \(H^2\) across the interface. The difference
vanishes outside \(\overline\Omega\), so the zero-extension
characterisation on Lipschitz sets gives a restriction in
\(H_0^2(\Omega)\). The restrictions of the incident and total fields
give \(v\) and \(w\) in \eqref{eq:transmission}, respectively.
The centred disk attains equality with incident wave \(J_0(k|x|)\),
the angular average of plane waves.

Cakoni and Levitin construct strictly convex noncircular inclusions
that also fail to scatter a radial incident wave
\cite[Theorem~1.2]{CL2026}. Their family bifurcates from the unit
disk with interior wavenumber \(j_{2,1}\) and contrast
\(n_*=5.29960195\ldots\).
Let \(k_\varepsilon,n_\varepsilon,\Omega_\varepsilon\) be the
wavenumber, contrast and domain on their branch, and let
\(k_*=\sqrt{\ell(n_*)}\). To compare at the same contrast, we
subtract the circular matching equation from their second-order
matching equation \cite[equation~(3.13)]{CL2026}. At order
\(\varepsilon^2\), the differences between the two interior and
the two exterior wavenumbers are in the ratio \(j_{2,1}/k_*\).
This gives
\[
 k_\varepsilon-\sqrt{\ell(n_\varepsilon)}
 =\tfrac14 k_*(j_{2,1}^2-1)\varepsilon^2+O(\varepsilon^4).
\]
Their mean-radius normalisation gives
\(|\Omega_\varepsilon|/\pi=1+\varepsilon^2/2+O(\varepsilon^4)\)
\cite[Proposition~1.4]{CL2026}. Thus
\[
 \frac{|\Omega_\varepsilon|k_\varepsilon^2}{\pi\ell(n_\varepsilon)}
 =1+\tfrac12j_{2,1}^2\varepsilon^2+O(\varepsilon^4).
\]
The wavenumber on this branch lies above that of the equal-area
disk for sufficiently small nonzero \(\varepsilon\).

The nonscattering bound can fail in the presence of a bounded cavity.
Fix \(n\ge n_{\mathrm{c,R}}\) and let \(r_0=j_{0,1}/\sqrt{n\ell(n)}\)
be the first nodal radius of the transmitted radial field on the
unit disk. Replace the annulus
\(r_0\le r\le r_0+\varepsilon<1\) by background, leaving a disk and
an outer annulus of material. For \(\lambda=k^2\), the radial
equation is \(Y'=A_qY\), where \(Y=(u,ru')^{\mathsf T}\)
and \(A_q(r,\lambda)=\left(\begin{smallmatrix}0&r^{-1}\\-q\lambda r&0\end{smallmatrix}\right)\),
with \(q=n\) in the material and \(q=1\) in the cavity. Start with the
regular radial solution \(u=J_0(\sqrt{n\lambda}\,r)\) for \(r<r_0\).
Let \(\Phi_q(b,a)\) take Cauchy data at \(a\) to the data at \(b\)
for fixed \(\lambda\) and \(q\). The modified data at \(1\) are
\(\Phi_n(1,r_0+\varepsilon)\Phi_1(r_0+\varepsilon,r_0)Y(r_0)\).
Their derivative at \(\varepsilon=0\) is
\(\Phi_n(1,r_0)(A_1-A_n)(r_0,\lambda)Y(r_0)\). This vanishes at
\(\lambda=\ell(n)\), since \(u(r_0)=0\) there.

The matching determinant with the incident \(J_0(\sqrt\lambda\,r)\)
reduces at \(\varepsilon=0\) to \(D_0(\lambda)\) in
\eqref{dh:determinant}, up to its sign. Its \(\lambda\)-derivative is
nonzero by Lemma~\ref{dh:disk-root}. The implicit function theorem
therefore gives \(k_\varepsilon^2=\ell(n)+O(\varepsilon^2)\).
The data at \(1\) are proportional, and both vectors have nonzero
limits as \(\varepsilon\downarrow0\). A bounded rescaling of the
regular solution therefore gives a total field that joins the
incident field outside the disk.
The area of the material is \(A_\varepsilon=\pi-2\pi r_0\varepsilon+
O(\varepsilon^2)\), so \(A_\varepsilon k_\varepsilon^2<\pi\ell(n)\)
for small \(\varepsilon>0\). At the inner edge of the cavity, the
total field tends to zero, while the incident field tends to
\(J_0(j_{0,1}/\sqrt n)>0\). Hence the fields differ in the cavity.

\subsection{Local stability and resonance}
An eigenvalue is active if its modulus equals \(\rho\).
At \(n=N\), Lemma~\ref{lem:disk} gives
\begin{equation}\label{eq:disk-value}
 \rho(\D,N)=\alpha=5.7831859629\ldots .
\end{equation}
For the local comparison, identify \(\R^2\) with \(\C\) and let \(z=x+iy\).
For a continuous real function \(h\) on \(\mathbb S^1\) with \(1+h>0\), define
the graph domain and the Fourier coefficients by
\[
 \Omega_h=\{re^{i\theta}:0\le r<1+h(\theta)\},\qquad
 \widehat h_m=\frac1{2\pi}\int_0^{2\pi}h(\theta)e^{-im\theta}\,d\theta.
\]
We use arc length on the circle, so the \(H^{1/2}\) norm is
\begin{equation}\label{main:half-norm}
 \|h\|_{H^{1/2}(\mathbb S^1)}^2
 =2\pi\sum_{m\in\mathbb Z}(1+|m|)|\widehat h_m|^2.
\end{equation}
We remove translations by requiring the centroid of \(\Omega_h\)
to be at the origin, that is, \(\int_{\Omega_h}z\dd x\dd y=0\).
At \(n=1\), \(\rho\) denotes the least modulus for the clamped pencil
\((\Delta+\lambda)^2\) on \(H_0^2(\Omega)\), with value \(+\infty\)
if the pencil has no characteristic value.

\begin{theorem}[Quantitative local stability]\label{main:local}
For each fixed $n\ge1$ with $n\ne N$ and each $0<\vartheta<1$,
there exist $\delta,c,C>0$ such that
every real $h\in C^{2,\vartheta}(\mathbb S^1)$ satisfying
\[
 \|h\|_{C^{2,\vartheta}}<\delta,\qquad
 |\Omega_h|=\pi,\qquad \int_{\Omega_h}z\,dx\,dy=0
\]
obeys
\begin{equation}\label{main:quantitative-stability}
 c\|h\|_{H^{1/2}}^2
 \le\rho(\Omega_h,n)-\rho(D,n)
 \le C\|h\|_{H^{1/2}}^2.
\end{equation}
For these graphs the least modulus is attained by one nonreal conjugate
pair if $1\le n<N$ and by one positive real eigenvalue if $n>N$.
Each of these eigenvalues is algebraically simple. In particular, the disk is
a strict local minimiser modulo translations.
At $n=N$ there are equal-area ellipses arbitrarily close to the disk
with strictly smaller least modulus.
\end{theorem}

A sufficiently small smooth deformation of the circle is a normal
graph and remains one after centring. For a disk of area $A$, dilation
by $R=\sqrt{A/\pi}$ multiplies the difference in
\eqref{main:quantitative-stability} by $R^{-2}=\pi/A$.

How large is the neighbourhood of stability as \(n\to N\)?
Fix \(0<\vartheta<1\). Let \(r_{\max}(n)\) be the supremum of
radii \(r\) for which
\(\rho(\Omega_h,n)\ge\rho(D,n)\) for every centred area-\(\pi\)
graph with \(\|h\|_{C^{2,\vartheta}}<r\).
Pieronek and Kleefeld describe the three radial branches meeting
at the disk resonance and identify two eigenfields of the first
angular sector at the same value \cite[Section~2]{PK2024}.
The active disk eigenvalues depart from this number by order \(|n-N|^{1/3}\). We keep all the five roots for the pencil reduction to find out which have the smallest modulus. The weighted quadratic form determines the behavior of the nonlinear remainder at this scale.

\begin{theorem}[Two-sided stability radius]
\label{main:two-sided-radius}\label{thm:uniform-resonance-stability}\label{gg:stability}
Fix \(0<\vartheta<1\). There are \(c_0,c_1,C_1,\delta_0>0\)
such that for \(0<|n-N|<\delta_0\) and \(\eta=|n-N|^{1/3}\),
every centred area-\(\pi\) graph satisfying
\(\|h\|_{C^{2,\vartheta}}\le c_0\eta\) obeys
\begin{equation}\label{eq:uniform-resonance-deficit}
 c_1 W_\eta(h)\le \rho(\Omega_h,n)-\rho(D,n)\le C_1 W_\eta(h),
 \qquad
 W_\eta(h)=\|h\|_{H^{1/2}}^2+\eta^{-1}\|h\|_{L^2(\mathbb S^1)}^2.
\end{equation}
In this neighbourhood a single simple positive real value attains
the least modulus if \(n>N\), and a simple nonreal conjugate pair
attains it if \(n<N\).
The largest stability radius satisfies
\(r_{\max}(n)\asymp |n-N|^{1/3}\) as \(n\to N\).
\end{theorem}

For the role of distinct norms in shape stability, see~\cite{DL}.
For the upper bound on the radius, deform the disk through the
equal-area ellipses
\begin{equation}\label{eq:ellipse-family}
 E_s=\operatorname{diag}(e^{-s/2},e^{s/2})\D.
\end{equation}
For \(n\) close to \(N\) on either side, the least modulus increases
with \(|s|\) to a unique maximum on a fixed interval \(0\le |s|<s_0\).
It then decreases through the disk value.
At the maximum the eigenvalues of the modes even and odd under
inversion \(z\mapsto -z\) have equal moduli. Above \(N\) the two
eigenvalues coincide on the positive real axis. Below \(N\) a nonreal
even conjugate pair and a positive real odd eigenvalue have the same
modulus. The odd mode remains active when the modulus first returns
to the disk value. Set \(a=(12\alpha^2/[N(N-1)])^{1/3}\).
At this crossing, the leading coefficient of \(|n-N|^{1/3}\) in
\(|s|\) is \(a/\alpha\) below \(N\) and \(2a/\alpha\) above \(N\).

\subsection{Explicit competitors and open cases}

The ellipse gives a simple comparison at resonance.
For the interval comparison, we use the analytic domain constructed
in Section~\ref{sec:certificate}.

\begin{theorem}[Explicit failures of the global disk comparison]
\label{main:local-global}\label{thm:upper}
At \(n=N\), the area-\(\pi\) ellipse
\(E=\operatorname{diag}(\sqrt5/2,2/\sqrt5)\D\) satisfies
\(\rho(E,N)<15\alpha/16\). The strict comparison with the disk
persists on a two-sided neighbourhood of \(N\).
The explicit simply connected domain \(\Omega_{12}\) of area \(\pi\)
has analytic boundary and smaller least modulus than the disk
throughout \([5.18,5.281738]\). At resonance it satisfies
\[
 \rho(\Omega_{12},N)\le\lambda_{\mathrm R}(\Omega_{12},N)<\frac{51963}{10000}=5.1963.
\]
Consequently, for every \(A>0\),
\begin{equation}\label{eq:upper-A}
 m_A(N)<\frac{\pi}{A}\,5.1963.
\end{equation}
The comparisons work out in all specified areas post-dilation.
\end{theorem}

The use of prescribed area supports provides a bounded open minimiser for the first positive real eigenvalue. In a fixed domain, the eigenvalue diverges to infinity as \(n\downarrow1\) \cite[Section~5.2]{CK2011}. The Fourier bound in Lemma~\ref{lem:fourier-variance} shows the divergence is uniform for prescribed area. The disk also contains bounded nonreal values, hence in the vicinity of unit contrast, the infimum arises from nonreal eigenvalues.

Kleefeld’s calculations at \(n=4\) show an advantage to the disk among the eight shapes investigated in terms of the lowest modulus. Several of these eight shapes have lower first positive real values \cite[Figures~1.6 and~1.7]{Kleefeld}. The global comparison of the least-modulus at \(n=4\) and \(n=1\) (clamped pencil) is open. The disk comparison of Qi, Harris and Kleefeld
\cite[Theorem~3.6]{QHK2026} concerns a flexural scattering problem.
They compare the first positive eigenvalue of
\(-\Delta u=k^2(2\mathbf 1_D-1)u\) on \(\R^2\) and assume a
fixed-sign boundary trace.

\subsection{Organisation of the paper}
The clamped pencil problem and its disk value above resonance are derived in Section~\ref{sec:pencil}. Section~\ref{sec:real-attainment} proves the attainment result for the first positive real eigenvalue using supports. The inequalities from Theorem~\ref{main:local-global} are proven in Section~\ref{sec:counterexamples}.

We prove real disk optimality at large contrast in Section~\ref{ev:section},
using support regularity and the comparison of one-signed fields in
Appendices~\ref{app:regularity} and~\ref{app:finite-large-calibration}.
Section~\ref{sec:st-real-transition} proves the real transition by comparing
the slopes of the variational envelopes. Section~\ref{sec:st-full} uses
the real comparison to prove the transition for the least modulus.

Fixed-contrast estimates, the twosided stability radius, and the ellipse crossing formulae are presented in Section~\ref{sec:local}. The \CompSupplement{} provides exact trial data and interval bounds for contrast comparison, subresonant Hessian, and radial calibration.

\section{The clamped pencil and elementary variational facts}
\label{sec:pencil}

Fix a bounded open set \(\Omega\) of positive area and \(n>1\).
We use the difference \(u=w-v\), which satisfies the clamped
boundary conditions. If \(u=0\), the common field solves both
Helmholtz equations in \eqref{eq:transmission} and vanishes
because \((n-1)\lambda\ne0\). Eliminating \(v\) and \(w\) gives
\begin{equation}\label{eq:pencil}
 P_n(\lambda)u:=
 \Delta^2u+(n+1)\lambda\Delta u+n\lambda^2u=0,
 \qquad u\in\Hcl(\Omega)\setminus\{0\}.
\end{equation}
Conversely, for \(\lambda\ne0\) we recover the two fields from \(u\) by
\[
 w=-\frac{\Delta u+\lambda u}{(n-1)\lambda},\qquad
 v=-\frac{\Delta u+n\lambda u}{(n-1)\lambda}.
\]
These fields belong to $L^2(\Omega)$ and satisfy \eqref{eq:transmission}.
For real or complex \(u\), the three energy moments are
\[
 I_0(u)=\int |u|^2,\qquad
 I_1(u)=\int |\nabla u|^2,\qquad
 I_2(u)=\int |\Delta u|^2.
\]
The integrals and the \(L^2\) norm \(\|\cdot\|_2\) are over the domain of
the field unless otherwise specified. Zero extension preserves all
three moments of a clamped field, so we can also integrate over
\(\R^2\). The continuous extension vanishes pointwise on \(\Omega^c\).
Indeed, the zero extensions of smooth compactly supported
approximants converge in \(H^2(\R^2)\) and hence uniformly.
The weak pencil, linear in the field and conjugate-linear in the test
function, is
\begin{equation}\label{eq:q}
 q_{\Omega,n}(\lambda;u,\phi)=
 \int_\Omega\Delta u\,\Delta\overline\phi
 -(n+1)\lambda\int_\Omega\nabla u\cdot\nabla\overline\phi
 +n\lambda^2\int_\Omega u\overline\phi.
\end{equation}
For real \(t\), let \(q_{\Omega,n}(t;u)=q_{\Omega,n}(t;u,u)\).
We omit \(\Omega,n\) when they are fixed and abbreviate \(I_j(u)\)
to \(I_j\) when the field is clear. The diagonal form is
\[
 q_{\Omega,n}(t;u)=I_2-(n+1)tI_1+nt^2I_0.
\]
The inner product \(\langle u,\phi\rangle_\Delta
=\int_\Omega\Delta u\,\Delta\overline\phi\) on \(H_0^2(\Omega)\)
identifies the pencil with \(I-(n+1)\lambda K+n\lambda^2L\).
The positive self-adjoint operators \(K\) and \(L\) represent the
gradient and mass forms. They are compact by the compact embeddings
into \(H^1(\Omega)\) and \(L^2(\Omega)\). At \(\lambda=0\) the
pencil is the identity. Analytic Fredholm theory therefore gives
a discrete spectrum with a zero-free neighbourhood of the origin.
The same differential and weak pencils at \(n=1\) give the clamped
pencil \(P_1(\lambda)=(\Delta+\lambda)^2\).

\begin{lemma}[Negative-form crossing]\label{lem:crossing}
If $t>0$ and $q_{\Omega,n}(t;u)<0$ for some real
$u\in\Hcl(\Omega)$, then $\Omega$ has a positive real transmission
eigenvalue in $(0,t)$.
\end{lemma}
\begin{proof}
For real parameters the pencil is self-adjoint and norm-continuous,
so the bottom of its spectrum varies continuously from a positive
value at zero to a negative value at \(t\). At the first crossing
of zero, the pencil has a nontrivial kernel since its essential
spectrum is \(\{1\}\).
The reconstruction formulas above give a transmission pair.
\end{proof}

To find a negative trial, take a nonzero real smooth amplitude
\(\chi\) compactly supported in a ball in \(\Omega\) and choose
\(k^2=(n+1)t/2\). Completing the square and differentiating gives
\[
q_{\Omega,n}(t;\chi e^{ikx_1},\chi e^{ikx_1})
 =\|\Delta\chi\|_2^2+4k^2\|\partial_1\chi\|_2^2
    -\frac{(n-1)^2t^2}{4}\|\chi\|_2^2.
\]
For large $t$, the form is negative on at least one of the real and
imaginary parts. Lemma~\ref{lem:crossing} then gives a positive real
eigenvalue, so $\rho$ is well defined.

\begin{proposition}[The first positive real eigenvalue]\label{prop:realvar}
The first positive real transmission eigenvalue is the minimum of
\begin{equation}\label{eq:lowerroot}
 r_-(u)=
 \frac{(n+1)I_1-
 \sqrt{(n+1)^2I_1^2-4nI_0I_2}}{2nI_0}
\end{equation}
over nonzero real \(u\in H_0^2(\Omega)\) for which the discriminant
is nonnegative.
\end{proposition}
\begin{proof}
At a positive root of \(q_{\Omega,n}(\cdot;u)\), the bottom of the
self-adjoint pencil is nonpositive. By the continuity argument in
Lemma~\ref{lem:crossing}, the first parameter where this happens
is an eigenvalue. Thus every positive scalar root is at least
\(\lambda_{\mathrm R}(\Omega,n)\).
At \(\lambda_{\mathrm R}(\Omega,n)\), take a nonzero real or imaginary
part of a kernel field. Its form vanishes there, so its lower scalar
root \eqref{eq:lowerroot} equals \(\lambda_{\mathrm R}(\Omega,n)\).
This also covers a double scalar root.
\end{proof}

At a nonreal eigenvalue \(\lambda=x+iy\), test \eqref{eq:q} with
the kernel field \(u\) and take real and imaginary parts to obtain
\begin{equation}\label{eq:complex-identities}
 |\lambda|^2=\frac{I_2(u)}{nI_0(u)},\qquad
 x=\frac{(n+1)I_1(u)}{2nI_0(u)}.
\end{equation}
Every eigenvalue has positive real part, since \eqref{eq:q} also
excludes nonpositive real values.

\begin{lemma}[A Fourier-variance bound]\label{lem:fourier-variance}
Let $u\in H^2(\mathbb R^2;\mathbb C)$ satisfy $I_0(u)=1$ and
$|\{u\ne0\}|\le A$. Then for every $s\in\mathbb R$,
\begin{equation}\label{eq:fourier-variance}
 \|(-\Delta-s)u\|_2^2\ge\frac{4\pi^2}{3A^2}.
\end{equation}
In particular $I_2(u)-I_1(u)^2\ge4\pi^2/(3A^2)$.
\end{lemma}
\begin{proof}
With the unitary convention
\(\widehat u(\xi)=(2\pi)^{-1}\int_{\R^2}u(x)e^{-ix\cdot\xi}\dd x\),
Cauchy--Schwarz gives
$|\widehat u(\xi)|^2\le A/(4\pi^2)$. In polar coordinates the
probability density of \(t=|\xi|^2\) is
\[
 p(t)=\frac12\int_{\mathbb S^1}
          |\widehat u(\sqrt t\,\omega)|^2\,d\omega\le\frac{A}{4\pi}
 \qquad(t\ge0).
\]
Here \(d\omega\) denotes arc length. Among probability densities
bounded by \(M\), the second moment about \(s\) is smallest when all
the mass lies at density \(M\) on the interval of length \(1/M\)
centred at \(s\). The minimum is \(1/(12M^2)\). Applying the bound
on the real line and using Plancherel gives \eqref{eq:fourier-variance}.
Taking \(s=I_1(u)\) gives the variance bound.
\end{proof}

\begin{proposition}[Scaling]\label{prop:connected}
For $s>0$,
\[
 \rho(s\Omega,n)=s^{-2}\rho(\Omega,n),\qquad
 m_A(n)=\frac{\pi}{A}m_\pi(n),\qquad M_A(n)=\frac{\pi}{A}M_\pi(n).
\]
\end{proposition}
\begin{proof}
Under dilation the equations scale every characteristic value by
\(s^{-2}\), and the area changes by \(s^2\).
\end{proof}

\paragraph{Reciprocal contrast.}
For \(0<n<1\), define the spectrum by \eqref{eq:transmission} as well.
Swap the Helmholtz fields and replace \(\lambda\) by \(n\lambda\). Then
\[
  \trspec(\Omega,1/n)=n\,\trspec(\Omega,n),
  \qquad \rho(\Omega,1/n)=n\,\rho(\Omega,n).
\]
This transfers the fixed-area comparisons to indices in \((0,1)\).

\begin{proposition}[Smooth approximation of a bounded open set]
\label{prop:exhaust}
Fix \(n>1\). Every open bounded set \(\Omega\) with positive area possesses a smooth exhaustion for which the infima of the moduli converge to \(\rho(\Omega,n)\). This property is invariant under rescaling the exhausting sets to area \(|\Omega|\). In particular the infimum over bounded open sets of area \(A\) equals \(m_A(n)\).
\end{proposition}

\begin{proof}
Exhaust \(\Omega\) by increasing smooth relatively compact open sets
\(\Omega_j\) with areas tending to \(|\Omega|\). In the \(\Delta\)
Hilbert space \(\Hcl(\Omega)\), let \(\Pi_j\) be the orthogonal
projections onto the zero extensions of \(\Hcl(\Omega_j)\).
As \(\Pi_j\to I\) strongly by density, compactness yields \(\Pi_jK\Pi_j\to K\) and \(\Pi_jL\Pi_j\to L\) in norm. So, the compressed pencils converge uniformly in operator norm on compact spectral sets, acting as the identity on the orthogonal complement of its clamped subspace. In a neighborhood of a characteristic value, the finite dimensional Schur reduction is analytic and gives the multiplicity of the converging roots. The uniform invertibility outside the limiting spectrum eliminates other bounded limits; hence \(\rho(\Omega_j,n)\to\rho(\Omega,n)\). Scaling \(\Omega_j\) to have area \(|\Omega|\) multiplies the values by factors tending to one.
\end{proof}

\subsection{The least modulus on the disk at and above resonance}
\label{dh:sec-disk}

Fix \(n>1\) and use the disk parameters of \eqref{eq:resonance}.
For the spectral parameter \(t\in\C\) on the unit disk \(D=\D\),
the weak and differential pencils are
\begin{equation}\label{dh:pencil}
 q_t(u,\phi)=q_{D,n}(t;u,\phi),\qquad P_t=P_n(t),
 \qquad u,\phi\in H_0^2(D).
\end{equation}

The following bounds on Bessel zeros will separate the radial and
angular modes:
\begin{equation}\label{dh:bessel-ordering}
 \alpha<6,\qquad \zeta>30,\qquad N>5,\qquad
 \beta>2\alpha,\qquad j_{3,1}>j_{0,2}.
\end{equation}
Compare the Bessel product with its series at the origin to obtain
\[
 \sum_{j\ge1}j_{1,j}^{-4}=\frac1{192},\qquad
 \beta>8\sqrt3.
\]
The alternating series give the strictly negative upper bounds
\begin{align*}
 J_0(\sqrt6)&\le
 \sum_{k=0}^{4}\frac{(-3/2)^k}{(k!)^2}
 =-\frac{23}{1024},\\
 \frac{J_1(\sqrt{15})}{\sqrt{15}/2}&\le
 \sum_{k=0}^{4}\frac{(-15/4)^k}{k!(k+1)!}
 =-\frac{11}{16384},\\
 J_0(\sqrt{30})&\le
 \sum_{k=0}^{8}\frac{(-15/2)^k}{(k!)^2}
 =-\frac{2898599}{205520896}.
\end{align*}
The omitted terms alternate with decreasing magnitude in each
series, so the even partial sums are upper bounds. The first two
give \(\alpha<6\) and \(\beta<15\). The Rayleigh sum then gives
\[
 j_{1,2}^{-4}<\frac1{192}-\frac1{225}
 =\frac{11}{14400}<\frac1{900},
\]
Thus \(j_{1,2}>\sqrt{30}\), and interlacing gives \(j_{0,3}>j_{1,2}\).
Since \(J_0(\sqrt{30})<0\) and \(\sqrt{30}\) lies between the
first and third zeros, it lies below the second. Hence
\(\zeta>30\), \(N>5\), and \(\beta>8\sqrt3>12>2\alpha\).
For the last bound in \eqref{dh:bessel-ordering}, set \(b=j_{0,2}\).
Interlacing gives \(j_{1,1}<b<j_{1,2}\), so \(J_1(b)<0\).
Since $b^2>\beta>8$, the Bessel recurrences yield
\[
 J_3(b)=\left(\frac8{b^2}-1\right)J_1(b)>0.
\]
Also \(j_{3,2}>j_{1,2}>b\), so \(J_3\) has at most one positive zero
below \(b\). It is positive near zero and at \(b\), and its positive
zeros are simple. It therefore has no zero below \(b\). For the product,
interlacing, and recurrences for nonnegative integer orders, see
\cite[Sections~10.6 and 10.21]{DLMF} or \cite{Watson}.

For \(t\ne0\) and angular order \(m\ge0\), choose either square root
\(\sqrt t\) and set \(\sqrt{nt}=\sqrt n\sqrt t\). Define
\begin{equation}\label{dh:determinant}
 D_m(t)=\sqrt{nt}\,J_m'(\sqrt{nt})J_m(\sqrt t)
       -\sqrt t\,J_m'(\sqrt t)J_m(\sqrt{nt}).
\end{equation}
By the parity of \(J_m\), the determinant is independent of the square
root. The series at zero show that \(D_m\) is entire and has a zero
of order \(m+1\) there, with leading coefficient
\((1-n)n^{m/2}/(2^{2m+1}(m+1)(m!)^2)\).
The pencil is invertible at zero, so we discard this root.
Separation of variables for \(P_t\) identifies the remaining zeros
with transmission eigenvalues in angular sector \(m\). This includes
zeros of the determinant at which an individual Bessel factor vanishes.
Pham and Stefanov \cite[Proposition~2.4]{PS2014} give this sector
determinant in the wavenumber variable. Its nonzero zeros are
simple except at common Bessel zeros, where they are triple.

Differentiating \eqref{dh:determinant} and using the Bessel equation
gives
\begin{equation}\label{dh:det-derivative}
 D_m'(t)=\frac{1-n}{2}J_m(\sqrt t)J_m(\sqrt{nt})
 \qquad(t>0).
\end{equation}
For \(n\ge N\) and \(0<t<\zeta/n\), the first factor is positive.
For \(m=0\), the determinant decreases up to \(\alpha/n\) and
then increases. For \(m=1,2\), the second factor has at most one
zero because \(j_{m,2}>j_{0,2}\). Thus \(D_m\) first decreases
and can then only increase. If \(D_m(s)\le0\) for \(0<s\le\zeta/n\)
in these two orders, there is no zero in \((0,s)\). For \(m\ge3\)
both factors are positive by \eqref{dh:bessel-ordering}, so the
determinant is strictly negative on \((0,\zeta/n]\).

There are no nonreal disk values with \(\operatorname{Re}t\le\zeta/n\)
when \(n\ge N\). In order \(m\ge1\), the first Dirichlet eigenvalue
is \(j_{m,1}^2\) by separation of variables. Thus
\eqref{eq:complex-identities} gives
\(\operatorname{Re}t\ge (n+1)j_{m,1}^2/(2n)>\beta/2>\alpha\).
For the radial sector we use the Bessel product:
\begin{equation}\label{dh:radial-product}
 \frac{D_0(t)}{J_0(\sqrt t)J_0(\sqrt{nt})}
 =-2t\sum_{j\ge1}
 \left(\frac1{p_j-t}-\frac1{q_j-t}\right),
 \qquad p_j=\frac{j_{0,j}^2}{n},\quad q_j=j_{0,j}^2 .
\end{equation}
The series converges absolutely off its poles, so we may pair
\((p_1,q_2)\) and \((p_2,q_1)\), keeping \((p_j,q_j)\) for \(j\ge3\).
At \(n=N\) the pair \(p_2=q_1=\alpha\) cancels. In every remaining
pair \(p<q\) and \(p+q>2\zeta/n\). In particular the midpoint of the
first pair exceeds \(\zeta/2>\alpha\).
For \(t=a+ib\),
\[
 \operatorname{Im}\left(\frac1{p-t}-\frac1{q-t}\right)
 =\frac{b(q-p)(p+q-2a)}{|p-t|^2|q-t|^2}.
\]
For \(a\le\zeta/n\) and \(b\ne0\), the imaginary parts of the paired
terms all have the sign of \(b\). Thus the sum cannot vanish.

A dilation identity will give the derivative at the radial root.
Let \(Q_\lambda\) be the complex bilinear form obtained from
\(q_\lambda\) by omitting conjugation. For a smooth clamped radial
field \(U\) at a disk value \(\lambda\), the commutator with radial
dilation gives \(P_\lambda(rU')=-2\lambda P'_\lambda U\). On the
unit circle, \(rU'\) vanishes and its normal derivative and
\(\Delta U(1)\) both equal \(b=U''(1)\). Green's identity gives
\begin{equation}\label{eq:disk-dilation-derivative}
 -2\lambda Q'_\lambda(U,U)=
 \int_{\partial D}\Delta U\,\partial_\nu(rU')=2\pi b^2 .
\end{equation}
The same identity holds for the clamped pencil at \(n=1\).

\begin{lemma}[A simple active radial root]\label{dh:disk-root}\label{lem:disk-above-resonance}
For every $n>N$ there is a unique number $\ell=\ell(n)$ such that
\begin{equation}\label{dh:root-location}
 \frac\beta n<\ell<\frac\zeta n<\alpha,
 \qquad D_0(\ell)=0.
\end{equation}
It is algebraically simple and
\[
 \rho(D,n)=\ell.
\]
Every other disk transmission eigenvalue has real part greater than
\(\ell\). Thus there is \(\delta_n>0\) such that \(\ell\) is the only
transmission eigenvalue in the closed disk \(\{|t|\le\ell+\delta_n\}\).

Define
\begin{equation}\label{dh:radial-parameters}
 x=\ell,\quad y=n\ell,\quad k=\sqrt x,\quad h=\sqrt y,\quad
 \kappa=\frac{kJ_0'(k)}{J_0(k)}
        =\frac{hJ_0'(h)}{J_0(h)}<0.
\end{equation}
The kernel of $q_\ell$ is spanned by the real radial function
\begin{equation}\label{dh:radial-profile}
 U(r)=\frac1{y-x}
 \left(\frac{J_0(kr)}{J_0(k)}-\frac{J_0(hr)}{J_0(h)}\right).
\end{equation}
It satisfies
\begin{equation}\label{dh:radial-boundary}
 U>0\ \hbox{in }D,\quad U(1)=U'(1)=0,\quad
 U''(1)=1,\quad U'''(1)=\kappa-1,\quad (\Delta U)'(1)=\kappa.
\end{equation}
Moreover $q_\ell$ is nonnegative on $H_0^2(D)$, is coercive on the
orthogonal complement of $U$ for the $\Delta$ inner product, and
\begin{equation}\label{dh:negative-derivative}
 q'_\ell(U,U)
 =2n\ell\int_D U^2-(n+1)\int_D|\nabla U|^2
 =-\frac\pi\ell<0.
\end{equation}
\end{lemma}

\begin{proof}
At \(t=\beta/n\), \(D_0\) is negative, since
$J_0'(\sqrt\beta)=0$, $J_0'(\sqrt{\beta/n})<0$, and
$J_0(\sqrt\beta)<0$. At $t=\zeta/n$ it is positive.
By \eqref{dh:det-derivative}, \(D_0\) decreases up to \(\alpha/n\)
and has positive derivative on \((\alpha/n,\zeta/n)\). Its first
positive root \(\ell\) therefore lies in \((\beta/n,\zeta/n)\)
and satisfies \(D_0'(\ell)>0\).

Since neither \(J_0(k)\) nor \(J_0(h)\) vanishes, dividing
\(D_0(\ell)=0\) by their product gives the common logarithmic
derivative in \eqref{dh:radial-parameters}. At \(\ell\) the recurrences give
\begin{align}
 D_1(\ell)&=-\kappa\frac{y-x}{\sqrt{xy}}J_0(k)J_0(h)<0,
 \label{dh:angular-endpoint-1}\\
 D_2(\ell)&=\frac{2\kappa^2(y-x)}{xy}J_0(k)J_0(h)<0.
 \label{dh:angular-endpoint-2}
\end{align}
These identities also apply at zeros of \(J_1\) or \(J_2\).
Combined with (\ref{dh:det-derivative}), these formulas exclude all angular values in \((0,\ell]\). The radial mode therefore spans the kernel at \(\ell\). The non-real exclusion above, together with the positivity of the form on the nonpositive real axis, excludes the rest of the values with real part at most \(\ell\).

Differentiating \eqref{dh:radial-profile} and using the radial Bessel
equation gives the boundary identities in \eqref{dh:radial-boundary}.
For positivity, let
$F_x(r)=J_0(kr)/J_0(k)$ and $F_y(r)=J_0(hr)/J_0(h)$.
On $0\le r\le j_{0,1}/h$, $F_x>0$ and $F_y\le0$.
On the remaining interval, both functions are positive and
\[
 \bigl[r(F_y'F_x-F_x'F_y)\bigr]'
 =-(y-x)rF_xF_y.
\]
The bracket vanishes at \(r=1\) and is positive to its left on
this interval. Hence \(F_y/F_x\) increases strictly to its boundary
value \(1\), and \(U>0\) throughout the disk.

For real \(t\), the operator of \eqref{dh:pencil} under the
\(\Delta\) inner product is the identity plus a compact selfadjoint
operator. Its bottom is positive at zero, and its first zero is
a transmission eigenvalue by the argument of Lemma~\ref{lem:crossing}.
The exclusion for \(0<t<\ell\) therefore gives \(q_\ell\ge0\).
Compactness and the one-dimensional kernel give coercivity on
the \(\Delta\)-orthogonal complement of \(U\).

The dilation identity \eqref{eq:disk-dilation-derivative} with \(b=1\)
gives \eqref{dh:negative-derivative}. If a generalised vector \(u_1\)
existed, testing \(P_\ell u_1+P'_\ell U=0\) in \(H_0^2(D)\) against
\(U\) would give \(q'_\ell(U,U)=0\). The kernel is one-dimensional,
so \(\ell\) is algebraically simple. The half-plane exclusion gives
\(\rho(D,n)=\ell\), and discreteness gives the gap in modulus.
\end{proof}

\begin{lemma}[The resonant endpoint]\label{dh:resonant-disk}\label{lem:disk}
At $n=N$, the only disk transmission eigenvalue in
$\{\operatorname{Re}t\le\alpha\}$ is $\alpha$ itself. In particular
$\rho(D,N)=\alpha$.
\end{lemma}

\begin{proof}
Let \(a=\sqrt\alpha\) and \(b=\sqrt\zeta\). The common Bessel zeros
give \(D_0(\alpha)=0\), and the recurrence
\(zJ_1'(z)=zJ_0(z)-J_1(z)\) gives \(D_1(\alpha)=0\).
In the second angular sector,
\[
 \frac{zJ_2'(z)}{J_2(z)}=\frac{z^2}{2}-2
 \quad\hbox{at }z=a,b,
\]
because $J_2(z)=2J_1(z)/z$ there. Consequently
\[
 D_2(\alpha)=\frac{\zeta-\alpha}{2}J_2(a)J_2(b)<0.
\]
By \eqref{dh:det-derivative}, these signs exclude positive values
below \(\alpha\) in all orders and exclude \(\alpha\) in orders
\(m\ge2\). The nonreal exclusion, with the cancelled pair in
\eqref{dh:radial-product}, applies up to \(\operatorname{Re}t=\alpha\).
The form excludes nonpositive real values. At \(t=\alpha\) the radial field
\[
 u(r)=\frac{J_0(ar)}{aJ_1(a)}
       -\frac{J_0(br)}{bJ_1(b)}
\]
is nonzero, clamped at \(r=1\), and satisfies \(P_\alpha u=0\).
Thus \(\alpha\) is a transmission eigenvalue.
\end{proof}

\begin{remark}[Dependence on the contrast]\label{dh:contrast}
Let $p_0(z)=zJ_0'(z)/J_0(z)$ and $P(s)=p_0(\sqrt s)$.
The Bessel equation implies
\[
 P'(s)=-\frac{s+P(s)^2}{2s}.
\]
The inverse branches $x(\kappa)\in(0,\alpha)$ and
$y(\kappa)\in(\beta,\zeta)$, for $\kappa<0$, satisfy
\[
 \frac{d}{d\kappa}\log\frac yx
 =\frac{2(y-x)}{(x+\kappa^2)(y+\kappa^2)}>0.
\]
Thus \(n=y/x\) parametrises \((N,\infty)\) bijectively.
As \(\kappa\) increases from \(-\infty\) to zero, \(x=\ell\)
decreases from \(\alpha\) to zero and \(y=n\ell\) decreases from
\(\zeta\) to \(\beta\). Define
\begin{equation}\label{eq:disk-product}
 t_D(n)=n\ell(n)^2=xy,\qquad t_N=\alpha\zeta.
\end{equation}
Then \(t_D\) is a strictly decreasing bijection from \((N,\infty)\)
onto \((0,t_N)\), and \(n\ell(n)\to\beta\) as \(n\to\infty\).
For each fixed \(n>N\) the root is simple and has a positive gap
by Lemma~\ref{dh:disk-root}. At \(n=N\) the radial and first angular
sectors meet.
\end{remark}

\subsection{The fixed-disk envelope}
\label{sec:fixed-disk-envelope}

To compare the disk with competitors as \(n\) varies, we use
\(t=n\lambda^2\), the coefficient of the mass term at a real spectral
parameter \(\lambda\). For \(t\ge0\), define
\[
 H_D(t)=\inf\{I_2(u)+tI_0(u):
              u\in H_0^2(\D;\R),\ I_1(u)=1\}.
\]
The infimum of these affine functions is concave. To evaluate it
on \((0,t_N)\), use the bijection \(t_D:(N,\infty)\to(0,t_N)\)
from \eqref{eq:disk-product} and set
\(X(t)=\ell(t_D^{-1}(t))\) and \(Y(t)=t/X(t)\).
The disk form at \(X(t)\) is nonnegative and its kernel is spanned
by the positive radial field (Lemma~\ref{dh:disk-root}). Hence
\[
 H_D(t)=X(t)+Y(t).
\]

Set \(x=X(t)\), \(y=Y(t)\) and let \(\kappa\) be the common
boundary logarithmic derivative of
\(\phi_z(r)=J_0(\sqrt z\,r)/J_0(\sqrt z)\) for \(z=x,y\).
The radial field \(u_{\mathrm{rad}}=(\phi_x-\phi_y)/(y-x)\)
satisfies \(u_{\mathrm{rad}}''(1)=1\). Green's identity makes
\(\phi_x\) and \(\phi_y\) orthogonal in \(L^2\) because they share
the Robin condition. With the Bessel integral
\(\|\phi_z\|_2^2=\pi(1+\kappa^2/z)\), integration by parts for the
gradient energy gives
\begin{equation}\label{eq:st-radial-moments}
 \begin{aligned}
 I_0(u_{\mathrm{rad}})&=\frac{\pi[2+\kappa^2(1/x+1/y)]}{(y-x)^2},\\
 I_1(u_{\mathrm{rad}})&=\frac{\pi[x+y+2\kappa^2]}{(y-x)^2},\\
 I_2(u_{\mathrm{rad}})&=\frac{\pi[x^2+y^2+\kappa^2(x+y)]}{(y-x)^2}.
 \end{aligned}
\end{equation}
In particular, \(I_2(u_{\mathrm{rad}})-tI_0(u_{\mathrm{rad}})=\pi\).

Both \(x\) and \(y\) are positive and have strictly negative derivatives
with respect to \(\kappa\) by Remark~\ref{dh:contrast}. The product
\(t=xy\) also has strictly negative derivative, so the inverse
function theorem gives a differentiable radial field in \(t\).
Normalise it by \(I_1=1\) and differentiate \(H_D(t)\) along the
field. The weak eigenvalue equation cancels the terms containing
the derivative of the field, so
\(H_D'(t)=I_0(u_{\mathrm{rad}})/I_1(u_{\mathrm{rad}})\).
As \(t\uparrow t_N\), \(x\to\alpha\), \(y\to\zeta\) and
\(\kappa\to-\infty\) by Remark~\ref{dh:contrast}. The moment formulas
and concavity give
\begin{equation}\label{eq:st-endpoint-slope}
 H_D'(t)\ge H_D'(t_N-)=\frac{\alpha+\zeta}{2\alpha\zeta},
 \qquad 0<t<t_N.
\end{equation}
Since \(H_D\) is finite and concave on \((0,\infty)\), it is
continuous at \(t_N\) and the limiting slope is its left derivative.

\subsection{Dirichlet and plate bounds for nonreal values}

For a bounded open set \(\Omega\) of area \(A>0\), let
\(\lambda_j^D(\Omega)\) and \(\Gamma_j(\Omega)\) be the Dirichlet
Laplacian and clamped-plate eigenvalues in increasing order, counted
with multiplicity. The first eigenvalue in each case is
\[
 \lambda_1^D(\Omega)=\inf_{0\ne v\in H_0^1(\Omega)}
                    \frac{I_1(v)}{I_0(v)},\qquad
 \Gamma_1(\Omega)=\inf_{0\ne v\in H_0^2(\Omega)}
                    \frac{I_2(v)}{I_0(v)}
\]
and \(\gamma=\sqrt{\Gamma_1(\D)}\) denotes the square root of the first
plate value of the unit disk.

\begin{lemma}[Second Dirichlet eigenvalue bound]
\label{lem:krahn-two-support}
On a bounded open set \(\Omega\) of area \(A>0\),
\(\lambda_2^D(\Omega)\ge 2\pi\alpha/A\).
\end{lemma}

\begin{proof}
A test function in \(C_c^\infty(\Omega)\) meets only finitely many
components, and its Dirichlet energy sums over those components.
Density gives the orthogonal sum on \(H_0^1(\Omega)\). By compactness
of the resolvent, we may choose each of the first two eigenfunctions
on a single component. If the components differ, the fields have
disjoint nonzero sets and both quotients are at most
\(\lambda_2^D(\Omega)\). On the same component the second eigenfunction
changes sign by orthogonality to the strictly positive first one.
Testing its Dirichlet equation with the positive and negative
parts gives two fields with disjoint nonzero sets, each of quotient
\(\lambda_2^D(\Omega)\).

In either case the smaller nonzero set has measure at most \(A/2\).
For nonzero \(v\in H^1(\R^2)\) with a nonzero set of finite area,
the symmetric decreasing rearrangement of \(|v|\) preserves its mass
and cannot increase its gradient energy, by the P\'olya--Szeg\H{o}
inequality. The first Dirichlet eigenvalue on the rearranged disk gives
\begin{equation}\label{eq:support-poincare}
 I_1(v)/I_0(v)\ge \pi\alpha/|\{v\ne0\}|.
\end{equation}
For the zero-extended field on the smaller nonzero set this lower
bound is at least \(2\pi\alpha/A\).
\end{proof}

For nonreal \(\lambda\), \eqref{eq:complex-identities} and the planar
plate Faber--Krahn inequality \cite{Nadirashvili,AB1995} give
\(|\lambda|\ge\gamma\pi/(A\sqrt n)\). Can the rescaled modulus
approach the plate bound? Along such a sequence the normalised
fields would converge, after translations and passage to a subsequence,
to a first plate mode on the disk. The pencil equation would then
force its zero extension to solve a Helmholtz equation on \(\R^2\).

\begin{proposition}\label{prop:absolute-nonreal-gap}
There exists an absolute \(\varepsilon_{\mathrm p}>0\) such that
for every \(n>1\), every bounded open planar set \(\Omega\) of area
\(A>0\), and every nonreal characteristic value \(\lambda\) of the
clamped transmission pencil on \(H_0^2(\Omega)\),
\[
 |\lambda|\ge \frac{(\gamma+\varepsilon_{\mathrm p})\pi}{A\sqrt n}.
\]
The gap \(\varepsilon_{\mathrm p}\) is nonquantitative.
\end{proposition}

\begin{proof}
Dilate to \(A=\pi\) and normalise each state \(u\) by \(I_0(u)=1\).
The nonreal energy identities and the plate bound give
\[
 n|\lambda|^2=I_2(u)\ge\gamma^2,\qquad
 \sqrt n\,|\lambda|\ge \sqrt n\,\operatorname{Re}\lambda
 =\frac{\sqrt n+1/\sqrt n}{2}I_1(u)
 \ge \frac{\sqrt n+1/\sqrt n}{2}j_{0,1}^2 .
\]
The last inequality is Dirichlet Faber--Krahn. For a sequence
with \(\sqrt{n_k}|\lambda_k|\to\gamma\) it bounds \(n_k\) above.
Along a subsequence \(n_k\to n_0\ge1\) and \(\lambda_k\to\lambda_0\ne0\).

The zero-extended states satisfy \(I_2(u_k)\to\gamma^2\) and have
support areas at most \(\pi\). By Lemma~\ref{lem:support-plate-buckling},
translate and pass to a subsequence so that \(u_k\) converges strongly
in \(H^2(\R^2)\) to a nonzero complex first clamped-plate mode \(u\)
on a unit disk. Translate the domains along with their fields.
Choose a closed ball inside the disk on which \(|u|\) is bounded
away from zero. Sobolev embedding gives uniform convergence there,
and the zero extensions vanish off their domains. Hence the ball
lies in \(\Omega_k\) for all large \(k\). Passing to the
distributional limit on its interior gives
\[
 \Delta^2u+(n_0+1)\lambda_0\Delta u+n_0\lambda_0^2u=0.
\]
If \(n_0=1\), this is the equation for the limiting clamped pencil.
Since \(\Delta^2u=\gamma^2u\) on the disk, we have
\[
 \Delta u=-\frac{\gamma^2+n_0\lambda_0^2}{(n_0+1)\lambda_0}\,u
\]
on the ball. By interior analyticity the equation holds on the
disk. There is no boundary term in the weak Laplacian of the
clamped zero extension, so the equation holds on \(\mathbb R^2\).
Fourier transformation forces the \(L^2\) solution to vanish,
contradicting the choice of the plate mode.
\end{proof}

At resonance, the explicit plate bound lies below the certified
upper bound on the first real value in Theorem~\ref{thm:upper}.
To exclude nonreal competitors by this argument one would need a
quantitative estimate of \(\varepsilon_{\mathrm p}\).

\section{Attainment for the first-positive-real problem}
\label{sec:real-attainment}

Zero extension turns a constraint on the domain's area into a
bound on the support area \(|\{u\ne0\}|\). We first minimise the
lower root in \eqref{eq:lowerroot} over fields on \(\R^2\) under this
bound, then recover an open set from a minimising field.
Let \(B_r(p)\) denote the open disk of radius \(r\) centred at \(p\),
and set \(B_r=B_r(0)\). The compactness argument will also serve
for the support envelope in Section~\ref{pe:section}.

\begin{lemma}[Compactness on supports of prescribed measure]
\label{lem:common-support-compactness}
Fix \(A>0\) and let \(Q=I_2+aI_1+bI_0\), where \(a,b\in\mathbb R\).
Assume \(Q\ge0\) on real fields in \(H^2(\mathbb R^2)\) with
nonzero set of measure at most \(A\). Let \((u_j)\) be a bounded
sequence in \(H^2(\mathbb R^2)\) of real or complex fields with
\[
 |\{u_j\ne0\}|\le A,\qquad \inf_j I_0(u_j)>0,\qquad Q(u_j)\to0.
\]
After translations and passage to a subsequence, \(u_j\) converges
weakly in \(H^2\) and locally uniformly to a nonzero field \(u\) with
\(|\{u\ne0\}|\le A\) and \(Q(u)=0\). If \(|\{u\ne0\}|=A\), the
convergence is strong in \(H^2\).
\end{lemma}

\begin{proof}
Additivity on real and imaginary parts gives \(Q\ge0\) on the
complex support class. The bound \(I_0(u_j)\le A\|u_j\|_\infty^2\)
and the positive lower bound on the masses let us translate the
fields so that \(\inf_j|u_j(0)|>0\). Local compactness gives a
subsequence converging weakly in \(H^2\), strongly in
\(H^1_{\rm loc}\) and locally uniformly. The limit \(u\) is nonzero
and its nonzero set has measure at most \(A\) by Fatou's lemma.

Choose smooth real cutoffs \(\chi_R,\psi_R\) with
\(\chi_R^2+\psi_R^2=1\), \(\chi_R=1\) on \(B_R(0)\), and
\(\chi_R=0\) off \(B_{2R}(0)\). Take their derivatives of order
\(k=1,2\) to be \(O(R^{-k})\). The product rule gives
\[
 Q(\chi_Ru_j)+Q(\psi_Ru_j)=Q(u_j)+O(R^{-2}).
\]
The terms linear in first derivatives of the cutoffs cancel in the
gradient and Laplacian energies since
\(\chi_R\nabla\chi_R+\psi_R\nabla\psi_R=0\).
The remaining terms are bounded by \(CR^{-2}\|u_j\|_{H^2}^2\).
Both forms on the left are nonnegative. For fixed \(R\), weak lower
semicontinuity of the Laplacian norm and local \(H^1\) convergence
give \(Q(\chi_R u)\le CR^{-2}\). Let \(R\to\infty\) to obtain \(Q(u)=0\).

If \(|\{u\ne0\}|=A\), choose a compact \(K\subset\{u\ne0\}\) of
measure greater than \(A-\varepsilon\). Local uniform convergence
gives \(K\subset\{u_j\ne0\}\) for large \(j\). Each field is nonzero
on a set of measure at most \(\varepsilon\) off \(K\), so the
uniform supremum bounds give squared \(L^2\) tails of size at most
\(C\varepsilon\). Thus \(u_j\to u\) in \(L^2\), and interpolation
gives strong \(H^1\) convergence. Since \(Q(u_j)\to Q(u)\), the
Laplacian norms also converge. The weak \(H^2\) convergence is
therefore strong.
\end{proof}

Fix \(n>1\). The scalar discriminant of a field \(u\) is
\[
 \mathcal D_n(u)=(n+1)^2I_1(u)^2-4nI_0(u)I_2(u).
\]
Here \(q_\lambda\) denotes the scalar form with all three moments
taken over \(\R^2\). For nonzero real \(u\) with
\(\mathcal D_n(u)\ge0\), \(r_-(u)\) is its lower scalar root
\eqref{eq:lowerroot}.

\begin{theorem}[Real attainment and exact relaxation]
\label{thm:real-attainment}
For every $n>1$ and $A>0$,
\begin{equation}\label{eq:global-real-min}
 M_A(n)=
 \min_{\substack{u\in H^2(\R^2;\R)\setminus\{0\}\\
                 |\{u\ne0\}|\le A,\ \mathcal D_n(u)\ge0}}
       r_-(u)>0.
\end{equation}
Every attaining function has $|\{u\ne0\}|=A$ and belongs to
$C^{1,\vartheta}(\R^2)$ for every $0<\vartheta<1$. Its canonical open set
\begin{equation}\label{eq:jet-support}
 \Omega_* = \{u\ne0\}\cup\{|\nabla u|\ne0\}
\end{equation}
is bounded and connected, has area $A$, and satisfies
$u\in\Hcl(\Omega_*)$. The first positive real transmission eigenvalue
of \(\Omega_*\) is \(M_A(n)\). Thus the smooth-class infimum is
attained in the class of bounded open sets of area \(A\).
\end{theorem}

\begin{proof}
Let \(m\) be the infimum on the right of \eqref{eq:global-real-min}.
At a positive scalar root, normalise the field by \(I_0=1\) and
complete the square. Lemma~\ref{lem:fourier-variance} then gives
\(m\ge4\pi/(\sqrt3 A(n-1))>0\).
The oscillatory trial following Lemma~\ref{lem:crossing} can be
supported in a ball of area at most \(A\), so \(m\) is finite.
For every real $H^2$ function whose nonzero set has measure at most
$A$, the definition of \(m\) gives
\begin{equation}\label{eq:global-q-positive}
 q_m(v):=I_2(v)-(n+1)mI_1(v)+nm^2I_0(v)\ge0.
\end{equation}
A negative value would place \(m\) strictly between two positive
scalar roots, contrary to the definition of \(m\).

Choose a minimising sequence $u_k$ with $I_0(u_k)=1$ and
$r_k=r_-(u_k)\to m$. The equation $q_{r_k}(u_k)=0$ and
$I_1(u_k)\le\sqrt{I_2(u_k)}$ give
\[
 (\sqrt{I_2(u_k)}-r_k)
 (\sqrt{I_2(u_k)}-nr_k)\le0,
 \qquad I_2(u_k)\le n^2r_k^2.
\]
Thus \(u_k\) is bounded in \(H^2\), and \(q_m(u_k)\to0\).
Lemma~\ref{lem:common-support-compactness} with \(Q=q_m\) gives
a nonzero limit \(u\) with \(|\{u\ne0\}|\le A\) and \(q_m(u)=0\).
The lower scalar root is at most \(m\) and therefore equals \(m\).
If \(a=|\{u\ne0\}|<A\), dilating \(u\) by \(\sqrt{A/a}\) multiplies
its root by \(a/A<1\), contradicting minimality. Thus \(a=A\)
and \(u\) attains the functional infimum.

To recover an open set on which \(u\) is clamped, we need continuity
of both \(u\) and its gradient. For a local energy comparison, set
$c=(n+1)m$, $d=nm^2$, $f=-c\Delta u-du\in L^2$, and
\[
 J_f(v)=\frac12\int_{\R^2}|D^2v|^2-\int_{\R^2}fv.
\]
Fix \(a_0\ge I_2(u)\). If \(v=u+h\) with \(h\in H_0^2(B_r(x_0))\)
and \(I_2(h)\le a_0\), its support area is at most \(A+\pi r^2\).
Set \(s^2=A/(A+\pi r^2)\) and apply \eqref{eq:global-q-positive}
to \(v(\cdot/s)\) to obtain
\[
 q_m(v)\ge-(s^{-2}-1)I_2(v)\ge-Cr^2,
\]
where $I_2(v)\le2I_2(u)+2a_0$ makes the constant uniform in $x_0,h$.
Integration by parts gives
\[
 2[J_f(v)-J_f(u)]
 =q_m(v)-q_m(u)+cI_1(h)-dI_0(h).
\]
Since $I_0(h)\le Cr^4I_2(h)$, it follows that
$J_f(u)\le J_f(v)+Cr^2$. The local quasiminimiser theorem with
Sobolev order two, dimension two and \(f\in L^2\) yields
\(u\in C^{1,\vartheta}\) for \(0<\vartheta<1\)
\cite[Definition 16 and Theorem 20]{Leylekian}.

Continuity makes the set in \eqref{eq:jet-support} open. It includes
regular nodal lines where \(u=0\) but \(\nabla u\ne0\). We also use
the open set
\begin{equation}\label{eq:filled-support}
 \mathcal O(u)=\{p:\ |B_r(p)\cap\{u=0\}|=0\ \text{for some }r>0\}.
\end{equation}
By continuity \(\{u\ne0\}\subset\mathcal O(u)\). A countable
subcover of the defining balls shows that
\(\mathcal O(u)\setminus\{u\ne0\}\) has measure zero. The implicit
function theorem gives a null zero set near every point with nonzero
gradient, so \(\Omega_*\subset\mathcal O(u)\) and \(\Omega_*\)
lies in the closure of \(\{u\ne0\}\). An open ball disjoint from
\(\Omega_*\) has \(u=0\), so \(\mathcal O(u)\) lies in the closure
of \(\Omega_*\). Sobolev derivatives vanish almost everywhere on
a level set, giving \(|\Omega_*|=A\). Both \(u\) and its gradient
vanish on \(\Omega_*^c\), so the capacity characterisation
\cite[Eq.~(8) and Lemma 10]{Leylekian} gives \(u\in H_0^2(\Omega_*)\).
Every element of this space satisfies \eqref{eq:global-q-positive}.
Polarisation at $q_m(u)=0$ now gives $P_n(m)u=0$ weakly in
$\Omega_*$, and reconstruction gives the transmission pair.
An earlier positive real eigenvalue would contradict the definition
of \(m\). If \(\Omega_*\) had several components, its clamped space
would split over them.
Since the restrictions of \(u\) have nonnegative \(q_m\) and their form values add to zero, a nonzero restriction has \(m\) as a root (it is the minimum root). Since the dilation of that root (to area \(A\)) strictly decreases the root, this is impossible. Hence \(\Omega_*\) is connected.

We need a strictly negative trial which survives the approximation in order to be able to pass to smooth domains. Choose a ball \(B\) of
arbitrarily small area such that
\[
 |B\cap\{u\ne0\}|>0,\qquad |B\setminus\Omega_*|>0.
\]
For fixed $r>0$, the function $x\mapsto|B_r(x)\cap\{u\ne0\}|$
is continuous, positive somewhere, and tends to zero at infinity.
Choose a centre at which its value lies strictly between zero and $|B_r|$. If \(q_m\) were nonnegative on \(H_0^2(\Omega_*\cup B)\), polarising at \(u\) would show that its zero extension solves \(P_n(m)u=0\) throughout \(B\). The field would then be real analytic on \(B\) by constant-coefficient elliptic regularity. Since it vanishes on
the positive-measure set \(B\setminus\Omega_*\), it would vanish throughout \(B\). This contradicts the choice of \(B\). So, there is a strictly negative trial in the enlarged space.

Approximate the trial by a smooth, compactly supported field with
negative form value. Enclose its support in a bounded smooth open
set \(G_\delta\Subset\Omega_*\cup B\). If \(|B|<\delta\), then
\(|G_\delta|\le A+\delta\). Lemma~\ref{lem:crossing} gives
\(\lambda_{\mathrm R}(G_\delta,n)<m\), and scaling \(G_\delta\) to area
\(A\) gives
\[
 M_A(n)\le m(1+\delta/A).
\]
Let $\delta\downarrow0$. The opposite inequality follows by zero
extension of smooth-domain eigenfunctions, proving
\eqref{eq:global-real-min}. Boundedness is proved in
Propositions~\ref{prop:transverse-bounded} and~\ref{prop:tangent-bounded}
below.
\end{proof}

We still need to bound \(\Omega_*\). The lower-order terms in the
pencil are compact on any open set \(G\) of finite area. Indeed,
\eqref{eq:support-poincare} and
\(I_1^2\le I_0I_2\) give equivalence of the \(\Delta\)-norm and the
\(H^2\) norm on \(H_0^2(G)\). The zero extensions of a bounded
sequence in this space have uniformly bounded \(L^\infty\) norm, so the
squared \(L^2\) tail outside \(B_R\) is at most
\(C|G\setminus B_R|\). This and local compactness give compactness
in \(L^2\). Interpolation then gives compactness in \(H^1\).

For a real attaining state \(u\) at \(m=M_A(n)\), define
\[
 q'_m(u)=\left.\partial_\lambda q_\lambda(u)\right|_{\lambda=m}
        =2nmI_0(u)-(n+1)I_1(u).
\]
Since \(m=r_-(u)\), this derivative is nonpositive. The state is
transverse if \(q'_m(u)<0\) and tangential if \(q'_m(u)=0\).

\begin{proposition}[Boundedness of a transverse real optimiser]
\label{prop:transverse-bounded}
The canonical open set \(\Omega_*\) of every transverse real
attaining state is bounded.
\end{proposition}
\begin{proof}
Let \(m=M_A(n)\), \(c=(n+1)m\), \(d=nm^2\), and define
\[
 \Lambda=\frac{I_2(u)-dI_0(u)}{A}>0,\qquad
 E_\kappa(v)=I_2(v)+\kappa|\{v\ne0\}|,\qquad \kappa=\Lambda/2.
\]
Since \(q_m(u)=0\), transversality is equivalent to \(\Lambda>0\).
For nondegeneracy it suffices to compare with fields whose nonzero
sets are contained in that of \(u\). Take \(v-u\in H_0^2(B_r(p))\)
with \(\{v\ne0\}\subset\{u\ne0\}\) up to a null set, and set
\(a=|\{v\ne0\}|\). For small \(r\) we have \(a\ge A-\pi r^2>A/2\).
Scaling \(v\) to area \(A\) in \eqref{eq:global-q-positive} gives
\[
 I_2(v)-c\frac A a I_1(v)+d\frac{A^2}{a^2}I_0(v)\ge0.
\]
For the energy comparison it suffices to consider
\(E_\kappa(v)\le E_\kappa(u)\), which bounds \(I_2(v)\) uniformly.
Local Poincar\'e applied to \(v-u\) also bounds \(I_0(v)\) uniformly, and
\[
 I_1(v)-I_1(u)=-\int_{\R^2}(v-u)\Delta(v+u)
\]
shows that $|I_j(v)-I_j(u)|\le C\|v-u\|_2$ for $j=0,1$.
Consequently
\[
 I_2(u)-I_2(v)\le F(a)+C\|v-u\|_2,\qquad
 F(a)=I_2(u)-c\frac A a I_1(u)+d\frac{A^2}{a^2}I_0(u).
\]
Here $F(A)=0$ and $F'(A)=\Lambda$. Since
$0\le A-a\le\pi r^2$, Taylor's theorem gives, for all sufficiently
small $r$, uniformly in $p$,
\[
 F(a)\le-\frac\Lambda2(A-a).
\]
It follows that
\begin{equation}\label{eq:inner-quasimin}
 E_\kappa(u)\le E_\kappa(v)+C\|u-v\|_2.
\end{equation}

The \(H^1\) nondegeneracy proof in \cite[Lemma 60]{LN2026} uses two
kinds of competitors. Multiplication by \(e^{t\eta^4}\) preserves
the nonzero set \cite[Lemma 58]{LN2026}, while the cutoff
\((1-\eta)u\) reduces it. Both comparisons follow from
\eqref{eq:inner-quasimin}. For the cutoff, the total decrease in
volume bounds the nonzero-set measure of \(u\) on the smaller ball
where \(\eta=1\). Theorem~\ref{thm:real-attainment} supplies the
\(C^{1,\vartheta}\) regularity. For
\(U(x)=r^{-2}u(p+rx)/\sqrt{\kappa}\), the volume penalty is one and
the error coefficient in \eqref{eq:inner-quasimin} becomes
\(Cr/\sqrt{\kappa}\). Scaling preserves support inclusion, and one
sufficiently small \(r\) works for every centre \(p\).
If \(\{u\ne0\}\) were unbounded, we could choose infinitely many
disjoint balls of this radius centred in \(\{u\ne0\}\). Each would
have a fixed positive amount of \(H^1\) mass by nondegeneracy,
contradicting \(u\in H^1(\R^2)\) as in \cite[Corollary 69]{LN2026}.
Hence \(\Omega_*\) is bounded.
\end{proof}

\begin{proposition}[Tangential states and boundedness for every contrast]
\label{prop:tangent-bounded}
Every attaining function in Theorem~\ref{thm:real-attainment} has a
bounded canonical open set. Moreover, there is always an attaining
state $v$ with $q_m'(v)<0$, where $m=M_A(n)$.
\end{proposition}
\begin{proof}
Proposition~\ref{prop:transverse-bounded} gives boundedness in the
transverse case. Let \(u\) be a tangential attaining state. Since \(q_m'(u)=0\),
the linear term in the scaling expansion vanishes at \(u\). This
improves the local energy estimate from order \(r^2\) to order
\(r^4\). Retain \(c=(n+1)m\), \(d=nm^2\) and \(f=-c\Delta u-du\)
from the proof of Theorem~\ref{thm:real-attainment}.

Fix $a_0\ge I_2(u)$. Let $h\in H_0^2(B_r(p))$ satisfy
$I_2(h)\le a_0$, set $v=u+h$,
$a=|\{v\ne0\}|$ and $k=A/a$. For sufficiently small $r$,
$|a-A|\le\pi r^2$ and $k=1+O(r^2)$, uniformly in $p,h$.
Scaling $v$ to area $A$ gives
\[
 0\le q_{km}(v)
 =q_m(v)+m(k-1)q_m'(v)+nm^2(k-1)^2I_0(v).
\]
Tangency, integration by parts and the ball Poincar\'e inequalities
give
\[
 |q_m'(v)|=|q_m'(u+h)-q_m'(u)|
 \le C\|h\|_2+C I_1(h)+C I_0(h)\le Cr^2.
\]
The bound on $I_2(h)$ also bounds $I_0(v)$ uniformly. Consequently
$q_m(v)\ge-Cr^4$. The exact identity for $J_f$ used above now gives
\begin{equation}\label{eq:tangent-defect}
 J_f(u)\le J_f(u+h)+Cr^4.
\end{equation}

Let \(b\) be the biharmonic replacement of \(u\) on \(B_r(p)\),
extended by \(u\) outside. Energy orthogonality gives
$I_2(b-u)\le I_2(u)$ and
\[
 I_2(u)-I_2(b)=I_2(b-u).
\]
Apply \eqref{eq:tangent-defect} with $h=b-u$ and use
$\|b-u\|_2\le Cr^2\|D^2(b-u)\|_2$. Since $f\in L^2$,
\[
 \int_{B_r(p)}|D^2(u-b)|^2\le Cr^4.
\]
For the Hessian oscillation, let
\(\Phi_p(r)=\int_{B_r(p)}|D^2u-(D^2u)_{B_r(p)}|^2\).
Subtract a quadratic polynomial and apply the interior biharmonic
estimate to obtain
\[
 \Phi_p(\rho)\le C(\rho/r)^4\Phi_p(r)+Cr^4,
 \qquad 0<\rho\le r/2.
\]
Iteration gives \(\Phi_p(r)\le C_\vartheta r^{2+2\vartheta}\) for
\(0<\vartheta<1\). Campanato's characterisation therefore gives
\(u\in C^{2,\vartheta}(\R^2)\) for each such \(\vartheta\).

Let \(G_u=\mathcal O(u)\) as in \eqref{eq:filled-support}.
The state \(u\) belongs to \(H_0^2(G_u)\), and polarising
\eqref{eq:global-q-positive} gives \(P_n(m)u=0\) there. Sobolev
locality gives \(\nabla u=D^2u=0\) almost everywhere on
\(\{u=0\}\). Every ball centred at a point of \(G_u^c\) meets
this set in positive measure. By continuity, \(u\) and all its
derivatives through order two vanish on \(G_u^c\).

Let \(z=\Delta u\). It is continuous on \(\R^2\), vanishes on
$G_u^c$, and solves
\[
 -\Delta z=cz+du=:g\in L^2(\R^2)
       \quad\text{in }G_u.
\]
Interior elliptic regularity gives $z\in H^1_{\rm loc}(G_u)$.
For $\varepsilon>0$, let
$T_\varepsilon(s)=\operatorname{sgn}(s)(|s|-\varepsilon)_+$.
Let \(\eta_R\) be a smooth cutoff equal to one on \(B_R\) and
supported in \(B_{2R}\). Since \(z\) is continuous and vanishes
off \(G_u\), the function \(\eta_R^2T_\varepsilon(z)\) is an
\(H^1\) test function with compact support in \(G_u\).
Testing and absorbing the cutoff term gives
\[
 \int\eta_R^2\mathbf1_{\{|z|>\varepsilon\}}|\nabla z|^2
 \le 2\|g\|_2\|z\|_2+C R^{-2}\|z\|_2^2.
\]
Since $|T_\varepsilon(z)|\le |z|$, the zero-extended functions
$\eta_RT_\varepsilon(z)$ are bounded in $H^1(\R^2)$ uniformly for
$R\ge1$. Take $R\to\infty$ and $\varepsilon\downarrow0$ along a
sequence. Dominated convergence gives the \(L^2\) limit \(z\).
Each function is the zero extension of an element of \(H_0^1(G_u)\).
Weak closedness identifies \(z\) as the zero extension of an
element of \(H_0^1(G_u)\).
Plancherel gives
$\int|\xi|^6|\widehat u(\xi)|^2\,d\xi=\|\nabla z\|_2^2<\infty$,
so $u\in H^3(\R^2)$.

For \(j=1,2\), the derivative \(u_j=\partial_j u\) belongs to \(H^2\).
Its continuous value and gradient vanish on \(G_u^c\), so
the capacity characterisation \cite[Eq.~(8) and Lemma 10]{Leylekian}
gives \(u_j\in H_0^2(G_u)\). We can therefore test the differentiated
equation \(P_n(m)u_j=0\) in \(G_u\) with \(u_j\), by density of
compactly supported tests, to get \(q_m(u_j)=0\).
Tangency and \(q_m(u)=0\) give
$I_2(u)=nm^2I_0(u)$ and
$I_1(u)=2nmI_0(u)/(n+1)$. Hence
\begin{align*}
 \sum_{j=1}^2q_m'(u_j)
 =2nmI_1(u)-(n+1)I_2(u)
 =-\frac{n(n-1)^2m^2}{n+1}I_0(u)<0.
\end{align*}
At least one derivative is a transverse attaining state.
By Proposition~\ref{prop:transverse-bounded}, its canonical open set
is bounded. This set is contained in \(G_u\) and both sets have
area \(A\). Since \(G_u\) is open, it lies in the closure of the
bounded set. Hence \(G_u\) and \(\Omega_*\) are bounded.
\end{proof}

With the plate constant \(\gamma=\sqrt{\Gamma_1(\D)}\), the planar clamped-plate
Faber--Krahn inequality gives
\(I_2(v)/I_0(v)\ge\gamma^2\pi^2/A^2\) on open sets of area at
most \(A\) \cite{Nadirashvili,AB1995}. The bound also holds in the
support class by Lemma~\ref{lem:support-plate-buckling}.

\subsection{Parametrising the real optimum}
\label{pe:section}

Fix \(A>0\) and \(t\ge0\). The support envelope minimises
\(I_2+tI_0\) at unit Dirichlet energy with the same area bound:
\begin{equation}\label{pe:h}
 h_A(t)=\inf\left\{I_2(u)+tI_0(u):
 u\in H^2(\mathbb R^2;\mathbb R),\ I_1(u)=1,
 |\{u\ne0\}|\le A\right\}.
\end{equation}
At a positive real root \(\lambda\), the choice \(t=n\lambda^2\)
gives \((I_2+tI_0)/(\sqrt t\,I_1)=(n+1)/\sqrt n\).
This suggests using \(k_A(t)=h_A(t)/\sqrt t\) for \(t>0\).
Theorem~\ref{pe:real} obtains \(M_A(n)\) and its minimisers by
inverting \(k_A\).

\begin{proposition}\label{pe:properties}
The infimum in \eqref{pe:h} is attained, and every attaining state has
support area exactly $A$. The function \(h_A\) is positive,
strictly increasing, concave and globally Lipschitz.
The function \(k_A\) is continuous and strictly decreasing, with
\[
 \lim_{t\downarrow0}k_A(t)=+\infty,
 \qquad \lim_{t\to\infty}k_A(t)=2.
\]
\end{proposition}

\begin{proof}
For \(I_1=1\), \eqref{eq:support-poincare} gives \(I_0\le A/(\pi\alpha)\).
A minimising sequence has bounded \(I_2\), and Cauchy--Schwarz
gives \(I_0\ge1/I_2\). Let \(H=h_A(t)\) and define
\[
 Q(v)=I_2(v)+tI_0(v)-H I_1(v).
\]
This form is nonnegative on the support class, so
Lemma~\ref{lem:common-support-compactness} gives a nonzero limit
\(u\) with \(Q(u)=0\). A nonzero \(L^2(\R^2)\) function cannot be
constant, hence \(I_1(u)>0\). Dividing by the gradient norm gives
a minimiser.

If an attaining state had support area \(a<A\), choose \(r>0\)
with \(\pi r^2<A-a\). For every \(p\) and
\(\varphi\in C_c^\infty(B_r(p))\), the variations
\(u+\varepsilon\varphi\) remain in the support class. Polarising
\(Q\ge0\) at \(Q(u)=0\) gives
\[
 \Delta^2u+H\Delta u+tu=0\quad\hbox{on }\mathbb R^2.
\]
The Fourier transform is supported on the zero set of
\(|\xi|^4-H|\xi|^2+t\), a finite union of circles and possibly the
origin. This set has planar measure zero, so the \(L^2\) Fourier
transform vanishes. This contradicts \(I_1(u)=1\).

Concavity follows because \(h_A\) is an infimum of affine functions.
If $t_2>t_1$, a minimiser $u_2$ at $t_2$ gives
\[
 h_A(t_2)\ge h_A(t_1)+(t_2-t_1)I_0(u_2)>h_A(t_1).
\]
The uniform bound on \(I_0\) gives a global Lipschitz constant
\(A/(\pi\alpha)\).

To prove strict decrease of $k_A$, take an attaining state $u_1$ at
$t_1>0$, let $s=(t_1/t_2)^{1/4}<1$, and set $v(x)=u_1(x/s)$.
In dimension two $I_1(v)=1$, and
\[
 I_2(v)+t_2I_0(v)=\sqrt{t_2/t_1}\,h_A(t_1).
\]
Thus \(k_A(t_2)\le k_A(t_1)\). Equality would make \(v\) a minimiser
at \(t_2\) with support area \(s^2A<A\), contrary to what we just
proved.

The inequalities
\[
 I_2+tI_0\ge2\sqrt t\sqrt{I_2I_0}\ge2\sqrt t\,I_1
\]
give \(k_A(t)\ge2\). Equality for a minimiser would imply
\(-\Delta u=\sqrt t\,u\) on \(\R^2\), which again has no nonzero
\(L^2\) solution. Hence \(k_A(t)>2\). Since \(h_A(0)>0\), the
limit at zero is infinite.

For the limit at infinity, fix a nonzero real smooth function $\chi$
with compact support of area at most $A$ and set
$w_K=e^{iKx_1}\chi$. Let $M=I_0(\chi)$, $G=I_1(\chi)$,
$G_1=\|\partial_1\chi\|_2^2$ and $J=I_2(\chi)$. Differentiating gives
\[
 I_1(w_K)=K^2M+G,\qquad
 I_2(w_K)=K^4M+2K^2G+4K^2G_1+J.
\]
Taking $K=t^{1/4}$ yields
\[
 \frac{I_2(w_K)+tI_0(w_K)}{I_1(w_K)}
 =2\sqrt t+\frac{4\sqrt t\,G_1+J}{\sqrt t\,M+G}
 \le2\sqrt t+C.
\]
The complex quotient is the \(I_1\)-weighted average of the quotients
for the real and imaginary parts. At least one nonzero part gives
the same upper bound after normalisation in \eqref{pe:h}.
Thus \(k_A(t)\to2\).
\end{proof}

\begin{theorem}[Exact parameter for the global first-real minimum]
\label{pe:real}
For every $n>1$ there is a unique $t_A(n)>0$ satisfying
\begin{equation}\label{pe:equation}
 k_A(t_A(n))=\frac{n+1}{\sqrt n}.
\end{equation}
The global first-real infimum is
\begin{equation}\label{pe:value}
 M_A(n)=\sqrt{\frac{t_A(n)}n}.
\end{equation}
After normalisation by $I_1=1$, its functional minimising states are
exactly the minimisers defining $h_A(t_A(n))$.
\end{theorem}

\begin{proof}
Existence and uniqueness in \eqref{pe:equation} follow from
Proposition~\ref{pe:properties}, since $(n+1)/\sqrt n>2$.
Set $t=t_A(n)$ and $m=\sqrt{t/n}$.
If \(s\) is a positive scalar root for a real field \(u\) in the
support class, then
\[
 I_2(u)+ns^2 I_0(u)=(n+1)s I_1(u).
\]
Dividing by \(\sqrt{ns^2}\,I_1(u)\) gives
\[
 k_A(ns^2)\le\frac{n+1}{\sqrt n}=k_A(t).
\]
Since \(k_A\) decreases strictly, \(s\ge m\). Conversely, a minimiser of
\(h_A(t)\) satisfies \(q_m(u)=0\), so \(m\) is its first positive
scalar root. The correspondence of minimising states follows, and
Theorem~\ref{thm:real-attainment} identifies their value with the
infimum over smooth domains.
\end{proof}

Solving \eqref{pe:equation} for \(n\) gives the inverse parametrisation
\[
 n_A(t)=\left(\frac{k_A(t)+\sqrt{k_A(t)^2-4}}2\right)^2,
 \qquad M_A(n_A(t))=\sqrt{t/n_A(t)}.
\]
As \(n\) increases from \(1\) to infinity, both \(t_A(n)\) and
\(M_A(n)\) decrease continuously from infinity to zero. Area scaling gives
\[
 h_A(t)=\frac\pi A h_\pi\bigl(t(A/\pi)^2\bigr),\qquad
 k_A(t)=k_\pi\bigl(t(A/\pi)^2\bigr).
\]
The sharp buckling comparison in Lemma~\ref{lem:support-plate-buckling}
gives $h_A(0)=\pi\beta/A$, where $\beta=j_{1,1}^2$.
Thus \eqref{pe:equation} and \eqref{pe:value} give
$nM_A(n)\to\pi\beta/A$ as \(n\to\infty\).

\subsection{Fixed-domain continuity and unit contrast}

The reconstruction formulas in Section~\ref{sec:pencil} are
singular at \(n=1\). The clamped pencil still depends continuously
on \(n\), which lets us compare the least moduli as \(n\downarrow1\).

\begin{lemma}[Fixed-domain continuity]\label{thm:full-continuity}
For a fixed bounded open set \(\Omega\) of positive area,
\(\rho(\Omega,n)\) is continuous on \([1,\infty)\) in the extended
positive real line. Every characteristic value at \(n=1\) is nonreal.
\end{lemma}
\begin{proof}
Let \(n\to n_0\). In the \(\Delta\) inner product, the operator
\(I-(n+1)\lambda K+n\lambda^2L\) converges in norm uniformly on
compact sets of \(\lambda\). Its inverse at \(n_0\) is bounded on
every closed disk of radius smaller than \(\rho(\Omega,n_0)\).
Such disks stay free of characteristic values for nearby \(n\),
giving the lower limit inequality even if
\(\rho(\Omega,n_0)=+\infty\). If there is a least-modulus value at
\(n_0\), use analytic Fredholm reduction in a small circle about
that value. The finite-dimensional determinant converges uniformly
on the circle, so Rouché's theorem gives a value inside it for
all nearby contrasts. Shrinking the circle gives the upper limit
inequality. At \(n=1\), a kernel field at a real
\(\lambda\) would satisfy
\(\|(-\Delta-\lambda)u\|_2^2=0\).
Extend \(u\) by zero and apply Lemma~\ref{lem:fourier-variance}
to exclude this.
\end{proof}

For \(n>1\), normalise a real eigenfield at a positive real value
\(\lambda\) by \(I_0=1\). Its pencil identity gives
\[
 \frac{(n-1)^2\lambda^2}{4}
 =I_2-I_1^2+\left(I_1-\frac{n+1}{2}\lambda\right)^2
 \ge \frac{4\pi^2}{3A^2}
\]
by Lemma~\ref{lem:fourier-variance}. Hence
\(\lambda_{\mathrm R}(\Omega,n)\ge4\pi/(\sqrt{3}A(n-1))\)
for every bounded open \(\Omega\) of area \(A\).
The disk has a finite least modulus at \(n=1\) by
Theorem~\ref{uc:active-pair}. Fixed-domain continuity and dilation
therefore bound its least modulus by \(C/A\) near \(n=1\). For
\(n>1\) sufficiently close to one, every eigenvalue with modulus
at most that of the disk is nonreal.

\subsection{Compactness and slopes of the support envelope}

For \(t\ge0\), let \(\mathcal U_A(t)\) be the real minimisers in
\eqref{pe:h}, normalised by \(I_1=1\). Each affine function
\(I_2(u)+tI_0(u)\) has slope \(I_0(u)\). The next proposition
gives the one-sided slopes of the envelope in terms of the smallest
and largest masses among the minimisers. We use these slopes where
the support envelope meets the disk envelope. We call \(t\in(0,t_N)\)
a contact if \(h_\pi(t)=H_D(t)\).

\begin{proposition}[Compactness and envelope slopes]\label{prop:envelope-slopes}
If \(t_k\to t\ge0\) and \(u_k\in\mathcal U_A(t_k)\), a subsequence
converges strongly in \(H^2(\mathbb R^2)\) after translations to an
element of \(\mathcal U_A(t)\). In particular
\begin{equation}\label{eq:envelope-slopes}
 h_A'(t+)=\min_{u\in\mathcal U_A(t)} I_0(u),
 \qquad
 h_A'(t-)=\max_{u\in\mathcal U_A(t)} I_0(u),
\end{equation}
where the second formula is for \(t>0\).
\end{proposition}

\begin{proof}
By \eqref{eq:support-poincare}, \(I_1(u_k)=1\) bounds
\(I_0(u_k)\) above. Since \(t_k\ge0\), the bounded values \(h_A(t_k)\)
also bound \(I_2(u_k)\). Cauchy--Schwarz gives
\(I_1^2\le I_0I_2\), so \(I_0(u_k)\) is bounded away from zero.
Set \(Q_t(v)=I_2(v)+t I_0(v)-h_A(t)I_1(v)\). This form is
nonnegative on the support class. Since \(h_A\) is continuous,
\(Q_t(u_k)=h_A(t_k)-h_A(t)+(t-t_k)I_0(u_k)\to0\).
Lemma~\ref{lem:common-support-compactness} gives a nonzero limit
\(u\) with \(Q_t(u)=0\). After division by its gradient norm, \(u\)
attains \(h_A(t)\), so Proposition~\ref{pe:properties} gives
\(|\{u\ne0\}|=A\). The convergence is therefore strong in \(H^2\),
and \(I_1(u)=1\).

Compactness at fixed \(t\) and translation invariance of \(I_0\)
give the extrema in \eqref{eq:envelope-slopes}. For \(s>0\), test
the form at \(t+s\) with a minimiser \(u_t\) at \(t\), and test
the form at \(t\) with a minimiser \(u_{t+s}\). This gives
\[
 I_0(u_{t+s})\le\frac{h_A(t+s)-h_A(t)}{s}\le I_0(u_t).
\]
Let \(s\downarrow0\) and use compactness of the minimisers to get
the right derivative formula. For the left derivative, apply the
same argument to
\(I_0(u_t)\le [h_A(t)-h_A(t-s)]/s\le I_0(u_{t-s})\).
\end{proof}

\section{Counterexamples to disk optimality}
\label{sec:counterexamples}
\subsection{The exact ellipse and the resonant endpoint}
\label{el:section}

We normalise the area to \(\pi\) by dilation. To get a trial on an
ellipse, we stretch a mode of angular order one on the resonant disk.
This choice gives all three moments exactly.
Let \(a=\sqrt\alpha\) and \(b=\sqrt\zeta\), and define
\begin{equation}\label{el:trial}
 u(r,\theta)=
 \left(\frac{J_1(br)}{J_1(b)}-
       \frac{J_1(ar)}{J_1(a)}\right)\cos\theta.
\end{equation}
Interlacing ensures that the denominators are nonzero. The identity
$zJ_1'(z)=zJ_0(z)-J_1(z)$ gives both terms the same boundary value
$\cos\theta$ and radial derivative $-\cos\theta$. Their difference
therefore belongs to $H_0^2(\D)$.

For the function \eqref{el:trial}, the moments on \(D\) are
\begin{equation}\label{el:moments}
 I_0=\pi,\qquad I_1=\frac{\pi\alpha(N+1)}2,
 \qquad I_2=\frac{\pi\alpha^2(N^2+1)}2.
\end{equation}
The two Bessel fields have distinct Helmholtz parameters and share
the Robin condition $\partial_\nu v+v=0$, so Green's identity makes
them orthogonal in \(L^2(\D)\). The formula
\[
 \int_0^1 rJ_1(cr)^2\,dr
 =\frac12\bigl(J_1(c)^2-J_0(c)J_2(c)\bigr)
\]
gives each field squared norm $\pi/2$. We obtain \eqref{el:moments}
by applying the Helmholtz equations.

If a real clamped function has angular form $f(r)\cos\theta$, its
zero extension has Fourier transform of the form \(F(|\xi|)\cos\phi\),
where \(\phi\) is the polar angle of \(\xi\).
Plancherel and the elementary angular integrals give the following
identities for the trial \(u\), with integrals over \(\D\).
\begin{align*}
 \int u_x^2&=\tfrac34 I_1,& \int u_y^2&=\tfrac14 I_1,\\
 \int u_{xx}^2&=\tfrac58 I_2,&
 \int u_{yy}^2&=\tfrac18 I_2,&
 \int u_{xx}u_{yy}&=\tfrac18 I_2.
\end{align*}
The last three factors are the integrals of
$\cos^6\phi$, $\sin^4\phi\cos^2\phi$ and
$\sin^2\phi\cos^4\phi$, respectively, divided by $\pi$.

In the ellipse family \(E_s=M_s\D\) from \eqref{eq:ellipse-family},
\(M_s=\operatorname{diag}(e^{-s/2},e^{s/2})\) for \(s\in\R\).
We transport the trial by setting \(U_s=u\circ M_s^{-1}\) and
let \(t=e^s\). The Jacobian is one and the Laplacian pulls back to
$t\partial_{xx}+t^{-1}\partial_{yy}$. With \(I_j^{E_s}\) denoting
moments on \(E_s\), the angular integrals give
\begin{align}\label{el:affine-moments}
 I_0^{E_s}(U_s)=I_0,\quad
 I_1^{E_s}(U_s)=\frac{3t+t^{-1}}4I_1,\quad
 I_2^{E_s}(U_s)=\frac{5t^2+t^{-2}+2}{8}I_2.
\end{align}

\begin{proposition}[An exact ellipse comparison]\label{el:ellipse}
Let
\[
 E=\operatorname{diag}(\sqrt5/2,2/\sqrt5)\D,
 \qquad \tau=\frac{15}{16}\alpha.
\]
Then $|E|=\pi$ and
\begin{equation}\label{el:gap}
 \rho(E,N)<\tau<\rho(\D,N)=\alpha.
\end{equation}
\end{proposition}
\begin{proof}
Take $s=\log(4/5)$ so that $t=4/5$ and $E_s=E$. For $U=U_s$, the
gradient and Laplacian factors are $73/80$ and $541/640$. Substituting
them in the quadratic form gives
\begin{align*}
 \frac{q_{E,N}(\tau;U)}{\pi\alpha^2}
 =\frac{541}{1280}(N^2+1)
   -\frac{73}{160}\frac{15}{16}(N+1)^2
   +N\left(\frac{15}{16}\right)^2
 =\frac{-13(N^2+1)+60N}{2560}<0.
\end{align*}
To check the sign, use $N>5$ from Section~\ref{dh:sec-disk} and
the identity
\[
 -13(N^2+1)+60N=-13(N-5)^2-70(N-5)-38.
\]
By Lemma~\ref{lem:crossing}, $E$ has a positive real transmission
eigenvalue in $(0,\tau)$. Lemma~\ref{dh:resonant-disk}
gives the least modulus on the disk, proving \eqref{el:gap}.

\end{proof}

\begin{proposition}[Failure of local minimality at the endpoint]
\label{el:endpoint}
At \(n=N\), arbitrarily small equal-area elliptic perturbations
decrease the disk's least modulus.
\end{proposition}
\begin{proof}
Test the same family of trial fields at the disk value \(\alpha\).
With \(t=e^s\), equations \eqref{el:moments}--\eqref{el:affine-moments}
give
\[
 F(t):=\frac{q_{E_s,N}(\alpha;U_s)}{\pi\alpha^2}
 =\frac{5t^2+t^{-2}+2}{16}(N^2+1)
  -\frac{3t+t^{-1}}8(N+1)^2+N.
\]
Since $F(1)=0$ and $F'(1)=(N-1)^2/4>0$, the form is negative for
$t<1$ sufficiently close to one. The crossing lemma gives
$\rho(E_s,N)<\alpha$, and the ellipses approach \(\D\) in every
smooth boundary topology as \(t\uparrow1\).

\end{proof}

\subsection{An exact analytic competitor}
\label{sec:certificate}

To sharpen the bound at resonance, we use a polynomial image of the
disk. We choose rational coefficients for the trial calculation and
normalise the area by a scalar factor. Define
\begin{equation}\label{eq:map12}
 F(z)=z+10^{-8}\sum_{j=0}^{11}a_jz^{2j+3},
 \qquad f(z)=S^{-1/2}F(z),\qquad \Omega_{12}=f(\D),
\end{equation}
where the integer coefficients are
\[
\begin{split}
(a_j)={}&(23661008,\ 944390,\ 841714,\ -267345,\ 182938,\ -115928,\\
        &\hspace{10mm}80287,\ -57758,\ 42974,\ -32778,\ 25473,\ -19906)
\end{split}
\]
and
\[
 S=1+10^{-16}\sum_{j=0}^{11}(2j+3)a_j^2
   =\frac{11690370621775763}{10^{16}}.
\]
Let $g=F'$. The coefficient sum gives
\[
 |g(z)-1|\le\eta:=\frac{92297023}{10^8}<1
 \quad (|z|\le1).
\]
Hence $\Rea g>0$ on a neighbourhood of the closed disk. Integrating
\(g\) along a chord shows that \(F\) is injective, and since \(g\)
does not vanish, the image boundary is analytic. The conformal area
formula gives $|\Omega_{12}|=\pi$ exactly.

For a real clamped trial \(U\) on \(\D\), let \(u=U\circ f^{-1}\).
We compute its moments \(I_j=I_j(u)\) on \(\Omega_{12}\) by changing
variables back to the disk.
\begin{equation}\label{eq:conformal-forms}
 I_0=\frac1S\int_\D U^2|g|^2,\qquad
 I_1=-\int_\D U\Delta U,\qquad
 I_2=S\int_\D\frac{(\Delta U)^2}{|g|^2}.
\end{equation}
Set \(s=r^2\) and take the trial
\begin{equation}\label{eq:trial12}
 U=(1-s)^2\sum_{j=0}^{6}\sum_{k=0}^{4}
       \frac{b_{jk}}{10^{10}}\,
       r^{2j+1}\cos((2j+1)\theta)
       P_k^{(4,2j+1)}(2s-1),
\end{equation}
with integers \(b_{jk}\) given in Section~1 of the \CompSupplement{}.
For \eqref{eq:trial12}, we use the Jacobi-polynomial convention
\[
 P_k^{(4,m)}(2s-1)
 =\sum_{i=0}^k
 \binom{k+4}{i}\binom{k+m}{k-i}s^i(s-1)^{k-i}.
\]

We integrate polynomials using the exact moment formula
\begin{equation}\label{eq:moments}
 \frac1\pi\int_\D z^p\overline z^{\,q}
 =\frac{\mathbf1_{\{p=q\}}}{p+1}.
\end{equation}
The reciprocal in \(I_2\) is the only term we approximate. We use
the recurrence for \(g^{-1}\) to compute an even polynomial \(H\)
of degree at most \(600\), rounding each step to a multiple of
\(10^{-24}\). The error is controlled by the polynomial residual
\(R=1-gH\), which we compute exactly. Set
\[
 R_*=\sum_k|[z^k]R|,\qquad e=\frac{R_*}{1-\eta}.
\]
Then
\[
 \|g^{-1}-H\|_{L^\infty(\D)}\le e,\qquad
 \frac{I_2}{\pi}\le A_+:=
 \frac S\pi\int_\D|\Delta U\,H|^2+
 \frac S\pi\int_\D(\Delta U)^2
       \left(\frac{2e}{1-\eta}+e^2\right).
\]
The moment formula \eqref{eq:moments} and the residual bound give
\begin{equation}\label{eq:compact-cert}
 \frac{I_1}{\pi}>\frac{2941129141}{10^{10}},
 \qquad
 \frac{I_0}{\pi}<\frac{7471409}{400000000},
 \qquad
 A_+<\frac{6923409}{10^6},
 \qquad e<10^{-10}.
\end{equation}
Section~1 of the \CompSupplement{} gives the exact rational calculation.
The saved trial certificate checks the form at \(n=263447/50000\).
For the comparison at resonance, we use \(t=51963/10000\) and the
smaller contrast \(n'=526893/100000\). Substituting
\eqref{eq:compact-cert} gives
\[
 \frac{q_{\Omega_{12},n'}(t;u)}{\pi}
 < -\frac{47050322517501147}{4\cdot10^{21}} .
\]
At this trial and value of \(t\), the same calculation gives
$t^2I_0-tI_1<0$, so the form decreases as $n$ increases.

The Bessel brackets in Section~\ref{sec:plate-cutoff} give
\(\zeta>30.47126\) and \(\alpha<5.78319\). Thus
\(N>30.47126/5.78319>n'\), and the form is negative at \(N\).
Lemma~\ref{lem:crossing} now gives
\(\lambda_{\mathrm R}(\Omega_{12},N)<5.1963\) and hence
\eqref{eq:upper-A}.

\begin{figure}[ht]
\centering\includegraphics[width=.64\textwidth]{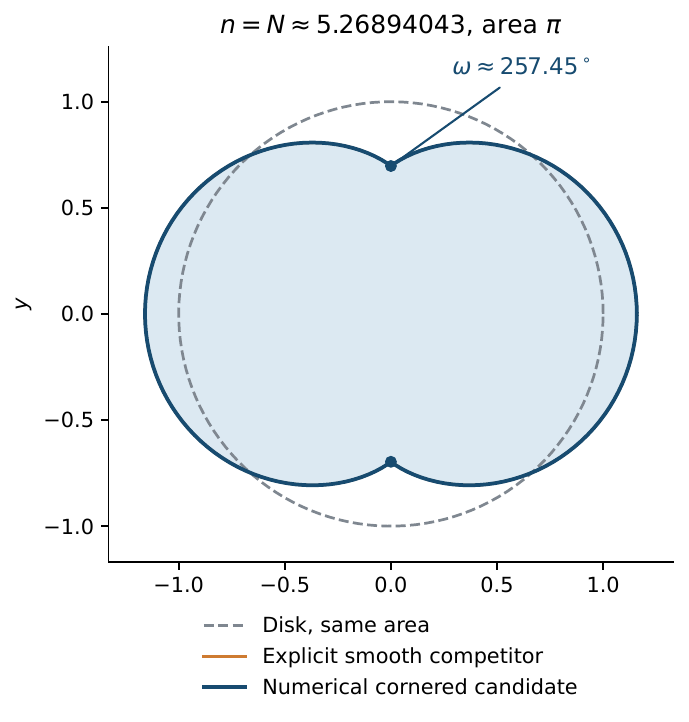}
\caption{The unit disk and the analytic domain \(\Omega_{12}\) both
have area \(\pi\). We prescribed the marked angle in the two-corner
fit and rescaled the fit numerically to the same area. At \(n=N\), the
rational trial \eqref{eq:trial12} certifies
\(\lambda_{\mathrm R}(\Omega_{12},N)<5.1963\).}
\label{fig:candidate}
\end{figure}

\subsection{An interval of certified comparisons}
\label{sec:contrast-interval}

Does \(\Omega_{12}\) still improve on the disk away from resonance?
We bound its first positive real eigenvalue by testing the same trial
throughout an interval of contrasts. On the disk, we must
exclude both real and nonreal roots in every angular sector.

\begin{theorem}[An interval of counterexamples]
\label{thm:contrast-interval}
Let \(\Omega_{12}\) be the analytic area-\(\pi\) domain defined in
\eqref{eq:map12}, and set
\[
 T(n)=\frac{519631}{100000}
       -\frac54\left(n-\frac{263447}{50000}\right)
       +\frac12\left(n-\frac{263447}{50000}\right)^2.
\]
For every $259/50\le n\le5281/1000$,
\begin{equation}\label{eq:interval-counterexample}
 \rho(\Omega_{12},n)<T(n)<\rho(\D,n).
\end{equation}
\end{theorem}

\begin{proof}
Since \(T\) decreases on the comparison interval, its endpoint values
give \(0<T(n)<16/3\).
The trial in Section~\ref{sec:certificate} satisfies
\[
 \frac{I_2}{\pi}<\frac{6923409}{10^6},\qquad
 \frac{I_1}{\pi}>\frac{2941129141}{10^{10}},\qquad
 \frac{I_0}{\pi}<\frac{7471409}{400000000}.
\]
At \(t=T(n)\), the form \(q_{\Omega_{12},n}(T(n);u)/\pi\) is
strictly less than
\[
 Q(n)=\frac{6923409}{10^6}
 -(n+1)T(n)\frac{2941129141}{10^{10}}
 +nT(n)^2\frac{7471409}{400000000}.
\]
In the Bernstein basis on \([259/50,5281/1000]\), all six
coefficients of \(Q\) are strictly negative by the rational
calculation in Section~1.1 of the \CompSupplement. Thus \(Q<0\)
throughout the closed interval, and Lemma~\ref{lem:crossing} gives
the first inequality in \eqref{eq:interval-counterexample}.

For the disk, we first count the radial roots. Dividing out the
leading factor of \eqref{dh:determinant} gives the entire function
\begin{equation}\label{eq:radial-entire-interval}
 E_n(z)=\sum_{k=0}^{\infty}\frac{(-z/4)^k}{k+1}
              \sum_{j=0}^k\frac{n^j}{j!^2(k-j)!^2}.
\end{equation}
The identity
\[
 E_n(z)=2\int_0^1rJ_0(\sqrt z\,r)J_0(\sqrt{nz}\,r)\dd r,
 \qquad D_0(z)=\frac{1-n}{2}zE_n(z)
\]
follows by integrating the Bessel Wronskian or multiplying the two
entire series. In particular, $E_n(0)=1$.

Parametrise the upper right quadrant of the comparison circle by
\[
 z=T(n)c(s),\qquad
 c(s)=\frac{1-s^2+2is}{1+s^2},\qquad 0\le s\le1.
\]
We test for zeros of $E_n(T(n)c(s))$ by truncating the series at
degree \(32\) and bounding the tail. For $1\le n\le6$ and $|z|\le8$,
the $k$th term is bounded by $28^k/(k!)^2$, since
\[
 \sum_{j=0}^k\binom{k}{j}^2n^j
 \le2^k(1+n)^k\le14^k.
\]
Differentiating a term with respect to $n$ or $z$ costs at most a
factor of $k$ in this majorant. We bound each tail by its first
omitted term in the majorant divided by one minus an upper bound
on the ratio of successive terms. The argument enclosures lie in
\(|z|<8\).

We enclose the value at the midpoint of each rational parameter
rectangle and control the variation with bounds on the derivatives
\[
 \partial_nE+\partial_zE\,T'(n)c(s),\qquad
 \partial_zE\,T(n)c'(s).
\]
On each of the \(1561\) rectangles, the enclosure bounds at least
one of the real and imaginary parts away from zero. We use directed
integer arithmetic with denominator \(10^{100}\). The \CompFile{certificates/continuation/certify_contrast_interval.json}{rational partition}
gives the endpoints.
Conjugation covers the lower right quadrant, and the energy identity
excludes eigenvalues of nonpositive real part. The entire circle
is therefore zero-free. At the reference contrast \(n=N\), the
winding number is zero by Lemma~\ref{dh:resonant-disk} and
$T(N)<\alpha$. The interval contains $N$. Rescaling by
\(z=T(n)\xi\) fixes the contour as \(n\) varies, so the argument
principle excludes radial eigenvalues throughout the closed
comparison disk at every contrast in the interval.

For a nonreal eigenvalue in sector $m\ge1$, the Dirichlet bound in
sector \(m\) and \eqref{eq:complex-identities} give
\[
 \Rea z\ge\frac{n+1}{2n}j_{m,1}^2.
\]
By \eqref{dh:bessel-ordering} and its proof,
\(j_{m,1}^2\ge\beta>8\sqrt3\). Thus
\(\Rea z>\beta/2>16/3>T(n)\) for these nonreal eigenvalues.

For positive real \(z\), the determinant derivative
\eqref{dh:det-derivative} is
\[
 D_m'(z)=\frac{1-n}{2}J_m(\sqrt z)J_m(\sqrt{nz}).
\]
The interval calculation in Section~1.1 of the \CompSupplement{}
uses the bounds
\[
 5.783<\alpha<5.784,\quad
 30.471<\zeta<30.472,\quad
 T(n)<\alpha,\quad nT(n)<29<\zeta.
\]
For $m=1,2$, the first Bessel factor stays positive and the second
has at most one zero below $T(n)$ since $j_{m,2}>j_{0,2}$. Thus
$D_m$ first decreases and can then only increase. Dividing \(D_m(z)\) by its leading monomial from
\eqref{dh:determinant} gives the entire function
\[
 E_{m,n}(z)=(m+1)(m!)^2\sum_{k=0}^\infty
 \frac{(-z/4)^k}{k+m+1}
 \sum_{j=0}^k
 \frac{n^j}{j!(j+m)!(k-j)!(k-j+m)!}.
\]
To get this series, expand the Bessel factors in
\eqref{dh:det-derivative} and integrate from zero. The factor
\((m+1)/(k+m+1)\le1\) and the inequalities
\((j+m)!\ge j!m!\), \((k-j+m)!\ge(k-j)!m!\) give the same
tail majorant \(28^k/(k!)^2\) used above.
The degree-\(32\) enclosures on \(29\) contrast intervals give
\(E_{m,n}(T(n))>0\) in both orders, so \(D_m(T(n))<0\).
Since \(D_m(0)=0\) and \(D_m\) first decreases, it has no zero in
\((0,T(n)]\).
For the higher orders, a Bernstein bound with an exact series tail
gives $J_3(\sqrt z)>0$ for $0<z\le31$. The first Bessel zero
increases with the order, so both factors in $D_m'$ stay positive
throughout the interval for every $m\ge3$. These determinants
remain negative on \((0,T(n)]\), completing the proof of the
second inequality in \eqref{eq:interval-counterexample}.

\end{proof}

\subsection{A strict comparison at the upper endpoint and a plate cutoff}
\label{sec:plate-cutoff}

At the new upper endpoint, we can test the trial directly at the
disk value \(\ell(n)\). The slope comparison with \(H_D'(t)\)
carries the strict inequality to every smaller contrast above
\(N\). The same parameter \(t_D(n)\) from \eqref{eq:disk-product}
also locates the cutoff beyond which the plate bound excludes
nonreal competitors.

\begin{proposition}[Certified failure range and plate cutoff]
\label{prop:st-certified-window}
Let \(n_b=5.281738\). The domain \(\Omega_{12}\) satisfies
\[
 m_\pi(n)\le M_\pi(n)\le\lambda_{\mathrm R}(\Omega_{12},n)<\ell(n)
 \qquad(N<n\le n_b).
\]
Moreover, \(t_D(n_b)<142\). There is a unique \(n_{\mathrm{pl}}>N\)
such that \(t_D(n_{\mathrm{pl}})=\gamma^2\), and
\[
 5.4254619<n_{\mathrm{pl}}<5.4254621.
\]
For \(n\ge n_{\mathrm{pl}}\), every nonreal eigenvalue on a bounded
open set of area \(\pi\) has modulus strictly greater than \(\ell(n)\).
\end{proposition}

\begin{proof}
Take \(u=U\circ f^{-1}\) with the rational trial \(U\) in
\eqref{eq:trial12}.
At \(n=n_b\), the radial determinant has opposite signs at
\(5.1803707\) and \(5.1803709\), by the rational sign bounds in
Section~1.1 of the \CompSupplement. Both endpoints lie in the root
interval of Lemma~\ref{dh:disk-root}, so they bracket \(\ell(n_b)\)
and give \(t_D(n_b)<142\). With this enclosure and the rational
moment bounds from the interval proof, we obtain
\[
 \frac{I_2(u)-(n_b+1)\ell(n_b)I_1(u)+n_b\ell(n_b)^2 I_0(u)}{\pi}
 <-3.28\cdot10^{-6}.
\]
Lemma~\ref{lem:crossing} gives the strict comparison at \(n_b\).

To carry the comparison towards \(N\), we use the oddness of both
the map \eqref{eq:map12} and the trial \eqref{eq:trial12} under
central inversion. Each sign set of \(u\) has measure at most
\(\pi/2\), so the Dirichlet Faber--Krahn inequality applied to
the two \(H^1\) truncations gives \(I_0(u)/I_1(u)\le 1/(2\alpha)\).
The disk envelope satisfies \(H_D(t_D(n))=(n+1)\ell(n)\).
By concavity and \eqref{eq:st-endpoint-slope}, its slopes for
\(0<t<t_N\) are at least \((\alpha+\zeta)/(2\alpha\zeta)>1/(2\alpha)\).
Consequently \(H_D(t)-(I_2(u)+t I_0(u))/I_1(u)\) increases strictly
with \(t\). It is positive at \(t_D(n_b)\) by the trial bound above.
Since \(t_D\) decreases with \(n\), the trial form at \(\ell(n)\)
is negative for every \(N<n\le n_b\).

To locate the plate cutoff, first compare the angular sectors on
the disk. The radial trial \((1-r^2)^2\) has plate quotient
\(320/3\). In each sector \(m\ge1\), the Dirichlet bound and
Cauchy--Schwarz give \(I_2/I_0\ge j_{m,1}^4\ge\beta^2>192\), so
the first plate mode is radial. Its two regular solutions
are \(J_0(\sqrt\gamma\,r)\) and \(\mathrm I_0(\sqrt\gamma\,r)\),
where \(\mathrm I_j\) denotes the modified Bessel function of the first
kind. The two clamped conditions give the equation
\[
 J_0(\sqrt\gamma)\mathrm I_1(\sqrt\gamma)
 +J_1(\sqrt\gamma)\mathrm I_0(\sqrt\gamma)=0.
\]
The logarithmic derivative \(P\) in Remark~\ref{dh:contrast} is
negative on \((0,\alpha)\). On \((\alpha,\beta)\) it decreases
from \(+\infty\) to zero, while its modified Bessel counterpart is
positive and increasing. The modified logarithmic derivative is
twice the mean index of the positive series for \(\mathrm I_0(\sqrt z)\).
Its derivative with respect to \(\log z\) is twice the variance of
that index. The first radial root is therefore the unique one in
\((\alpha,\beta)\).

The \CompFile{certificates/check_transition_endpoints.mjs}{endpoint calculation}
in Section~1.1 of the \CompSupplement{} gives
\(10.21582622<\gamma<10.21582624\) and places \(t_D\) on opposite
sides of \(\gamma^2\) at the two stated contrast endpoints.
We bracket the ordinary Bessel series
by the alternating partial sums through indices 30 and 31. For the
modified series, we truncate at index 30. All squared arguments
are below 31, so the ratios after the first omitted term are below
\(1/100\). The tail is at most \(100/99\) times that term.
The same ordinary series give the brackets for \(\alpha,\beta,\zeta\).
The first two terms for \(J_1\) give positivity up to \(2.41\),
which identifies the first \(J_0\) zero in \((2.4,2.41)\). Above
\(2.4\) consecutive zeros of \(J_0\) are more than 3 apart, by
the interval Poincar\'e inequality applied to the equation for
\(\sqrt r\,J_0(r)\) with potential \(1+1/(4r^2)\). The sign bracket
in \((5.5,5.53)\) therefore locates the second zero, and interlacing
identifies the intervening \(J_1\) zero. Strict monotonicity of \(t_D\)
gives the unique cutoff in the stated interval and implies
\(t_D(n)\le\gamma^2\) for \(n\ge n_{\mathrm{pl}}\). Finally,
Proposition~\ref{prop:absolute-nonreal-gap} gives
\(\sqrt n\,|\lambda|>\gamma\) for every nonreal \(\lambda\) on a
set of area \(\pi\), including at the cutoff.
\end{proof}

\begin{proof}[Proof of Theorem~\ref{main:local-global}]
Proposition~\ref{el:ellipse} gives the strict ellipse comparison
at resonance, and Lemma~\ref{thm:full-continuity} extends it to a
two-sided neighbourhood. Theorem~\ref{thm:contrast-interval} and
Proposition~\ref{prop:st-certified-window} together give the
certified interval for \(\Omega_{12}\). The trial bound in
Section~\ref{sec:certificate} gives \(\lambda_{\mathrm R}(\Omega_{12},N)<5.1963\).
Proposition~\ref{prop:connected} transfers the comparisons and the
resonant bound by dilation.
\end{proof}

\section{Real disk optimality at large contrast}
\label{ev:section}

\begin{theorem}[Eventual real disk optimality]\label{ev:main}
There exists \(n_\infty>N\), independent of area, such that for
every \(A>0\) and \(n\ge n_\infty\), the area-\(A\) disk attains
\(M_A(n)\). Every real support minimiser is a radial disk state up to
translation and scalar normalisation. The disk is the unique first-real
minimiser among bounded open sets of area \(A\), up to translation.
\end{theorem}

\begin{proof}
We work at area \(\pi\). Suppose that sign-changing real minimisers
\(u_k\) exist at contrasts \(n_k\to\infty\). Normalise them by
\(I_1(u_k)=1\) and set \(t_k=n_kM_\pi(n_k)^2\).
Theorem~\ref{pe:real} gives \(u_k\in\mathcal U_\pi(t_k)\) and
\(t_k\to0\). Proposition~\ref{prop:envelope-slopes} then gives
strong \(H^2\) convergence along a subsequence after translation.
The buckling equality case in Lemma~\ref{lem:support-plate-buckling}
allows us to choose signs so that the limit is the positive
buckling mode \(u_D\). With \(I_1(u_D)=1\), it is
\[
 u_D(r)=\frac{J_0(j_{1,1}r)-J_0(j_{1,1})}
                 {-\sqrt{\pi\beta}\,J_0(j_{1,1})}
 \qquad(0\le r<1),
\]
extended by zero off the disk.

In particular \(I_2(u_k)-2t_kI_0(u_k)\to\beta>0\).
By Lemma~\ref{lem:uniform-moment-qm}, the fields satisfy the local
comparison with volume penalty
\(\Lambda_k=(I_2(u_k)-t_kI_0(u_k))/\pi\to\beta/\pi\)
and a uniform error bound. We divide \(u_k\) by
\(\sqrt{\Lambda_k}\) so that the volume penalty has coefficient one
and the error coefficients remain bounded. The interior trace of
\(\Delta u_D\) on the circle is \(\sqrt{\beta/\pi}\), so the
rescaled limit has trace one for its Laplacian and is positive in
the disk. Lemma~\ref{lem:uniform-qm-positivity} now gives positivity
throughout the canonical open sets for all sufficiently large \(k\).
This contradicts the choice of \(u_k\).

Thus all real minimising states are one-signed for sufficiently large \(n\).
The support comparison in Proposition~\ref{prop:large-positive-comparison}
gives \(M_\pi(n)\ge\ell(n)\), with equality on the disk, and identifies
the attaining fields with the radial disk state. For a bounded open
set attaining \(M_\pi(n)\), the continuous zero extension of a real
eigenfield is strictly one-signed throughout a disk of area \(\pi\).
The zero extension vanishes pointwise off the set, so the set
contains that open disk. A ball in the set about any point outside
the disk would add positive area. Hence the set equals the disk.
Dilation gives the conclusion for every \(A>0\).
\end{proof}

\section{A single transition for the first positive real value}
\label{sec:st-real-transition}

At area \(\pi\), Theorem~\ref{ev:main} and the parametrisation in
Theorem~\ref{pe:real} show that \(H_D\) and \(h_\pi\) agree at large
contrast. Can the disk lose optimality and then regain it as the
contrast decreases? To answer this, we compare the slopes wherever
the envelopes meet. Proposition~\ref{prop:envelope-slopes} gives
the one-sided slopes of \(h_\pi\) as the extreme \(I_0\) moments
of its normalised minimisers. We bound these moments by the disk
slope using a boundary estimate for a Helmholtz factor of the
clamped field.

\subsection{A sharp boundary estimate for real minimisers}
\label{sec:sharp-trace}

On a ball in the open set \(\mathcal O(u)\) of
\eqref{eq:filled-support}, the field \(u\) is already nonzero
almost everywhere. A perturbation supported in the ball therefore
preserves the area constraint.

\begin{theorem}\label{thm:sharp-trace}
Fix \(t>0\) and let \(u\) attain \(h_\pi(t)\) with \(I_1(u)=1\).
Since \(h_\pi(t)>2\sqrt t\) by Proposition~\ref{pe:properties}, the
equation \(z^2-h_\pi(t)z+t=0\) has two positive roots \(x<y\).
Define
\[
 \Lambda=\frac{I_2(u)-tI_0(u)}{\pi}.
\]
Then \(u\in W^{2,\infty}(\R^2)\), \(\Lambda\ge0\), and
\(w=(\Delta+y)u\) is analytic in \(\mathcal O(u)\). Moreover,
\begin{equation}\label{eq:sharp-boundary-trace}
 \limsup_{\delta\downarrow0}\ 
 \sup_{\substack{z\in\mathcal O(u)\\
     \dist(z,\partial\mathcal O(u))<\delta}}
       |w(z)|\le\sqrt{\Lambda}.
\end{equation}
\end{theorem}

\begin{proof}
Set \(h=h_\pi(t)\), \(Q(v)=I_2(v)-hI_1(v)+tI_0(v)\), and denote
the polarisation by \(Q(\cdot,\cdot)\). We have
\(|\{u\ne0\}|=\pi\) and \(Q(u)=0\), while \(Q\ge0\) on real
\(H^2(\R^2)\) fields whose nonzero sets have measure at most \(\pi\).
For \(0<s<1\), the field \(u(\cdot/s)\) is admissible and has form
\(s^{-2}I_2(u)-hI_1(u)+ts^2I_0(u)\). Its left derivative at \(s=1\)
is nonpositive, so \(\Lambda\ge0\).

We may vary \(u\) by any test function supported in \(\mathcal O(u)\)
because \(u\ne0\) almost everywhere there. Polarising gives
\((\Delta+x)(\Delta+y)u=0\) in \(\mathcal O(u)\). Thus
\((-\Delta-x)w=0\) there and \(w\) is analytic.

We now replace \(u\) on a ball \(B=B_r(p)\) with \(r\) sufficiently
small. Let \(v_B\) solve \((\Delta^2+h\Delta+t)v_B=0\) in \(B\)
with \(v_B-u\in H_0^2(B)\), and extend it by \(u\) off \(B\).
For \(\psi\in H_0^2(B)\), the ball Poincaré inequalities give
\[
 Q(\psi)\ge (1-Cr^2)\|\Delta\psi\|_2^2,\qquad
 \|\psi\|_2\le Cr^2\|\Delta\psi\|_2.
\]
Coercivity gives a unique \(v_B\). Set \(\psi=v_B-u\) and test
\(Q(\psi,\cdot)=-Q(u,\cdot)\) with \(\psi\) to bound
\(\|\Delta\psi\|_2\) uniformly. By orthogonality,
\(Q(v_B)=Q(u)-Q(\psi)=-Q(\psi)\). If \(a=|\{v_B\ne0\}|\) is
at most \(\pi\), then \(Q(v_B)\ge0\) and \(\psi=0\).
Otherwise \(0<a-\pi\le |B\cap\{u=0\}|\), so we dilate \(v_B\) to
support measure \(\pi\) and obtain
\begin{equation}\label{eq:trace-area-comparison}
 0\le I_2(v_B)-h\frac{\pi}{a}I_1(v_B)
                 +t\frac{\pi^2}{a^2}I_0(v_B).
\end{equation}
The \(L^2\) bound on \(\psi\) and integration by parts in the
gradient term give \(I_j(v_B)-I_j(u)=O(r^2)\) for \(j=0,1\).
Expanding the right-hand side of \eqref{eq:trace-area-comparison}
at \(a=\pi\) gives
\[
 Q(v_B)+(\Lambda+O(r^2))(a-\pi),
\]
since \(hI_1(u)-2tI_0(u)=\pi\Lambda\).
Set \(f_B=(\Delta+y)v_B\) on \(B\). The replacement bounds are
\begin{equation}\label{eq:trace-sharp-defect}
 \begin{split}
 \|D^2(u-v_B)\|_{L^2(B)}^2
    &\le(\Lambda+Cr^2)|B\cap\{u=0\}|,\\
 \|w-f_B\|_{L^2(B)}^2
    &\le(\Lambda+Cr^2)|B\cap\{u=0\}|,\qquad
 (-\Delta-x)f_B=0\quad\text{in }B .
 \end{split}
\end{equation}
On \(H_0^2(B)\) the global Hessian and Laplacian norms agree by
zero extension. The \(L^2\) Poincaré bound on \(\psi\) then gives
the second estimate after increasing \(C\). Both estimates are
uniform in the centre of \(B\).

\paragraph{Boundedness of the Hessian.}
To apply \cite[Theorem~1]{DPHN}, take \(\phi=(D^2u,u)\) and
\(\phi_B=(D^2v_B,v_B)\). By Sobolev locality,
\(\{\phi=0\}=\{u=0\}\) up to a null set. The first estimate
in \eqref{eq:trace-sharp-defect} and the ball Poincaré inequality
give \(\|\phi-\phi_B\|_{L^2(B)}^2\le C|B\cap\{\phi=0\}|\).
Multiplying both fields by the same fixed constant gives the
replacement estimate with coefficient one.

For the oscillation hypothesis of \cite[Theorem~1]{DPHN}, we
rescale by \(\widetilde\phi_B(z)=\phi_B(p+rz)\). Each component \(g\)
of \(\nabla\widetilde\phi_B\) solves
\((\Delta^2+r^2h\Delta+r^4t)g=0\). To obtain the uniform interior
bound \(\|g\|_{L^\infty(B_{1/2})}\le C\|g\|_{H^{-1}(B_1)}\),
apply \((1-\Delta)^2\) to successive cutoffs of \(g\). The commutator has order three and
the difference of the two operators has order at most two.
Inverting \((1-\Delta)^2\) on the plane gains four derivatives,
so three nested cutoffs take \(H^{-1}\) to \(H^2\) on an interior
ball. The planar embedding gives the estimate. Testing
\(\nabla\widetilde\phi_B\) against \(H_0^1(B_1)\) functions
bounds its negative norm by the \(L^2(B_1)\) deviation of
\(\widetilde\phi_B\) from its mean. Undoing the rescaling gives
a bound for \(r\|\nabla\phi_B\|_{L^\infty(B_{r/2}(p))}\) by a
constant times the root mean square oscillation of \(\phi_B\) on \(B\).

Fix a small radius \(r_0\) that works at every centre. In
\(B_{r_0}(p)\), the set \(F_\phi\) in
\cite[Theorem~1]{DPHN} consists of the points at which every
smaller ball contained in \(B_{r_0}(p)\) meets both \(\{\phi=0\}\)
and \(\{\phi\ne0\}\) in positive measure. If \(F_\phi\) is nonempty,
apply the theorem on the rescaled unit ball. Its right-hand side
is bounded in terms of the global \(H^2\) norm of \(u\)
and \(r_0\), uniformly on \(B_{r_0/2}(p)\). If \(F_\phi\) is empty, connectedness gives two cases. Either
\(\phi\) vanishes almost everywhere on \(B_{r_0}(p)\) and we use
locality, or \(\phi\) is nonzero almost everywhere there. In the
second case the ball lies in \(\mathcal O(u)\) and we use an
interior elliptic estimate. Thus \(D^2u\) is globally bounded. The planar \(H^2\) embedding bounds \(u\),
and comparison of directional derivatives with unit difference
quotients then bounds \(\nabla u\). We use the resulting
\(C^{1,1}\) representative below.

\paragraph{Vanishing of the zero-set measure.}
We next use the coefficient in \eqref{eq:trace-sharp-defect} to
control the zero-set measure on smaller balls. Suppose \(w_j=0\)
almost everywhere on a measurable set \(Z_j\subset B_1\),
\(w_j\to b\) in \(L^2(B_1)\), and \(|b|>\sqrt{\Lambda}\). For every ball \(B\subset B_1\) suppose
there is a replacement \(f_{j,B}\) satisfying
\begin{equation}\label{eq:trace-defect-abstract}
 (-\Delta-x_j)f_{j,B}=0,\qquad
 \|w_j-f_{j,B}\|_{L^2(B)}^2
       \le(\Lambda+o(1))|Z_j\cap B|,
\end{equation}
uniformly in \(B\), with \(x_j\to0\). Then
\begin{equation}\label{eq:trace-extinction}
 |Z_j\cap B_{1/4}|=0\qquad\text{for all sufficiently large }j.
\end{equation}
To see this, choose \(\sqrt{\Lambda}<\mu<|b|\) and \(\tau<1\)
so close to one that \(\Lambda<\mu^2\tau^2\). Choose \(K>0\)
with \(\Lambda<K^2<\mu^2\tau^2\), and use \(K^2\) on the right
of \eqref{eq:trace-defect-abstract} for large \(j\).

Fix \(q\in B_{1/4}\), \(R_0=1/2\), and set \(R_k=\tau^k R_0\),
\(f_k=f_{j,B_{R_k}(q)}\) and
\(e_k=|Z_j\cap B_{R_k}(q)|/(\pi R_k^2)\).
Set \(\theta=K^2/(\mu^2\tau^2)<1\). If \(|f_k|\ge\mu\) on
\(B_{R_{k+1}}(q)\), the defect estimate restricted to \(Z_j\) there
gives \(e_{k+1}\le\theta e_k\). The difference \(f_{k+1}-f_k\)
solves the same Helmholtz equation on \(B_{R_{k+1}}(q)\). Its
\(L^2\) norm is at most
$
 K\sqrt{\pi}\bigl(R_{k+1}\sqrt{e_{k+1}}+R_k\sqrt{e_k}\bigr).
$
The interior \(L^2\)-to-sup estimate on \(B_{R_{k+2}}(q)\) therefore
bounds the difference by \(C_\tau\sqrt{e_k}\) there if the
density contraction holds. The constant is uniform in \(j,k,q\).

The initial density is small uniformly in \(q\), since
\(|Z_j|\le |b|^{-2}\|w_j-b\|_2^2\to0\) and hence \(e_0=o(1)\).
The defect estimate gives \(\|f_0-b\|_{L^2(B_{R_0}(q))}=o(1)\)
uniformly as well. The interior estimate for
\((-\Delta-x_j)(f_0-b)=x_jb\) upgrades this to uniform convergence
on \(B_{R_1}(q)\). For large \(j\), the difference
between \(\inf_{B_{R_1}(q)}|f_0|\) and \(\mu\) thus exceeds
\(C_\tau\sqrt{e_0}/(1-\sqrt\theta)\). The successive difference
estimates sum to at most this last quantity. Inductively
\(|f_k|\ge\mu\) on every \(B_{R_{k+1}}(q)\) and
\(e_k\le\theta^k e_0\). This estimate holds at every centre
\(q\in B_{1/4}\) for all sufficiently large \(j\). Thus \(Z_j\)
has no density-one point in \(B_{1/4}\), and the Lebesgue density
theorem gives \eqref{eq:trace-extinction}.

Rescaling \eqref{eq:trace-sharp-defect} gives this estimate for
\(U_j(z)=r_j^{-2}u(p_j+r_j z)\) as \(r_j\to0\), with
\(w_j=(\Delta+r_j^2y)U_j\), \(Z_j=\{U_j=0\}\), and \(x_j=r_j^2x\).
We will also use it for quadratic rescalings of an exact minimiser
\(V\) of
\begin{equation}\label{eq:trace-model}
 \mathcal E_\Lambda(V;B)=\int_B|\Delta V|^2+
                    \Lambda|\{V\ne0\}\cap B| .
\end{equation}
In this case use the biharmonic replacement in \(B\). Orthogonality
in the Laplacian norm and minimality give a squared replacement
defect at most \(\Lambda|B\cap\{V=0\}|\). Here \(w_j\) is the
Laplacian of the rescaled field and \(x_j=0\).

\paragraph{Compactness under quadratic rescaling.}
If \(u(p_j)=|\nabla u(p_j)|=0\) and \(r_j\downarrow0\), then
\(U_j\) is uniformly bounded in \(C^{1,1}\) on each fixed ball.
We show that a subsequence converges in \(H^2_{\rm loc}\) to a
global minimiser \(V\) of \eqref{eq:trace-model}, with
\(\mathbf 1_{\{U_j\ne0\}}\to\mathbf 1_{\{V\ne0\}}\) in
\(L^1_{\rm loc}\) if \(\Lambda>0\).

Fix a ball \(G\) in rescaled coordinates and replace
\(U_j\) on it by a field \(V_j^*\) with
\(V_j^*-U_j\in H_0^2(G)\) and bounded \(H^2(G)\) norm.
The corresponding competitor \(v\) in the original coordinates
has \(a=|\{v\ne0\}|=\pi+O(r_j^2)\). We scale it to area \(\pi\)
as in \eqref{eq:trace-area-comparison}. Expanding for either sign
of \(a-\pi\) gives
\[
 0\le Q(v)+\Lambda(a-\pi)+O(r_j^4).
\]
For the first-order coefficient, the integration-by-parts estimate
of \(I_1(v)-I_1(u)\) is \(O(r_j^3)\), since the perturbation has
\(L^2\) norm \(O(r_j^3)\) and uniformly bounded Laplacian norm.
The \(I_0\) error has the same bound. On the physical copy of
\(G\), the gradient and mass terms of \(Q\) have sizes \(O(r_j^4)\)
and \(O(r_j^6)\). Dividing by \(r_j^2\) now gives
\[
 \mathcal E_\Lambda(U_j;G)
 \le \mathcal E_\Lambda(V_j^*;G)+O(r_j^2),
\]
uniformly for the indicated bounded competitors.

Along a subsequence, \(U_j\) converges to \(V\) in local \(C^1\)
and weakly in local \(H^2\). To bound the energy on \(B_s\) from
above, test with a competitor equal to \(V\) on \(B_s\) and to
\(U_j\) outside \(B_{s+\varepsilon}\), joined by a smooth cutoff.
For fixed \(\varepsilon\), the \(C^1\) convergence makes the cutoff
derivative terms tend to zero. The uniform Hessian bound controls
the remaining annulus energy by a constant times its area. Letting \(\varepsilon\downarrow0\) yields
\(\limsup_j\mathcal E_\Lambda(U_j;B_s)\le
\mathcal E_\Lambda(V;B_s)\).
For the lower bound, weak lower semicontinuity controls the
Laplacian energy and Fatou's lemma controls the nonzero-set measure.
The upper bound therefore gives strong convergence of the Laplacians
in \(L^2(B_s)\). Applying an interior cutoff and using equality
of the global Hessian and Laplacian norms gives strong local \(H^2\)
convergence. If \(\Lambda>0\),
the nonzero-set measures converge as well. Every point of \(\{V\ne0\}\)
eventually belongs to \(\{U_j\ne0\}\), so the indicators converge in
local \(L^1\).

To prove minimality, take any real \(H^2_{\rm loc}\) competitor
\(V^*\) with \(V^*-V\) compactly supported in \(B_s\). Use
\(V^*\) on \(B_s\) and join it to \(U_j\) across
\(B_{s+\varepsilon}\setminus B_s\). Since \(V^*=V\) near
\(\partial B_s\), the annulus estimate uses only \(V\) and \(U_j\).
For fixed \(\varepsilon\) the competitors have uniformly bounded
\(H^2(B_{s+\varepsilon})\) norm. Letting \(j\to\infty\) and then
\(\varepsilon\downarrow0\) gives
\(\mathcal E_\Lambda(V;B_s)\le\mathcal E_\Lambda(V^*;B_s)\).
For a perturbation in \(H_0^2(B)\), extend it by zero, test
minimality on a larger ball and cancel the energy outside \(B\). The
compactness argument applies to quadratic rescalings of an
exact minimiser of \eqref{eq:trace-model} with globally bounded
Hessian, using exact minimality in place of the rescaled inequality.

\paragraph{The boundary bound.}
The Hessian bound makes the left-hand side \(M\) of
\eqref{eq:sharp-boundary-trace} finite. Suppose \(M>\sqrt{\Lambda}\).
Choose \(z_j\in\mathcal O(u)\) approaching the boundary with
\(|w(z_j)|\to M\), and choose a nearest boundary point \(p_j\)
for each \(z_j\). Set \(r_j=|z_j-p_j|\). Both \(u\) and \(\nabla u\)
vanish at \(p_j\). Pass to a subsequence on which the directions
\(e_j=(z_j-p_j)/r_j\) converge to \(e\) and \(w(z_j)\to b\),
where \(|b|=M\). By the preceding compactness, the rescalings
\(U_j\) converge strongly in \(H^2_{\rm loc}\) to a global
minimiser \(V\) of \eqref{eq:trace-model} with globally bounded
Hessian.

Locality gives \(w=0\) almost everywhere outside \(\mathcal O(u)\).
For points of \(\mathcal O(u)\) in a physical ball of radius
\(Lr_j\) about \(p_j\), the distance to the boundary is at most
\(Lr_j\). It follows by strong convergence and
\(r_j^2yU_j\to0\) locally that \(|\Delta V|\le M\) almost everywhere.
Since \(B_{r_j}(z_j)\subset\mathcal O(u)\), the rescaled fields
\((\Delta+r_j^2y)U_j\) solve a Helmholtz equation with coefficient
\(r_j^2x\) on \(B_1(e_j)\). Interior estimates and strong \(L^2\)
convergence give \(\Delta V(e)=b\) and harmonicity of \(\Delta V\)
on \(B_1(e)\). The strong maximum principle yields
\(\Delta V=b\) throughout that ball.

If \(\Delta V=b\) almost everywhere on \(B_1\) centred at the origin,
strong convergence gives \((\Delta+r_j^2y)U_j\to b\) in \(L^2(B_1)\).
By \eqref{eq:trace-extinction}, \(|B_{r_j/4}(p_j)\cap\{u=0\}|=0\)
for all large \(j\). This contradicts \(p_j\notin\mathcal O(u)\).
In particular \(\Lambda=0\) is impossible. In that case the global
minimiser \(V\) is biharmonic and its bounded Laplacian is constant
on \(\R^2\), hence equal to \(b\).
Suppose henceforth that \(\Lambda>0\). On each ball in
\(\mathcal O(V)\), unrestricted perturbations give biharmonicity,
as in the proof for \(u\). Also \(B_1(e)\subset\mathcal O(V)\),
because \(\Delta V=b\ne0\) there and Sobolev locality forces the
zero set there to be null. On its connected component \(C\)
in \(\mathcal O(V)\) we have \(\Delta V=b\), by unique continuation.

Let \(V_C\) be \(V\) on \(C\) and zero outside. The value and
gradient vanish on \(\partial C\), which is contained in
\(\partial\mathcal O(V)\). The zero extension is \(C^{1,1}\). Intersecting a segment with
\(\partial C\) gives the Lipschitz bound for the gradient across
the boundary. Quadratic vanishing of \(V\) gives differentiability
there. Consequently
\[
 \Delta(V_C/b)=\mathbf 1_C \quad\text{in }\R^2,\qquad
 V_C=|\nabla V_C|=0 \quad\text{on }C^c .
\]
If \(C^c\) is null, then \(\Delta V=b\) almost everywhere on the
plane, giving the same contradiction.

The obstacle theorem requires \(C^c\) to have nonempty interior.
Suppose its interior were empty. A Lebesgue density point \(p\)
of \(C^c\) would then lie on \(\partial C\). On \(B_r(p)\),
\(\sup\dist(\cdot,C^c)=o(r)\), since a ball in \(C\) of
radius comparable to \(r\) would contradict density in \(B_{2r}(p)\).
The \(C^{1,1}\) estimate and zero jet on \(C^c\) imply
\(\sup_{B_r(p)}|V_C|=o(r^2)\).
But \(F=V_C/b\) is subharmonic everywhere and
cannot have a local maximum at \(p\), because every ball about
\(p\) meets \(C\) in positive measure. Choose \(z\in C\cap
B_{r/2}(p)\) with \(F(z)>0\). The harmonic function
\(F(\cdot)-|\cdot-z|^2/4\) on \(C\cap B_{r/2}(z)\)
is nonpositive on its portion of \(\partial C\). Its maximum
on the spherical portion is at least \(F(z)\), so
\(\sup_{B_r(p)} F\ge r^2/16\), a contradiction.

Apply the global no-sign obstacle theorem \cite[Theorem~II]{CKS}
to \(F=V_C/b\), translating a point of \(\partial C\) to the origin.
Its hypotheses follow from the distributional equation, the
vanishing of the value and gradient on \(C^c\), the nonempty
interior of \(C^c\), and quadratic growth. The theorem gives \(F\ge0\) and a
positive semidefinite Hessian on \(C\). Since the Hessian
vanishes almost everywhere on \(C^c\) by locality, \(F\) is
convex on the plane. Its zero set is convex, has interior and
equals the closure of its interior. Every ball in \(C\) has
null intersection with that zero set, since \(\Delta F=1\)
on \(C\). Thus \(C^c=\{F=0\}\) is convex.
Choose a point \(p\in\partial C\) where this convex set has a
tangent line, which exists by local Lipschitz graph
parametrisation of a proper closed convex set with interior.
At \(p\), the rescaled \(C\) tends locally in measure to a half-plane
and the Laplacians of the rescaled \(V\) equal \(b\) on the
corresponding rescaled components.

If the lower density of \(\mathcal O(V)\) at \(p\) is less than
one, apply \cite[Theorem~4 and Proposition~25]{LN2026} to the
exact minimiser \(V/\sqrt{\Lambda}\) of the unit-penalty energy.
The canonical open set \(\{V\ne0\}\cup\{|\nabla V|\ne0\}\) lies
in \(\mathcal O(V)\) and agrees with it almost everywhere by the
properties of \eqref{eq:filled-support}. Every ball about
\(p\in\partial\mathcal O(V)\) therefore meets the canonical set,
so \(p\) is on its boundary and the two densities agree.
The quadratic blow-up is flat or angular. For the flat profile,
the Laplacian is bounded by one. For the angular profile, the
Laplacian is homogeneous of degree zero and harmonic on the
sector, with opposite unit traces on its two sides. It is
therefore affine in the angle, has absolute value at most one
on the sector, and vanishes off the sector. After restoring the amplitude, either blow-up
has \(|\Delta|\le\sqrt{\Lambda}\). This contradicts the value
\(b\) on the tangent half-plane, which passes to the limit by
the strong \(H^2_{\rm loc}\) compactness just proved.

It follows that \(\mathcal O(V)\) has density one at \(p\).
Take a quadratic blow-up of \(V\) at \(p\). Strong convergence of
the indicators gives a nonzero set of full measure. Compactly
supported additive perturbations therefore give the biharmonic
equation on the plane. Its Laplacian is bounded, so Liouville's
theorem makes it constant. The tangent half-plane identifies the
constant as \(b\). Apply \eqref{eq:trace-extinction} to this
rescaling sequence of \(V\) at radii \(s_j\downarrow0\).
It gives \(|B_{s_j/4}(p)\cap\{V=0\}|=0\) for all large \(j\).
Thus \(p\in\mathcal O(V)\), contradicting
\(p\in\partial C\subset\partial\mathcal O(V)\).
\end{proof}

\subsection{The moment comparison and the real transition}
\label{sec:st-real-comparison}

\begin{proposition}[A moment bound from the sharp trace]
\label{prop:st-moment-comparison}
Fix \(t>0\) and let \(u\) attain \(h_\pi(t)\) with \(I_1(u)=1\).
Let \(0<x<y\) satisfy \(x+y=h_\pi(t)\) and \(xy=t\).
If \(x<\alpha\), then
\begin{equation}\label{eq:st-moment-comparison}
 I_0(u)\le \Phi(t,h_\pi(t)),\quad
 R(x)=1+\frac{J_1(\sqrt x)^2}{J_0(\sqrt x)^2},\quad
 \Phi(t,x+y)=\frac{(y-x)+(x+y)R(x)}
                  {y(y-x)+2xyR(x)} .
\end{equation}
For \(0<t<t_N\), \(\Phi(t,H_D(t))=H_D'(t)\). In particular,
at a contact in this interval, equality in the moment inequality
holds exactly for the normalised radial disk field up to sign and
translation.
\end{proposition}

\begin{proof}
Take \(G=\mathcal O(u)\). By Theorems~\ref{thm:real-attainment}
and~\ref{pe:real}, the canonical open set of \(u\) is bounded and
has area \(\pi\). The set \(G\) contains it, lies in its closure,
and agrees with it up to a null set. Hence \(G\) is bounded,
has area \(\pi\), and \(u\in H_0^2(G)\). For \(w=(\Delta+y)u\),
the Euler equation gives \((\Delta+x)w=0\) in \(G\).
Let \(\Lambda=(I_2(u)-tI_0(u))/\pi\).

Let \(L_G\) be the Dirichlet Laplacian on \(G\) and define
\[
 W_G=1+x(L_G-x)^{-1}1 .
\]
The Faber--Krahn bound \(\lambda_1^D(G)\ge\alpha>x\) lets
us test the resolvent equation against the negative part to obtain
\(W_G\ge1\). In the interior, \(W_G\) is smooth and solves
\((-\Delta-x)W_G=0\). For each \(\varepsilon>0\), the positive
parts \((\pm w-(\sqrt{\Lambda}+\varepsilon)W_G)_+\) vanish near
the boundary by \eqref{eq:sharp-boundary-trace} and \(W_G\ge1\).
We can therefore use them as compactly supported \(H^1\) tests.
The lower bound on \(\lambda_1^D(G)\) shows they vanish throughout
\(G\). Sending \(\varepsilon\downarrow0\) gives
\begin{equation}\label{eq:st-resolvent-majorant}
 |w|\le \sqrt{\Lambda}W_G .
\end{equation}
If \(\Lambda=0\), this would give \(w=0\) on \(G\). The zero
extension would solve \((\Delta+y)u=0\) on \(\R^2\) because
its weak Laplacian vanishes almost everywhere outside \(G\).
The Fourier transform forces \(u=0\), contrary to \(I_1(u)=1\).
Thus \(\Lambda>0\) in the range \(x<\alpha\).

We compare \(W_G\) with the disk solution one iterate at a time.
Take \(K_G=L_G^{-1}\), \(W_{G,0}=1\), and
\(W_{G,m+1}=1+xK_GW_{G,m}\), and use the same iteration on \(\D\).
Let \(f^*\) denote the symmetric decreasing rearrangement of
\(f\ge0\) from \(G\) onto \(\D\). Both Dirichlet inverses preserve
positivity.
If \(W_{G,m}^*\le W_{\D,m}\), Talenti's comparison for the Poisson
equation on \(G\) \cite[Theorem~1]{Talenti} and positivity of
\(K_{\D}\) give
\[
 (K_G W_{G,m})^*\le K_{\D}(W_{G,m}^*)
                     \le K_{\D}W_{\D,m}.
\]
On equal-area sets, rearrangement commutes with multiplying by
\(x\) and adding one. Applying this transformation gives the
induction step. The Neumann
series converge in \(L^2\) since \(x<\alpha\). Rearrangement is
nonexpansive in \(L^2\), so \(W_G^*\le W_{\D}\), where
\[
 W_{\D}(r)=\frac{J_0(\sqrt x\,r)}{J_0(\sqrt x)},\qquad
 \|W_{\D}\|_2^2=\pi R(x).
\]
The last identity is the Bessel square integral.

Suppose \(G\) differs from every translated disk by a set of
positive measure. We apply Talenti to each power \(K_G^m1\) to
compare the integrals of the Neumann series term by term.
The term \(m=1\) is strictly smaller by the equality case of the
Saint--Venant torsion inequality \cite[Eq.~(2.5)]{BDV2015}, since
sets of zero capacity have zero measure. It follows that
\(\int_G W_G<\int_{\D}W_{\D}\), and the pointwise rearrangement
bound makes the \(L^2\) comparison strict.

Using \(I_2+tI_0=x+y\) and \(I_1=1\) gives
\[
 \|w\|_2^2=(y-x)(yI_0(u)-1),\qquad
 \pi\Lambda=x+y-2tI_0(u).
\]
Inserting these identities in the bound
\(\|w\|_2^2\le\pi\Lambda R(x)\) from \eqref{eq:st-resolvent-majorant}
gives \eqref{eq:st-moment-comparison}. To evaluate
\(\Phi(t,H_D(t))\), take the radial field \(u_{\mathrm{rad}}\) of
Section~\ref{sec:fixed-disk-envelope}, with \(u_{\mathrm{rad}}''(1)=1\).
Then \((\Delta+Y(t))u_{\mathrm{rad}}=W_{\D}\) with parameter
\(x=X(t)\). The explicit moments \eqref{eq:st-radial-moments} give
\(I_2(u_{\mathrm{rad}})-tI_0(u_{\mathrm{rad}})=\pi\). Thus the disk
attains equality in the resolvent comparison at \((X(t),Y(t))\).
After scaling to \(I_1=1\), equality gives
\(\Phi(t,H_D(t))=I_0(u_{\mathrm{rad}})/I_1(u_{\mathrm{rad}})=H_D'(t)\).

Equality at a contact forces \(G\) to agree almost everywhere
with a translated disk. The global \(H^2\) field vanishes almost
everywhere off that disk, so it belongs to the disk's clamped
space and minimises the fixed-disk envelope. The eigenspace is
one-dimensional, and the radial field has canonical open support
equal to the disk.
\end{proof}

\begin{theorem}[Transition for the first positive real value]
\label{thm:st-real-transition}
There is a unique \(n_{\mathrm{c,R}}>5.281738\) such that for every
\(A>0\),
\[
 \begin{aligned}
 M_A(n)&<\lambda_{\mathrm R}(B_A,n) &&(N<n<n_{\mathrm{c,R}}),\\
 M_A(n)&=\lambda_{\mathrm R}(B_A,n) &&(n\ge n_{\mathrm{c,R}}).
 \end{aligned}
\]
For \(n>n_{\mathrm{c,R}}\), the area-\(A\) disk is the unique
minimiser among bounded open sets of area \(A\), up to translation.
\end{theorem}

\begin{proof}
Normalise the area to \(\pi\). Let \(F=H_D-h_\pi\ge0\) on
\((0,t_N)\). By Theorem~\ref{pe:real}, \(k_\pi(t_\pi(n))=(n+1)/\sqrt n\).
The disk identity \(H_D(t_D(n))=(n+1)\ell(n)\) then gives
\[
 \frac{F(t_D(n))}{\sqrt{t_D(n)}}
 =k_\pi(t_\pi(n))-k_\pi(t_D(n)).
\]
The strict decrease of \(k_\pi\) in Proposition~\ref{pe:properties}
makes the contact condition \(F(t_D(n))=0\) equivalent to
\(t_\pi(n)=t_D(n)\), or \(M_\pi(n)=\ell(n)\). If \(F(t_D(n))>0\),
then \(t_\pi(n)<t_D(n)\) and \(M_\pi(n)<\ell(n)\).
Fix a contact \(t_0\in(0,t_N)\). Its factors satisfy
\(0<X(t_0)<\alpha\) and \(Y(t_0)>X(t_0)\). Choose a closed
neighbourhood of \(t_0\) on which the roots of \(z^2-vz+t=0\)
remain distinct with the smaller root below \(\alpha\), for
every \(v\) between \(h_\pi(t)\) and \(H_D(t)\). On this compact
range \(\Phi(t,v)\) is smooth. Hence for some \(C\),
\[
 \Phi(t,h_\pi(t))\le \Phi(t,H_D(t))+C F(t)=H_D'(t)+CF(t).
\]
At almost every \(t\) of that neighbourhood, \eqref{eq:envelope-slopes} and
Proposition~\ref{prop:st-moment-comparison} give \(F'(t)\ge-CF(t)\).
It follows by absolute continuity that \(e^{Ct}F(t)\) is nondecreasing
on the neighbourhood. In particular \(F(t)=0\) immediately to the
left of each zero \(t_0\).

Once \(F(s)>0\), it cannot return to zero. A first zero to the
right would have positive values immediately to its left. The
zero set is thus an initial interval. It is nonempty by the
large-contrast result in Theorem~\ref{ev:main}, and excludes
\(t_D(5.281738)\) by Proposition~\ref{prop:st-certified-window}.
By continuity the zero set is \((0,t_{\mathrm{c,R}}]\), with
\(0<t_{\mathrm{c,R}}<t_D(5.281738)\). Set
\(n_{\mathrm{c,R}}=t_D^{-1}(t_{\mathrm{c,R}})\).
Since \(t_D\) decreases with \(n\), the disk minimises for
\(n\ge n_{\mathrm{c,R}}\).

For \(0<t<t_{\mathrm{c,R}}\), the derivatives \(h_\pi'(t)\) and
\(H_D'(t)\) agree. By \eqref{eq:envelope-slopes}, every normalised
attaining state has \(I_0\) equal to this derivative. The equality
case of Proposition~\ref{prop:st-moment-comparison} identifies
these states with the radial disk state. A real
eigenfield on a bounded open set that attains \(M_\pi(n)\) is an
attainer in the support problem after zero extension and
normalisation, by Theorems~\ref{thm:real-attainment} and~\ref{pe:real}.
Its continuous extension vanishes off the set and is strictly
one-signed on the disk. The set contains the disk and, since both
are open and have the same area, equals it. Dilation gives the
general-area assertion.
\end{proof}

\begin{corollary}[Ties at the real transition]
\label{cor:st-real-ties}
Let \(t_{\mathrm{c,R}}=t_D(n_{\mathrm{c,R}})\). At contrast
\(n_{\mathrm{c,R}}\) and area \(\pi\), the disk attains the real
minimum. Every real attaining state \(u\) with \(I_1(u)=1\) outside
the sign and translation orbit of the disk state changes sign and
satisfies \(I_0(u)<H_D'(t_{\mathrm{c,R}})\). Such a state exists exactly
when \(h_\pi\) has a strict downward jump in slope at \(t_{\mathrm{c,R}}\).
\end{corollary}

\begin{proof}
The envelopes meet at \(t_{\mathrm{c,R}}\), so the radial disk
state attains the minimum. By the equality case of
Proposition~\ref{prop:large-positive-comparison}, every one-signed
attainer is the disk state up to sign and translation.
Proposition~\ref{prop:st-moment-comparison} gives
\(I_0(u)<H_D'(t_{\mathrm{c,R}})\) for every other state.
The left derivative equals
\(H_D'(t_{\mathrm{c,R}})\), since equality holds throughout
\((0,t_{\mathrm{c,R}}]\).
The right derivative equals the smallest moment in the attaining
set by \eqref{eq:envelope-slopes}, which proves the equivalence.
\end{proof}

\section{The transition for the full spectrum}
\label{sec:st-full}

Once the disk minimises the first positive real eigenvalue, only a
nonreal eigenvalue can improve on its least modulus. To see how
such an eigenvalue moves as \(n\) decreases, fix a bounded open
set \(\Omega\). With \(\mu=\sqrt n\,\lambda\) and
\(c=c(n)=(n+1)/(2\sqrt n)\), the weak pencil \eqref{eq:q} becomes
\[
 S_c(\mu)=\mathcal A-2c\mu\mathcal B+\mu^2\mathcal C,
\]
where \(\mathcal A\), \(\mathcal B\), and \(\mathcal C\) are the
plate, gradient, and mass forms on \(H_0^2(\Omega)\), respectively.
Let \(\Gamma_j=\Gamma_j(\Omega)\) be the plate eigenvalues. In
these variables the squared disk modulus is \(t_D(n)\).

\begin{lemma}[Contrast derivative of a low nonreal value]
\label{lem:st-complex-derivative}
Let \(\mu\) be a nonreal characteristic value of \(S_c\) at \(c>0\).
If \(s=|\mu|^2<\Gamma_2\) and
\(\Gamma_1\Gamma_2>s^2\), then \(\mu\) is algebraically simple and its
local analytic branch satisfies \(\mathrm d|\mu|^2/\mathrm dc>0\).
\end{lemma}

\begin{proof}
For an eigenfield \(u\), the real and imaginary parts of the form
identity give \(I_2(u)=sI_0(u)\) as in \eqref{eq:complex-identities}.
Hence \(s\ge\Gamma_1\). At equality \(u\) is a first plate mode.
Subtracting its plate equation from the pencil equation gives
\(2c\mu\Delta u+(\Gamma_1+\mu^2)u=0\) in \(\Omega\).
Since \(u\in H_0^2(\Omega)\), zero extension commutes with its
Laplacian, so the same equation holds in \(\R^2\). The Fourier
transform would then give \(u=0\). We conclude that
\(\Gamma_1<s<\Gamma_2\) and that \(\Gamma_1\) is simple.
If the complex kernel had dimension at least two, it would contain
a nonzero vector orthogonal to the first plate mode. The plate
min--max principle would give \(I_2(u)\ge\Gamma_2 I_0(u)\) for that
vector, contradicting the Hermitian identity.

The derivative of the pencil involves bilinear moments of the
complex field. To estimate them, choose a real first plate mode
\(e_1\) with \(I_0(e_1)=1\). Its coefficient in \(u\) is nonzero
since \(s<\Gamma_2\). Scale \(u\) to \(u=e_1+a+ib\), with \(a,b\)
real and orthogonal to \(e_1\) in \(L^2(\Omega)\). Let \(G\) be the
\(L^2\) Gram matrix of \((a,b)\) and \(E\) the Gram matrix for
\(\mathcal A-s\mathcal C\).
The Hermitian identity and the plate gap give
\[
 \operatorname{tr}E=\delta,\qquad 0\le G\le E/g,\qquad
 \delta=s-\Gamma_1,\quad g=\Gamma_2-s.
\]
The matrix inequalities are in the positive semidefinite order. If
\(E_{22}=0\), then \(b=0\). The imaginary part of the pencil equation
for the real field \(u\) gives \(c\mathcal Bu=\Rea(\mu)\mathcal Cu\).
Substitution gives \(\mathcal Au=s\mathcal Cu\), which contradicts
\(\Gamma_1<s<\Gamma_2\). Thus \(B=E_{22}>0\).

Set \(k=E_{12}/B\), \(v=B(1+k^2)\) and
\[
 K=\begin{pmatrix}1&-k\\-k&-1\end{pmatrix}.
\]
Positivity of \(E\) gives \(0<v\le\delta\). The matrix
\(E^{1/2}K E^{1/2}\) has trace \(\delta-2v\) and determinant
\(-v(\delta-v)\), hence eigenvalues \(-v\) and \(\delta-v\).
Define \(Z=gE^{-1/2}GE^{-1/2}\) on the range of \(E\) and extend it
by zero on \(\ker E\). Then \(0\le Z\le \mathrm{Id}_{\R^2}\) and
\begin{equation}\label{eq:st-gram-bound}
 \operatorname{tr}(KG)
   =g^{-1}\operatorname{tr}(E^{1/2}K E^{1/2}Z)\ge -v/g .
\end{equation}

For the bilinear moments \(M=\int_\Omega u^2\) and
\(P=\int_\Omega(\Delta u)^2\), the normalisation gives
\[
 M=1+G_{11}-G_{22}+2iG_{12},\qquad P-sM=-2B+2iBk .
\]
Substitution of \eqref{eq:st-gram-bound} gives
\begin{align}
 s^2|M|^2-|P|^2
 =4B\bigl(s(1+\operatorname{tr}(KG))-v\bigr)
 \ge 4B\bigl(s-(1+s/g)\delta\bigr)
   =\frac{4B}{g}\bigl(\Gamma_1\Gamma_2-s^2\bigr)>0.
 \label{eq:st-bilinear-gap}
\end{align}
For \(L=\int_\Omega\nabla u\cdot\nabla u\), the bilinear form identity
is \(P-2c\mu L+\mu^2M=0\). The bilinear pairing with the pencil
derivative at \(\mu\) is
\[
 2\mu M-2cL=(\mu^2 M-P)/\mu\ne0.
\]
A generalised eigenvector would solve
\(S_c(\mu)v=-\partial_\mu S_c(\mu)u\). Pairing bilinearly with \(u\)
gives zero on the left by symmetry, while \eqref{eq:st-bilinear-gap}
makes the right-hand side nonzero. Since the kernel is
one-dimensional, analytic Fredholm reduction gives algebraic
simplicity.

Differentiating the simple branch with respect to \(c\) and pairing
bilinearly with \(u\) gives \(\mu'(2\mu M-2cL)=2\mu L\). Therefore
\[
 \Rea\frac{\mu'}{\mu}
 =\Rea\frac{P+\mu^2M}{c(\mu^2M-P)}
 =\frac{s^2|M|^2-|P|^2}{c|\mu^2M-P|^2}>0.
\]
Multiplication by \(2s\) gives the derivative of \(|\mu|^2\).
\end{proof}

\begin{proposition}[Uniform plate gap in the real disk range]
\label{prop:st-uniform-product}
Let \(n\ge n_{\mathrm{c,R}}\) and let \(\Omega\) be a bounded open
set of area \(\pi\). Each nonreal characteristic value with
\(s=n|\lambda|^2\le t_D(n)\) satisfies \(s<\Gamma_2(\Omega)\) and
\(\Gamma_1(\Omega)\Gamma_2(\Omega)>s^2\).
\end{proposition}

\begin{proof}
Proposition~\ref{prop:st-certified-window} excludes such values
for \(n\ge n_{\mathrm{pl}}\). For
\(n_{\mathrm{c,R}}\le n<n_{\mathrm{pl}}\), let \(T=t_D(n)\).
Since \(n_{\mathrm{c,R}}>5.281738\), the same proposition and
monotonicity of \(t_D\) give \(\gamma^2<T<142\), where
\(\gamma^2=\Gamma_1(\D)\). The real comparison
\(h_\pi(T)=H_D(T)\) from Theorem~\ref{thm:st-real-transition}
then gives a bound on the second plate eigenvalue. Since
\(|\Omega|=\pi\), the real and imaginary parts of a clamped
field satisfy the support constraint after zero extension.
The envelope inequality gives
\[
 I_2(w)\ge H_D(T)I_1(w)-T I_0(w).
\]
Every two-dimensional subspace of \(H_0^2(\Omega)\) contains a
nonzero field \(w\) orthogonal in \(L^2\) to a first Dirichlet
eigenfunction. For this field \(I_1(w)\ge\lambda_2^D(\Omega)I_0(w)\),
and Lemma~\ref{lem:krahn-two-support} gives
\(\lambda_2^D(\Omega)\ge2\alpha\). The plate min--max principle gives
\[
 \Gamma_2(\Omega)\ge 2\alpha H_D(T)-T .
\]
By \eqref{eq:st-endpoint-slope}, \(H_D'(T)\ge(\alpha+\zeta)/(2\alpha\zeta)\)
on \(0<T<t_N\). Thus \(2\alpha H_D(T)-T\) is increasing.
At \(T=\gamma^2\) it equals
\[
 2\alpha\gamma\left(\sqrt{n_{\mathrm{pl}}}
                    +1/\sqrt{n_{\mathrm{pl}}}\right)-\gamma^2 .
\]
The rational enclosures in Proposition~\ref{prop:st-certified-window}
give \(\alpha>5.7\), \(\gamma>10.2\), \(\gamma^2<105\) and
\(n_{\mathrm{pl}}>5\), so
\[
 \Gamma_2(\Omega)>2(5.7)(10.2)\frac{6}{\sqrt5}-105>207.
\]
The planar plate inequality on bounded open sets
\cite[Theorem~1 with \(p=q=2\)]{BL2026} gives
\(\Gamma_1(\Omega)\ge\gamma^2>104\).
Now \(104\cdot207>142^2\).
\end{proof}

\begin{proof}[Proof of Theorem~\ref{thm:st-full-transition}]
Work at area \(\pi\). We can prove the equality statement over
bounded open sets because Proposition~\ref{prop:exhaust} gives
the same infimum over smooth sets.

Fix \(n_1>n_{\mathrm{c,R}}\). Suppose a bounded open set \(\Omega\)
of area \(\pi\) has a nonreal value with rescaled squared modulus
\(s_1\le t_D(n_1)\).
Then \(n_1<n_{\mathrm{pl}}\) by
Proposition~\ref{prop:st-certified-window}. By
Proposition~\ref{prop:st-uniform-product} and
Lemma~\ref{lem:st-complex-derivative}, the root is simple and
\(|\mu|^2\) increases with \(c\). Since \(c(n)\) increases with \(n>1\)
and \(t_D(n)\) decreases, reducing the contrast from \(n_1\)
lowers \(|\mu|^2\) and raises \(t_D(n)\). The comparison becomes
strict even if \(s_1=t_D(n_1)\).

Continue the branch on its maximal interval in
\([n_{\mathrm{c,R}},n_1]\) as a nonreal root with squared modulus at
most \(t_D(n)\). The plate product bound and the derivative estimate
hold throughout, so the squared modulus stays at most \(s_1\).
At the lower endpoint \(a<n_1\), choose an accumulation value
\(\mu_a\). Norm continuity of the pencil in
Section~\ref{sec:pencil} implies that \(\mu_a\) is a characteristic
value for this same \(\Omega\) at contrast \(a\). The plate bound along the branch gives
\(\gamma^2\le |\mu_a|^2\le s_1<t_D(a)\). A positive real limit would
contradict real disk optimality at \(a\). The form excludes nonpositive real characteristic values. Thus
the limit is nonreal, and the product gap makes it simple. Choose
a small circle about \(\mu_a\) on which the pencil stays invertible
for \(n\) near \(a\). Local Fredholm reduction gives one analytic
root inside. The branch enters the circle along a subsequence and
cannot cross its boundary, so it coincides with the local root.
It would continue across \(a\) if \(a>n_{\mathrm{c,R}}\).
Therefore \(a=n_{\mathrm{c,R}}\), and the branch has smaller
modulus than the disk throughout \([n_{\mathrm{c,R}},n_1)\).

The real transition theorem gives \(m_\pi(n)<\ell(n)\) on
\((N,n_{\mathrm{c,R}})\). If \(m_\pi(n)<\ell(n)\) at some
\(n>n_{\mathrm{c,R}}\), take a domain with strictly smaller
least modulus. Its active value is nonreal by real disk optimality.
Continuing it to \(n_{\mathrm{c,R}}\) shows that the disk also
fails to minimise at every smaller contrast above \(N\).
The set of strict improvements is relatively open. Below \(n_{\mathrm{c,R}}\)
this follows from the real comparison. At or above
\(n_{\mathrm{c,R}}\), any strictly improving value is nonreal and
simple by Proposition~\ref{prop:st-uniform-product} and
Lemma~\ref{lem:st-complex-derivative}. Its local analytic branch
remains strictly below the disk modulus by continuity.
By Proposition~\ref{prop:st-certified-window} and real disk
optimality, the set is bounded above by
\(\max(n_{\mathrm{c,R}},n_{\mathrm{pl}})\). Let \(n_{\mathrm c}\)
be its supremum. Thus
\(n_{\mathrm c}=n_{\mathrm{c,R}}\) if
\(n_{\mathrm{c,R}}\ge n_{\mathrm{pl}}\). If
\(n_{\mathrm{c,R}}<n_{\mathrm{pl}}\), the absolute nonreal gap of
Proposition~\ref{prop:absolute-nonreal-gap} excludes nonreal
competitors on a left neighbourhood of \(n_{\mathrm{pl}}\) by
continuity of \(t_D\) at \(t_D(n_{\mathrm{pl}})=\gamma^2\). Thus
the upper bound \(n_{\mathrm{pl}}\) is strict in this case.
The set where \(m_\pi(n)<\ell(n)\) is therefore \((N,n_{\mathrm c})\),
with \(n_{\mathrm c}\ge n_{\mathrm{c,R}}>5.281738\), and the disk
attains \(m_\pi(n_{\mathrm c})\).
For \(n>n_{\mathrm c}\), a nondisk tie would have a nonreal active
value by Theorem~\ref{thm:st-real-transition}. Continuing that
value to a smaller contrast still above \(n_{\mathrm c}\) would
give a strict improvement, a contradiction.
Proposition~\ref{prop:connected} gives the result at each
prescribed area by dilation.
\end{proof}

\section{Quantitative local disk stability}\label{sec:local}
\subsection{Positive Bessel boundary coefficients}
\label{dh:sec-hessian}

At fixed contrast \(n\ne N\), we can study the second variation on
the disk one angular Fourier mode at a time. We start above
resonance, where the active eigenvalue \(\ell(n)\) is real and simple.
The first mode accounts for translations. The signs in the higher
modes will give the fixed-contrast stability estimate.

\begin{proposition}[Boundary coefficients]\label{dh:hessian}
Fix \(n>N\) and use the radial parameters in \eqref{dh:radial-parameters}.
The two wavenumbers are \(k=\sqrt{\ell(n)}\) and
\(h=\sqrt{n\ell(n)}\). For $m\ge1$, define
\begin{equation}\label{dh:Vm}
 V_m(r)=\frac{J_m(hr)J_m(k)-J_m(kr)J_m(h)}{D_m(\ell)}.
\end{equation}
The determinant \(D_m\) is defined in \eqref{dh:determinant} and is
nonzero at \(\ell(n)\) by Lemma~\ref{dh:disk-root}.
The function $V_m(r)e^{im\theta}$ is regular at the origin,
solves $P_\ell(V_m(r)e^{im\theta})=0$, and satisfies
\begin{equation}\label{dh:Vm-boundary}
 V_m(1)=0,\qquad V_m'(1)=1,\qquad
 d_m:=V_m''(1)
 =-1-(y-x)\frac{J_m(k)J_m(h)}{D_m(\ell)}.
\end{equation}
Define
\begin{equation}\label{dh:B-safe}
 B_m=d_m+1-\kappa
     =-\kappa-(y-x)\frac{J_m(k)J_m(h)}{D_m(\ell)}.
\end{equation}
Then
\begin{equation}\label{dh:B-positive}
 B_1=0,\qquad B_m>0\quad(m\ge2),\qquad
 B_m=2(m+1)-\kappa+O(m^{-1}).
\end{equation}
For every $m\ge3$ there are the explicit bounds
\begin{equation}\label{dh:B-bounds}
 2(m+1)\left(1-\frac{y}{j_{3,1}^2}\right)^2-\kappa
 \le B_m\le2(m+1)-\kappa.
\end{equation}
In particular there exist constants $0<b_n\le C_n<\infty$ such that
\begin{equation}\label{dh:coefficient-coercivity}
 b_n(m+1)\le B_m\le C_n(m+1)\qquad(m\ge2).
\end{equation}
\end{proposition}

\begin{proof}
The numerator in \eqref{dh:Vm} vanishes at \(r=1\) and has derivative
\(D_m(\ell)\) there. The radial Bessel equation gives
\eqref{dh:Vm-boundary} even when \(J_m(h)=0\).
For $m=1$, differentiating the radial equation for $U$ in
\eqref{dh:radial-profile} shows that
$U'(r)e^{i\theta}$ solves the first angular equation. Its boundary
data are $U'(1)=0$ and $U''(1)=1$. Uniqueness in that sector gives
$V_1=U'$, so \eqref{dh:radial-boundary} implies $B_1=0$.

For $J_m(z)\ne0$, define $p_m(z)=zJ_m'(z)/J_m(z)$. Then
\eqref{dh:B-safe} becomes
\begin{equation}\label{dh:B-log}
 B_m=-\kappa-\frac{y-x}{p_m(h)-p_m(k)}.
\end{equation}
For $m=2$, let $s=-\kappa>0$. The recurrence for $J_2$ gives
\begin{equation}\label{dh:B2}
 B_2=s-\frac{(y-2s)(x-2s)}{2s^2}.
\end{equation}
We can also read this identity from \eqref{dh:angular-endpoint-2}.
It remains valid at a zero of $J_2(h)$.
Since $J_0(k),J_2(k)>0$, the identity
$J_2(k)=(2s-x)J_0(k)/x$ shows that $2s>x$.
If $y\ge2s$, \eqref{dh:B2} gives $B_2\ge s>0$.
If $y<2s$, then
\[
 \frac{(2s-y)(2s-x)}{2s^2}<2,
 \qquad B_2>s-2>\frac y2-2>\frac\beta2-2>0.
\]
For $m\ge3$, let $A_j=j_{m,j}^2$. Since
$x<y<j_{3,1}^2$, the logarithmic Bessel product gives
\begin{equation}\label{dh:product-difference}
 p_m(h)-p_m(k)
 =-2(y-x)S_m,\qquad
 S_m=\sum_{j\ge1}\frac{A_j}{(A_j-x)(A_j-y)}>0.
\end{equation}
Also $\sum_j A_j^{-1}=1/[4(m+1)]$, and therefore
\[
 \frac1{4(m+1)}\le S_m\le
 \frac1{4(m+1)}\left(1-\frac y{j_{m,1}^2}\right)^{-2}.
\]
Thus $B_m=-\kappa+1/(2S_m)>0$. Using \(j_{m,1}\ge j_{3,1}\) for
\(m\ge3\) gives \eqref{dh:B-bounds}. For the large-\(m\) asymptotic
in \eqref{dh:B-positive}, use the estimate $j_{m,1}^2>m^2$
from the angular Dirichlet quotient in the bound for $S_m$.
Finally we may choose
\[
 b_n=\min\left\{\frac{B_2}{3},\,
       2\left(1-\frac y{j_{3,1}^2}\right)^2\right\}>0.
\]
This gives the lower bound in \eqref{dh:coefficient-coercivity}.
For the upper bound, use \eqref{dh:B-bounds} for $m\ge3$ and
\eqref{dh:B2} for $m=2$.
\end{proof}

\begin{remark}\label{dh:coefficient-scope}
At a zero of $J_2(h)$, the coefficient is $B_2=-\kappa>0$.
For the geometric and algebraic multiplicities at $n=N$, see
Theorem~\ref{thm:ellipse-resonance}.
\end{remark}

\subsection{The spectral gap below resonance}

Just below resonance the radial determinant has a pair of nonreal zeros
near \(\alpha\). What keeps another pair from taking over as \(n\)
decreases to one? The product of the first two clamped-plate
eigenvalues gives a cutoff below which there is room for only one
conjugate pair.
\begin{proposition}[Nonreal root product bound]
\label{bpc:product}
Let \(\Omega\) be bounded and open, and let
\(\Gamma_1\le\Gamma_2\le\cdots\) be its clamped-plate values,
with multiplicity. Consider
\[
 \mathcal A-2c\mu\mathcal B+\mu^2\mathcal C,
 \qquad c>0,
\]
where \(\mathcal A,\mathcal B,\mathcal C\) are the plate,
gradient and mass forms on \(H^2_0(\Omega)\).
Choose \(k\) characteristic fields for values in the upper half-plane,
using linearly independent fields within each eigenspace.
Their values \(\mu_1,\ldots,\mu_k\) may repeat within an
eigenspace. Then these fields are linearly independent and
\[
 \prod_{j=1}^k|\mu_j|^2\ge\prod_{j=1}^k\Gamma_j.
 \tag{BPC1}\label{bpc:product-inequality}
\]
In particular, if \(R>0\) and \(R^4<\Gamma_1\Gamma_2\), there is at most
one upper-half-plane characteristic value with \(|\mu|\le R\),
and its geometric multiplicity is one.
\end{proposition}

\begin{proof}
We use the bilinear extensions of the three real forms. Test the
equation for \(u_i\) against \(\overline{u_j}\) and subtract the
equation for \(\overline{u_j}\) tested against \(u_i\). We obtain
\[
 2c\mathcal B(u_i,\overline{u_j})
 =(\mu_i+\overline{\mu_j})
       \mathcal C(u_i,\overline{u_j}),
\]
because \(\mu_i-\overline{\mu_j}\ne0\).
Substitution gives
\[
 \mathcal A(u_i,\overline{u_j})
 =\mu_i\overline{\mu_j}\,
       \mathcal C(u_i,\overline{u_j}).
 \tag{BPC2}\label{bpc:cross}
\]
Suppose \(\sum_jz_ju_j=0\).
Sum \eqref{bpc:cross} against \(z_i\overline{z_j}\). The plate
energy on the left vanishes, so the squared mass norm of
\(\sum_jz_j\mu_ju_j\) is zero.
Repeating the argument shows that \(\sum_jz_jp(\mu_j)u_j=0\)
for every polynomial \(p\). Interpolating at the distinct values
isolates each eigenspace. The fields chosen in each eigenspace are
independent, so every \(z_j\) vanishes.

Let \(A\) and \(C\) be the plate and mass Gram matrices on their
span. Define
\[
 D=\operatorname{diag}(\mu_1,\ldots,\mu_k).
\]
Equation \eqref{bpc:cross} gives \(A=DCD^*\).
Thus
\[
 \frac{\det A}{\det C}=\prod_j|\mu_j|^2.
\]
By the min--max principle, the plate Ritz values on this
\(k\)-dimensional span are at least \(\Gamma_1,\ldots,\Gamma_k\),
respectively. Their product is \(\det A/\det C\), proving
\eqref{bpc:product-inequality}. The case \(k=2\) covers two
distinct values as well as two independent fields at one value.
\end{proof}

\begin{proposition}[Disk cutoff]\label{bpc:disk}
On the unit disk, \(\Gamma_1>104\) and \(\Gamma_2>377\).
For every \(n\ge1\), the clamped pencil has at most one nonreal
conjugate pair with \(|\sqrt n\,\lambda|\le14\). Any such pair consists
of two algebraically simple values. For \(\mu=\sqrt n\,\lambda\) and
\(c=(n+1)/(2\sqrt n)\), they satisfy
\(\mathrm d|\mu|/\mathrm dc>0\) along each such branch.
\end{proposition}

\begin{proof}
Section~\ref{sec:plate-cutoff} gives the enclosure
\(\Gamma_1(\D)=\gamma^2>104\). To bound \(\Gamma_2\), we separate
the radial part from the higher angular orders. In order \(m\ge1\)
the Dirichlet and clamped buckling quotients are bounded below by
\(j_{m,1}^2\) and \(j_{m+1,1}^2\), respectively. The regular radial
factors for the buckling
equation \(\Delta(\Delta+\tau)u=0\) are \(r^m\) and
\(J_m(\sqrt\tau r)\). The two clamped conditions give
\(\sqrt\tau J_m'(\sqrt\tau)-mJ_m(\sqrt\tau)=0\), which is
equivalent to \(J_{m+1}(\sqrt\tau)=0\). The bound on the Dirichlet
quotient follows by separation. Both bounds improve as \(m\)
increases, by comparison of the centrifugal potentials in
the Dirichlet quotients.

Comparing the Taylor coefficients and the product of the
normalised Bessel functions gives the Rayleigh sums
\[
 \sum_{j\ge1}j_{1,j}^{-6}=\frac1{3072},
 \qquad \sum_{j\ge1}j_{2,j}^{-8}=\frac7{3317760}.
\]
The positive tails and \((29/2)^3<3072\),
\(7\cdot26^4<3317760\) give \(j_{1,1}^2>29/2\) and
\(j_{2,1}^2>26\). In each order \(m\ge1\) the plate quotient is
the product of the buckling and Dirichlet quotients, so it exceeds
\((29/2)\cdot26=377\). Orthogonality gives the same bound on the
sum of these angular spaces. In the radial space, take a field orthogonal to the first radial
Dirichlet mode in each two-dimensional subspace. Cauchy--Schwarz
applied to its gradient energy bounds the second radial plate value
below by \(j_{0,2}^4>900\). Hence \(\Gamma_2>377\).

As \(104\cdot377>14^4\), Proposition~\ref{bpc:product} gives
the count, and Lemma~\ref{lem:st-complex-derivative} gives
simplicity and the derivative sign. Below we also use \(\alpha<6\)
and \(30<\zeta<31\), from the rational brackets for the first two
zeros of \(J_0(\sqrt{\cdot})\) in Section~2.3 of the
\CompSupplement.
\end{proof}
\subsection{The active disk pair throughout the subresonant interval}
\label{uc:section}

To identify the pair with least modulus, we must also rule out
real values below it. With \(\alpha,\zeta,N\) as in
\eqref{eq:resonance}, set \(\mu_*=\sqrt{\alpha\zeta}\).
We use the scaled pencil from
Section~\ref{sec:st-full},
\[
 S_c(\mu)=\mathcal A-2c\mu\mathcal B+\mu^2\mathcal C
\]
on \(H_0^2(\D)\), with \(\mu=\sqrt n\,\lambda\) and
\(c=c(n)=(n+1)/(2\sqrt n)\). At \(n=1\), this is the clamped pencil
\((\Delta+\mu)^2\).

\begin{lemma}[A real exclusion throughout the interval]
\label{uc:real-exclusion}
For every \(1\le n<N\), the disk has no real characteristic
value with
$
 |\sqrt n\,\lambda|\le\mu_*.
$
\end{lemma}

\begin{proof}
Let \(c_*=c(N)\). The resonance exclusion in
Lemma~\ref{dh:resonant-disk} says that
\(S_{c_*}(\mu)\) has no kernel for \(0\le\mu<\mu_*\).
For real \(\mu\), the Hermitian form defines a bounded self-adjoint
operator on \(H_0^2(\D)\) with the plate inner product. The operator
depends continuously on \(\mu\), is the identity at zero, and
differs from the identity by a compact operator. Thus its essential
spectrum is \(\{1\}\). To lose positivity before \(\mu_*\), an
eigenvalue would have to cross zero, giving a characteristic value
in the excluded interval.
Norm continuity at \(\mu_*\) gives
$
 S_{c_*}(\mu_*)\ge0.
$

For \(1\le n<N\), one has \(c(n)<c_*\). Hence
\[
 S_{c(n)}(\mu)
 =S_{c_*}(\mu)+2\{c_*-c(n)\}\mu\mathcal B>0,
 \qquad 0<\mu\le\mu_*.
\]
Here the gradient form is strictly positive on each nonzero
clamped field. Thus the pencil has no kernel in this interval.
For \(\mu\le0\), the plate term is coercive and the gradient and
mass terms are nonnegative, so there is no kernel.
\end{proof}

Pieronek and Kleefeld give the leading cubic law for the radial
branches on the fixed disk in the wavenumber \(k\)
\cite[Section~2]{PK2024}. Pradovera et al.~\cite[Section~5]{PBPK2026}
recover it from a general theory of contrast variation. We use the following uniform expansion of the determinant
to count the radial roots and to fix the normalisation for the
shape perturbation.

\begin{lemma}[The radial cubic at resonance]\label{lem:radial-cubic}
Let \(D_0(\lambda,n)\) be the radial determinant in
\eqref{dh:determinant} with its dependence on contrast explicit. Set
\[
 a=\left(\frac{12\alpha^2}{N(N-1)}\right)^{1/3},\qquad
 c_D=\frac{(1-N)\sqrt N}{24\alpha}
       J_0'(\sqrt\alpha)J_0'(\sqrt\zeta).
\]
For \(\sigma\in\{-1,1\}\), as \(\eta\to0\),
\begin{equation}\label{eq:resonant-radial-cubic}
 \frac{D_0(\alpha+\eta z,N+\sigma\eta^3)}{c_D\eta^3}
    =z^3+\sigma a^3+O(\eta)
\end{equation}
uniformly for bounded complex \(z\).
The quotient extends holomorphically through \(\eta=0\).
The three zeros near \(\alpha\), counted with multiplicity,
are therefore \(\alpha+\eta z+O(\eta^2)\) with
\(z^3+\sigma a^3=0\).
\end{lemma}

\begin{proof}
Let \(f(r)=J_0(\sqrt\lambda\,r)\) and
\(g(r)=J_0(\sqrt{n\lambda}\,r)\). In this notation
\(D_0=g'(1)f(1)-f'(1)g(1)\). Identity~\eqref{dh:det-derivative}
extends analytically in \(\lambda,n\) near \((\alpha,N)\).
Both boundary factors vanish simply at \(\lambda=\alpha\) for
\(n=N\), so integrating the derivative gives the cubic
coefficient \(c_D\ne0\). Direct differentiation gives
\[
 \partial_n D_0(\alpha,N)
 =-\frac{\alpha}{2\sqrt N}J_0'(\sqrt\alpha)J_0'(\sqrt\zeta)
 =c_D a^3 .
\]
Taylor's formula gives \eqref{eq:resonant-radial-cubic}.
The simple zeros of the limiting cubic continue by the implicit
function theorem. Rouch\'e's theorem on a fixed small circle about
\(\alpha\) counts three zeros of \(D_0\) there for small \(\eta\).
\end{proof}

\begin{theorem}[The full active pair below resonance]
\label{uc:active-pair}
For every \(1\le n<N\), the least modulus in the full disk
spectrum is attained by exactly two values. They form one
conjugate pair of distinct, algebraically simple nonreal radial
values. The upper member depends analytically on \(n\),
locally including the endpoint \(n=1\). Moreover,
\[
 \sqrt n\,\rho(\D,n)<\mu_*,\qquad
 n\longmapsto\sqrt n\,\rho(\D,n)
 \quad\text{is strictly increasing on }[1,N),
\]
and
\[
 \lim_{n\uparrow N}\sqrt n\,\rho(\D,n)=\mu_*.
\]
\end{theorem}

\begin{proof}
The coarse Bessel bounds \(\alpha<6\) and \(\zeta<31\)
give
\[
 \mu_*^2=\alpha\zeta<186<14^2.
\]
Take \(n=N-\eta^3\) with \(\eta>0\). The upper nonreal zero
from Lemma~\ref{lem:radial-cubic} satisfies
\[
 \lambda_{\rm u}(n)=\alpha+\eta ae^{2\pi i/3}+O(\eta^2),\qquad
 \big|\sqrt n\,\lambda_{\rm u}(n)\big|
 =\mu_*-\tfrac12\sqrt N a\eta+O(\eta^2)<\mu_* .
\]
Choose one such contrast \(n_0<N\), and start with its upper
scaled value \(\mu(n_0)\). Proposition~\ref{bpc:disk} applies
whenever \(|\mu|\le14\). It gives algebraic simplicity and
\[
 \frac{\mathrm d}{\mathrm dc}|\mu|>0
\]
on every nonreal branch in that region. Since \(c(n)\) is
strictly increasing for \(n>1\), backward continuation decreases
the scaled modulus. The branch therefore stays in
\[
 |\mu(n)|\le |\mu(n_0)|<\mu_*<14.
\]
Let \(n_\ell\ge1\) be the left endpoint of the continuation within
\([1,n_0]\). Relative to the plate inner
product, the pencil is
\[
 I-2c(n)\mu K_1+\mu^2K_0,
\]
where \(K_0,K_1\) represent the mass and gradient forms, respectively,
and are compact. It is norm-continuous in
\((n,\mu)\) and analytic in \(\mu\). It equals the identity
at \(\mu=0\), so analytic Fredholm theory gives a discrete
characteristic set at each fixed contrast.
Every accumulation value of the bounded branch is a
characteristic value at \(n_\ell\). Otherwise invertibility
and norm continuity would exclude nearby characteristic values.
The compact disk \(|\mu|\le|\mu(n_0)|\) contains only finitely
many characteristic values at \(n_\ell\). Choose disjoint small
disks about them. On the rest of the compact disk the pencil stays
invertible for \(n\) near \(n_\ell\). By continuity the branch must
stay in one chosen disk for all such \(n\). Shrinking the disks
gives a unique limit \(\mu_\ell\).

Lemma~\ref{uc:real-exclusion} excludes a real limit, including
at \(n_\ell=1\). Since the branch lies in the upper half-plane,
its limit also lies there. Proposition~\ref{bpc:disk} gives
algebraic simplicity at the limit. Analytic Fredholm reduction
and the implicit function theorem therefore continue the root
through that endpoint. There is no obstruction before \(n=1\).
The pencil coefficients are analytic in \(n\) near one under
the clamped-pencil convention, so the endpoint continuation is
analytic as well.

Rotations preserve the one-dimensional kernel. Their character
cannot change along a continuous simple branch, so the angular
order remains zero. The near-resonance pair and the backward
continuation agree on their overlap by Proposition~\ref{bpc:disk},
and together they cover \([1,N)\).

For each contrast, Lemma~\ref{uc:real-exclusion} gives every real
value a larger modulus. A second nonreal pair with no larger modulus
would supply another upper-half-plane value below \(14\), which
Proposition~\ref{bpc:disk} excludes. The scaled least modulus is
therefore the modulus of this pair. Its derivative with respect to
\(c\) is positive, and \(c(n)\) is strictly increasing. The
expansion near resonance gives the limit.
\end{proof}

\subsection{The modulus Hessian below resonance}
\label{uh:section}

Below resonance the coefficients \(B_m\) can be complex. We need
lower bounds on their real parts. For \(1\le n<N\), let
\(\lambda_0=\lambda_0(n)\) be the upper active disk value from
Theorem~\ref{uc:active-pair}. Set \(x=\lambda_0\), \(y=n\lambda_0\)
and \(\kappa=\sqrt{x}J_0'(\sqrt{x})/J_0(\sqrt{x})\).
The normalised radial state is
\begin{equation}\label{eq:local-normalised-radial}
 \phi_z(r)=\frac{J_0(\sqrt z\,r)}{J_0(\sqrt z)},\qquad
 U(r)=\frac{\phi_x(r)-\phi_y(r)}{y-x},
\end{equation}
with the divided difference at \(y=x\) when \(n=1\).
For \(n>1\), the radial determinant gives
\(\phi_x'(1)=\phi_y'(1)=\kappa\). The radial equations then give
\(U(1)=U'(1)=0\), \(U''(1)=1\), and \(U'''(1)=\kappa-1\).
These identities extend to \(n=1\) by continuity.

For \(m\ge1\), take the field \(V_m(r)e^{im\theta}\) with
\(V_m(1)=0\) and \(V_m'(1)=1\). For \(1<n<N\),
\eqref{dh:Vm} gives \(V_m\) with \(k=\sqrt x\) and \(h=\sqrt y\).
Its denominator is nonzero because the kernel at \(\lambda_0\) is
radial. At \(n=1\), let \(F_m(r,x)=J_m(\sqrt x\,r)\) and use the
divided difference with \(F_m(r,x)\) as the second radial solution.
The limiting solutions \(F_m\) and \(\partial_x F_m\) are independent
because \((\Delta_m+x)\partial_x F_m=-F_m\), where
\(\Delta_m=\partial_r^2+r^{-1}\partial_r-m^2r^{-2}\).
Their boundary determinant is nonzero, since otherwise their
linear combination would give a clamped field of order \(m\)
in the kernel of \((\Delta+\lambda_0)^2\).
Thus \(V_m\) extends continuously to \(n=1\).
Let \(B_m=V_m''(1)+1-\kappa\). For \(n>1\),
\begin{equation}\label{um:B-def}
 B_m=-\kappa
 -\frac{(y-x)J_m(\sqrt x)J_m(\sqrt y)}
 {\sqrt yJ_m'(\sqrt y)J_m(\sqrt x)
       -\sqrt xJ_m'(\sqrt x)J_m(\sqrt y)}.
\end{equation}
Let \(t=\sqrt n\) and \(\mu=t\lambda\). On the two compact
intervals below, we enclose the scaled root \(t\lambda_0\) using
the degree-\(24\) truncation of \(E_{t^2}(\mu/t)\) from
\eqref{eq:radial-entire-interval}. Dividing the Wronskian by \(1-n\)
gives the confluent boundary determinant at \(n=1\).
To enclose \(B_m\), use the entire Bessel series
\[
 T_m(z)=\sum_{j=0}^\infty\frac{(-z/4)^j m!}{j!(m+j)!},
 \qquad
 L_m=2\int_0^1 r^{2m+1}T_m(xr^2)T_m(yr^2)\dd r .
\]
The Wronskian identity gives
\[
 B_m=-\kappa+\frac{2T_m(x)T_m(y)}{L_m},
 \qquad \kappa=-\frac{xT_1(x)}{2T_0(x)} .
\]
These formulas also give \(B_m\) at unit contrast.

For the higher modes, compare the first two Taylor coefficients
with the Bessel product. With \(A_j=j_{m,j}^2\), this gives
\begin{equation}\label{uh:rayleigh}
 \sum_j A_j^{-1}=\frac{1}{4(m+1)},\qquad
 \sum_j A_j^{-2}=\frac{1}{16(m+1)^2(m+2)}.
\end{equation}
In particular \(A_1>4(m+1)\sqrt{m+2}\). For the first angular
order, differentiate \(U\) in a Cartesian direction and normalise
the derivative trace to obtain the field with radial factor \(V_1\).
The identity \(U'''(1)=\kappa-1\) gives \(B_1=0\), also at unit
contrast.
\begin{proposition}[Extended all-mode Hessian bound]
\label{ux:hessian}
For every \(1\le n\le441/100\), one has \(B_1(n)=0\) and
\[
 \operatorname{Re}B_m(n)>\frac14(m+1),\qquad
 |B_m(n)|<14(m+1),\qquad m\ge2.
\]
\end{proposition}

\begin{proof}
We partition \(1\le t\le21/10\) into \(550\) closed intervals as
in Section~2.1 of the \CompSupplement. The shared rational endpoints
and the proposed centre \(z_c\) and radius \(r\) for each interval
are in \CompFile{subresonant/unit_midrange/extension/centres.json}{\texttt{centres.json}}.
At \(z_c\) the determinant has modulus at most \(\epsilon\) and
its \(\mu\)-derivative has modulus at least \(d_1>0\).
Throughout \(|\mu-z_c|\le r\) its second derivative has modulus
at most \(d_2\). The rational enclosures satisfy
\[
 \epsilon+\tfrac12r^2d_2<rd_1,\qquad
 \operatorname{Im}z_c>r,\qquad |z_c|+2r<14 .
\]
Taylor's formula and Rouch\'e's theorem give one root in
\(|\mu-z_c|<r\) for every \(t\) in the interval.
Proposition~\ref{bpc:disk} identifies it with the upper active value.
On these disks we evaluate \(x=\mu/t\) and \(y=t\mu\) by rational
interval arithmetic. This gives
\[
 |x|,|y|<25,\qquad \operatorname{Re}\kappa<3,\qquad |\kappa|<10
\]
and the two coefficient inequalities for \(2\le m\le6\).
The series bounds include the tails in \(T_m\) and \(L_m\), and
each denominator enclosure excludes zero.

For \(m\ge7\), let \(A_j=j_{m,j}^2\). The Rayleigh sum \eqref{uh:rayleigh} gives
\[
 A_j\ge A_1>4(m+1)\sqrt{m+2}\ge12(m+1)\ge96.
\]
For
\[
 S_m=\sum_j\frac{A_j}{(A_j-x)(A_j-y)},\qquad
 s_m=\frac1{4(m+1)},
\]
the Bessel product gives \(B_m=-\kappa+1/(2S_m)\).
Since \(|x|,|y|<25\),
\[
 |S_m-s_m|\le d s_m,\qquad
 d=\left(1-\frac{25}{96}\right)^{-2}-1
   =\frac{4175}{5041}<1.
\]
Inverting this disk proves
\[
 \operatorname{Re}B_m
 \ge\frac{2(m+1)}{1+d}-3>\frac14(m+1),
 \qquad
 |B_m|\le10+\frac{2(m+1)}{1-d}<14(m+1).
\]
Both final inequalities follow by exact rational comparisons at
\(m=7\) and improve with \(m\). The translation identity gives
\(B_1=0\).
\end{proof}

\subsubsection{A compact cone comparison}
\label{uh:compact-section}

Closer to resonance it is enough to control the arguments of
\(\kappa\) and \(Z=x/\kappa=-2T_0(x)/T_1(x)\). The denominators
are nonzero because \(x\) is nonreal and the nonzero Bessel
zeros are real.

\begin{proposition}[Compact cone bounds]
\label{uh:compact-cones}
For
\[
 \frac{441}{100}\le n\le
       \left(\frac{459083}{200000}\right)^2,
\]
the active radial pair satisfies
\[
 -\operatorname{Re}\kappa>\frac{|\kappa|}{8},\qquad
 -\operatorname{Re}Z>\frac{|Z|}{3},\qquad
 \operatorname{Re}(Z^2)<0.
\]
\end{proposition}

\begin{proof}
We use the partition of \(21/10\le t\le459083/200000\) into \(808\)
closed intervals described in Section~2.2 of the \CompSupplement.
The shared rational endpoints and the proposed centres and radii
are in \CompFile{subresonant/unit_midrange/cap/hessian_compact_centres.json}{\texttt{hessian\_compact\_centres.json}}.
On each interval the residual and derivative enclosures give the
Rouch\'e inequality of Proposition~\ref{ux:hessian}.
In each root disk
\(\operatorname{Im}z_c>r\) and \(|z_c|+2r<53/4\), so
Proposition~\ref{bpc:disk} identifies the root. Evaluating
\(\kappa=-xT_1(x)/(2T_0(x))\) and \(Z=-2T_0(x)/T_1(x)\) gives
rectangles \(K,W\), respectively. Both denominator enclosures
exclude zero, and the rectangles satisfy
\[
\begin{aligned}
 &\sup\operatorname{Re}K<0,\qquad
  63\bigl(\sup\operatorname{Re}K\bigr)^2>\sup|\operatorname{Im}K|^2,\\
 &\sup\operatorname{Re}W<0,\qquad
  8\bigl(\sup\operatorname{Re}W\bigr)^2>\sup|\operatorname{Im}W|^2,
  \qquad \sup\operatorname{Re}(W^2)<0 .
\end{aligned}
\]
These inequalities give the three asserted bounds.
\end{proof}
\subsubsection{A uniform cone chart up to resonance}
\label{uhe:section}

As \(n\uparrow N\), \(x\to\alpha\) and \(J_0(\sqrt{x})\to0\).
With \(\eta=(N-n)^{1/3}\), we remove the pole by estimating
\(\eta\kappa\) and \(x/(\eta\kappa)\).

\begin{proposition}[Endpoint cone bounds]\label{uhe:cones}
For every \(0<\eta\le1/40\), with \(n=N-\eta^3\), one has
\[
 -\operatorname{Re}\kappa>\frac{|\kappa|}{6},\qquad
 -\operatorname{Re}\frac{x}{\kappa}>
                 \frac14\left|\frac{x}{\kappa}\right|,\qquad
 \operatorname{Re}\!\left[\left(\frac{x}{\kappa}\right)^2\right]<0.
\]
Moreover,
\[
 x=\alpha+\eta z,\qquad
 \left|z-\left(-1.30655+2.26302\,i\right)\right|<\frac1{10}
\]
throughout this interval. All stated decimal values are exact
terminating rational numbers.
\end{proposition}

\begin{proof}
Use the rational Bessel sign brackets for \(\alpha,\zeta\) and the
degree-\(12\) local Bessel series in Section~2.3 of the \CompSupplement.
The first three coefficients of the determinant in \(\eta\) vanish.
After division by \(\eta^3\), the value at \(\eta=0\) in the
normalisation used there is \(N(N-1)z^3/12-\alpha^2\).
The bounds for the parameter, polynomial and series tail errors give
a strict Rouch\'e comparison on the stated \(z\)-circle for
\(0\le\eta\le1/40\).
There is one root throughout this closed interval. For
\(\eta>0\) it has \(\operatorname{Im}x>0\) and \(|\sqrt n\,x|<14\),
so Proposition~\ref{bpc:disk} identifies it with the active branch.

For \(K=\eta\kappa\) and \(W=x/(\eta\kappa)\), the rational
enclosures give \(-\operatorname{Re}K>|K|/6\),
\(-\operatorname{Re}W>|W|/4\) and \(\operatorname{Re}(W^2)<-0.6079\),
including at the removable endpoint \(\eta=0\).
For \(\eta>0\), rescaling gives the three bounds in the proposition.
The brackets for \(\alpha,\zeta\) also give
\[
 N-\frac1{64000}
 <\left(\frac{459083}{200000}\right)^2<N .
\]
Thus the endpoint chart overlaps the compact charts, and together
they cover \([1,N)\).
\end{proof}

\subsubsection{The remaining angular orders}
\begin{lemma}[A positive denominator in the higher orders]
\label{uh:denominator}
For \(1\le n<N\), let \(x=\lambda_0(n)\), \(y=n\lambda_0(n)\)
and \(\mu=\sqrt n\,\lambda_0(n)\). For every real \(A>\zeta\),
\[
 \operatorname{Re}\{(A-x)(A-y)\}
       \ge(A-\alpha)(A-\zeta)>0.
\]
\end{lemma}

\begin{proof}
Set \(c=c(n)\), \(c_*=c(N)\) and
\(\mu_*=\sqrt{\alpha\zeta}\). Then
\[
 (A-x)(A-y)=A^2-2cA\mu+\mu^2,
 \qquad |\mu|<\mu_*,\qquad 1\le c<c_*.
\]
The real part of this polynomial is harmonic in \(\mu\).
On \(\mu=\mu_*e^{i\theta}\), with \(s=\cos\theta\), it is
\[
 A^2-\mu_*^2-2cA\mu_*s+2\mu_*^2s^2.
\]
The bounds \(\zeta>30\) and \(\alpha<6\) imply
\(\zeta>4\alpha\), hence \(A>\zeta>2\mu_*\).
The quadratic decreases strictly on \([-1,1]\), so its minimum
is at \(s=1\), where it is at least
\[
 A^2-2c_*A\mu_*+\mu_*^2
 =(A-\alpha)(A-\zeta).
\]
The harmonic minimum principle proves the claim on the whole
closed \(\mu\)-disk.
\end{proof}

\begin{lemma}[A second-order cone criterion]
\label{uh:second-mode}
Suppose \(441/100\le n<N\). Let \(\kappa=P_0(x)\), with
\(P_m(w)=\sqrt w\,J_m'(\sqrt w)/J_m(\sqrt w)\).
Set
\(Z=x/\kappa\) and \(a,b>0\). If
\[
 -\operatorname{Re}\kappa\ge a|\kappa|,\qquad
 -\operatorname{Re}Z\ge b|Z|,\qquad
 \operatorname{Re}(Z^2)\le0,\qquad ab\ge1/24,
\]
then \(\operatorname{Re}B_2>2/25\).
\end{lemma}

\begin{proof}
The Bessel recurrences and \(P_0(x)=P_0(y)=\kappa\) give
\[
 P_2(x)=\frac{\kappa x}{x+2\kappa}-2,
 \qquad
 B_2=-\kappa-2-\frac{x+y}{\kappa}
                     -\frac{xy}{2\kappa^2}.
\]
Thus
\[
 \operatorname{Re}B_2
 \ge a|\kappa|-2+b(n+1)\frac{|x|}{|\kappa|}
 \ge2\sqrt{(n+1)|x|/24}-2.
\]
For an eigenfield \(u\) at \(\lambda_0\), the Hermitian pencil identity
gives \(|\mu|^2=I_2(u)/I_0(u)\ge\Gamma_1>104\), where
\(\mu=t\lambda_0\). Since \(t\ge21/10\),
\[
 (n+1)|x|=(t+t^{-1})|\mu|
       >(21/10+10/21)\sqrt{104}>26.
\]
Since \(26/24-(26/25)^2=13/7500>0\), we obtain
\(2\sqrt{26/24}-2>2/25\).
\end{proof}

\begin{theorem}[Hessian coercivity below resonance]
\label{uh:all-mode}
For every \(1\le n<N\), one has \(B_1(n)=0\) and
\[
 \operatorname{Re}B_m(n)>\frac{m+1}{400000},\qquad m\ge2.
\]
For every compact interval \(I\subset[1,N)\), there is
\(C_I<\infty\) such that
\[
 |B_m(n)|\le C_I(m+1),\qquad n\in I,\quad m\ge2.
\]
\end{theorem}

\begin{proof}
Proposition~\ref{ux:hessian} gives the stronger lower bound
\((m+1)/4\) for \(1\le n\le441/100\).
For \(441/100\le n<N\), Propositions~\ref{uh:compact-cones}
and~\ref{uhe:cones} give the cone hypotheses of
Lemma~\ref{uh:second-mode}. Their intervals overlap by the last
inequality in the proof of Proposition~\ref{uhe:cones}. The compact chart uses
\((a,b)=(1/8,1/3)\), and the endpoint chart uses
\((a,b)=(1/6,1/4)\). Both products are \(1/24\).
In particular \(\operatorname{Re}\kappa<0\) throughout this
larger-contrast range, and \(\operatorname{Re}B_2>2/25\).

For every \(m\ge3\), let \(A_j=j_{m,j}^2\) and
\[
 S_m=\sum_j\frac{A_j}{(A_j-x)(A_j-y)},\qquad
 s_m=\sum_jA_j^{-1}=\frac1{4(m+1)}.
\]
The Rayleigh sum \eqref{uh:rayleigh} for \(m=3\)
and angular monotonicity give
\(A_j>35>\zeta\). The Bessel product gives
\[
 B_m=-\kappa+\frac1{2S_m}.
\]
Lemma~\ref{uh:denominator} gives a positive real part for each
summand. To bound it uniformly, use \(|\mu|<\mu_*\) and
\(1\le n<N\) to obtain
\(|x|=|\mu|/\sqrt n<14\) and \(|y|=\sqrt n|\mu|<\zeta<31\).
Together with \(\alpha<6\), these bounds give
\[
 \operatorname{Re}\frac{A_j}{(A_j-x)(A_j-y)}
 >\frac1{A_j}
      \frac{(1-6/35)(1-31/35)}{(1+31/35)^4},
\]
\[
 \left|\frac{A_j}{(A_j-x)(A_j-y)}\right|
 <\frac1{A_j}(1-31/35)^{-2}.
\]
Define the two rational factors on the right by \(a_0,b_0\),
respectively. Absolute convergence allows summation, giving
\[
 \operatorname{Re}S_m>a_0s_m,\qquad |S_m|<b_0s_m.
\]
Consequently
\[
 \operatorname{Re}\frac1{2S_m}
 >\frac{a_0}{2b_0^2s_m}
 =\frac{2a_0}{b_0^2}(m+1)
 >\frac{m+1}{400000}.
\]
The last inequality follows from \(2a_0/b_0^2=3712/1452753225\).
Since \(-\operatorname{Re}\kappa>0\), it proves the higher-mode
bound. The bound for \(m=2\) is stronger than required, and
the translation identity gives \(B_1=0\).

For the upper bound, \(\kappa\) is bounded on any fixed compact
contrast interval. The Bessel product and the Rayleigh estimate
\(A_1>4(m+1)\sqrt{m+2}\) imply
\[
 |S_m-s_m|\le d_ms_m,\qquad d_m\longrightarrow0
\]
uniformly in \(n\), because \(|x|,|y|<31\).
This bounds all sufficiently large orders. In the finitely
many remaining orders, full-spectrum simplicity and angular
exclusion give nonzero denominators, and the coefficients are
continuous on \(I\) after taking the removable values at \(n=1\).
Compactness gives the upper bound in these orders.
\end{proof}

\subsection{The fixed-contrast estimate for normal graphs}

The disk coefficients control the second variation mode by mode.
We now use them to bound the change in least modulus for a whole
normal graph, with the area and centroid fixed.

\begin{theorem}[Fixed-contrast stability]\label{uh:local}
Fix \(0<\vartheta<1\) and a compact interval \(I\) in either
\([1,N)\) or \((N,\infty)\).
There are \(\varepsilon_I,b_I,C_I>0\) with the following property.
For \(n\in I\), let \(h\) be real and \(C^{2,\vartheta}\), with
\(\varepsilon=\|h\|_{C^{2,\vartheta}}<\varepsilon_I\), and suppose
the normal graph \(\Omega_h\) has area \(\pi\) and centroid zero.
Use the clamped pencil at \(n=1\). The least
modulus is attained by a simple nonreal conjugate pair if \(n<N\),
and by a simple positive real value if \(n>N\). Denote the upper
member of the pair or the positive real value by \(\lambda_h\),
and let \(\lambda_0\) be the corresponding value on the disk. Then
\begin{equation}\label{eq:fixed-graph-root}
 \lambda_h-\lambda_0
 =2\lambda_0\sum_{m\ne0}B_{|m|}(n)|\widehat h_m|^2
     +O_I\bigl(\varepsilon\|h\|_{H^{1/2}}^2\bigr).
\end{equation}
In particular
\[
 b_I\|h\|_{H^{1/2}}^2
 \le \rho(\Omega_h,n)-\rho(\D,n)
 \le C_I\|h\|_{H^{1/2}}^2.
\]
Equality with the disk modulus requires \(h=0\).
\end{theorem}

\begin{proof}
For \(n<N\), Theorem~\ref{uc:active-pair} gives the simple radial
pair, and its imaginary parts are bounded away from zero on \(I\).
The real exclusion in Lemma~\ref{uc:real-exclusion} and the
nonreal cutoff in Proposition~\ref{bpc:disk}, together with
\(\sqrt n|\lambda_0|<\mu_*\), give a uniform gap in modulus
from the rest of the spectrum. For \(n>N\), use
Lemma~\ref{dh:disk-root}. The simple radial value depends
continuously on \(n\). At each \(n\in I\), a disk of radius
strictly larger than \(\lambda_0(n)\) contains just that value.
On a neighbourhood of \(n\) its boundary stays invertible
and its root count is unchanged by norm continuity of the pencil.
A finite cover of \(I\) gives the uniform modulus gap.

In both cases we use the normalised radial state \(U\) in
\eqref{eq:local-normalised-radial}, with \(x=\lambda_0\) and
\(y=n\lambda_0\). The radial identities above and
\eqref{dh:radial-boundary} for \(n>N\) give the boundary data
\(U(1)=U'(1)=0\), \(U''(1)=1\) and \(U'''(1)=\kappa-1\).
Every fixed-order derivative of \(U\) is uniformly bounded
on a neighbourhood of \(\overline{\D}\) for \(n\in I\).

We need a clamped field on the perturbed domain. To compare
fields on a fixed space, use the complex bilinear form
\(Q_h=Q_h(\lambda)\) from \eqref{eq:q} with conjugation omitted.
Pull it back from \(\Omega_h\) by the collar map
\(\Phi_h(r,\theta)=(r+\chi(r)h(\theta),\theta)\). Here \(\chi\)
is smooth, equal to one near the circle and zero near the origin.
We use the same notation for the form and fields after the pullback.
On each bounded set of spectral parameters, the pulled-back coefficients
and Jacobian give \(\|Q_h-Q_0\|_{H^2\times H^2}\le C_I\varepsilon\),
with the constant depending on that set. Set \(H=\|h\|_{H^{1/2}}\)
and \(L=\|h\|_{L^2}\). Let \(\mathcal L\) be a bounded
rotation-equivariant lift from the trace space
\(H^{3/2}\times H^{1/2}\) to \(H^2(\D)\) for the value and radial derivative, obtained
by averaging any trace lift over rotations. The pullback of the
field \(Z\) on \(\Omega_h\) is
\[
 \mathcal L\bigl(U(1+h),U'(1+h)\bigr).
\]
The lift cancels the value and radial derivative of \(U\) on
the graph. The tangential derivative of \(X_h=U-Z\) also
vanishes, so transversality of the radial direction gives the
clamped traces.
In pulled-back coordinates,
\[
 \|Z-\mathcal L(0,h)\|_{H^2}\le C_I\varepsilon H,\qquad
 \|Z\|_{H^2}\le C_I H .
\]
For the value trace, \(U(1+h)=O(h^2)\) and its angular derivative
is \(h'\,h\) times a smooth bounded function of \(h\).
For the derivative trace, \(U'(1+h)-h\) is \(h^2\) times such a
function. The \(C^1\) multiplier estimate on \(H^{1/2}\) gives
both bounds.
The uniform smooth bounds for \(U\) and the chain rule give
\(\|U\circ\Phi_h-U\|_{H^2(\D)}\le C_I\varepsilon\).
Together with the lift estimate and \(H\le C\varepsilon\), this gives
\(\|X_h\circ\Phi_h-U\|_{H^2(\D)}\le C_I\varepsilon\), with \(X_h\)
here viewed on \(\Omega_h\).

In the complex clamped space on \(\D\), let \(Y\) be the orthogonal
complement of \(U\) for the Hermitian plate inner product.
It is rotation invariant.
At \(\lambda_0\) the symmetric Fredholm form has kernel
\(\mathbb C U\) and index zero. Its range in the bilinear dual
therefore consists of the functionals that vanish on \(U\).
Given a functional on \(Y\), extend it by zero on \(U\), solve
for the extension and subtract the \(U\)-component of the solution.
This proves surjectivity on \(Y\). A field in \(Y\) that pairs to
zero with \(Y\) also pairs to zero with \(U\), so it belongs
to the kernel and must vanish. The inverse is uniformly
bounded for \(n\in I\) by local trivialisation of the complements
and compactness. The inverse perturbation estimate extends this
bound to \(Q_h(\lambda)\) on discs of a common radius about
\(\lambda_0(n)\) for small \(\varepsilon\).
At each spectral parameter, define \(\Pi_h E\in Y\) for
\(E\in H^2(\D)\) by \(Q_h(\Pi_h E,v)=Q_h(E,v)\) for \(v\in Y\).
At the same spectral parameter the inverse identity gives
\(\|\Pi_h-\Pi_0\|\le C_I\varepsilon\). The pulled-back \(X_h\)
is transverse to \(Y\) for small \(\varepsilon\). Hold it fixed
as \(\lambda\) varies and define
\[
 \sigma_h(\lambda)
  =Q_h(X_h-\Pi_h X_h,X_h-\Pi_h X_h).
\]
Elimination of the invertible block on \(Y\) identifies the
zeros of \(\sigma_h\) with characteristic values, including their
algebraic multiplicities.
At \(\lambda_0\) we have \(Q_h(U,v)=0\) on clamped tests.
Symmetry and \(Q_h(U,Z)=Q_h(U,U)\) give
\[
 \sigma_h(\lambda_0)
  =-Q_h(U,U)+Q_h(Z,Z)-Q_h(\Pi_h Z,\Pi_h Z).
\]
The radial integrand of \(Q_h(U,U)\) has value \(1\) and
derivative \(2\kappa\) at \(r=1\). The form on the disk is
zero, so only the region swept by the boundary contributes.
Area cancels the constant term there, and Taylor's formula gives
\(-Q_h(U,U)=-\kappa L^2+O_I(\varepsilon L^2)\).

Let \(E=\mathcal L(0,h)\). In the two quadratic terms at
\(\lambda_0\), replacing \(Z,Q_h,\Pi_h\) by \(E,Q_0,\Pi_0\)
gives an error \(O_I(\varepsilon H^2)\). In angular order \(m\ge1\),
eliminating \(Y\) replaces \(E\) by the solution with traces
\((0,h)\) in that order. Its radial factor is \(V_m\), so
Green's identity gives the energy coefficient \(V_m''(1)+1\).
The order-zero contribution is \(O_I(|\widehat h_0|^2)\),
since it is a bounded form on a one-dimensional trace space.
This is \(O_I(L^4)\) by the area condition. Using the circle
normalisation \eqref{main:half-norm}, we obtain
\[
 \sigma_h(\lambda_0)
   =2\pi\sum_{m\ne0}B_{|m|}\,|\widehat h_m|^2
       +O_I(\varepsilon H^2).
\]

At the disk, \(\sigma_0'(\lambda_0)=-\pi/\lambda_0\) by
\eqref{eq:disk-dilation-derivative} with \(U''(1)=1\).
The terms from differentiating the Schur state vanish at the root.
The form, projection and pullback estimates give
\(\sigma_h-\sigma_0=O_I(\varepsilon)\) on the common discs.
Apply Cauchy's estimate to this holomorphic difference on
smaller discs, and use the uniform bound on \(\sigma_0''\) there.
This gives
\[
 |\sigma_h'(\lambda)-\sigma_0'(\lambda_0)|
        \le C_I(\varepsilon+|\lambda-\lambda_0|).
\]
Take a common radius less than a quarter of the uniform modulus
gap. The disc must avoid the real axis below resonance and the
nonpositive real axis above it. Reduce the radius and
\(\varepsilon\) so that the derivative error is less than
\(\tfrac12|\sigma_0'(\lambda_0)|\) throughout the disc.
Rouch\'e's theorem, applied to \(\sigma_h\) and \(\sigma_0\)
on its boundary, gives a simple root \(\lambda_h\) inside.
Conjugation gives the second root when \(n<N\) and makes the
single root real and positive when \(n>N\). Fix \(g_I>0\) larger
than the chosen radius and smaller than half the uniform modulus
gap. On the compact set of \((n,\lambda)\) with \(n\in I\) and
\(|\lambda|\le|\lambda_0(n)|+g_I\) outside the open discs about the
active disk values, the disk pencil has uniformly bounded inverses.
The operator perturbation bound gives invertibility there for the
pulled-back pencil. Thus the selected root or pair attains the
least modulus.
Integrate the derivative along the segment from \(\lambda_0\)
to \(\lambda_h\). This first bounds the displacement by \(C_I H^2\)
and then gives \eqref{eq:fixed-graph-root}.
Since \(H^2=O(\varepsilon^2)\), Taylor expansion of the
modulus gives the quadratic term with \(|\lambda_0|\) and
\(\operatorname{Re}B_{|m|}\) in place of \(\lambda_0\) and \(B_{|m|}\).

Area and centroid give
\(|\widehat h_0|+|\widehat h_1|+|\widehat h_{-1}|\le C L^2\).
Thus, for small \(\varepsilon\), orders \(|m|\ge2\) carry
at least half the squared \(H^{1/2}\) norm. Apply
Theorem~\ref{uh:all-mode} below resonance and
Proposition~\ref{dh:hessian} above, using \(B_1=0\).
The coefficient bounds in \eqref{dh:B-bounds} and
\eqref{dh:B2} are uniform on compact intervals above \(N\). Decrease
\(\varepsilon_I\) to absorb the remainder. The lower bound is
strictly positive for every nonzero \(h\).
\end{proof}

\subsection{The ellipse barrier and first crossing}
\label{sec:ellipse-resonance}

The fixed-contrast estimate makes the disk a strict local
minimiser off resonance. How far can we deform it before this
comparison reverses? We answer this question along the area-\(\pi\)
ellipses \(E_s=M_s\D\) in \eqref{eq:ellipse-family}. A quarter-turn
takes \(E_s\) to \(E_{-s}\). Let \(a\) be the constant in
Lemma~\ref{lem:radial-cubic}.

\begin{theorem}[The equal-area ellipse barrier]
\label{thm:ellipse-resonance}
\label{br:ellipse-barrier}
There are \(s_0,\delta_0>0\) and functions \(s_*,s_c\) on
\(0<|n-N|<\delta_0\) such that \(0<s_*(n)<s_c(n)<s_0\).
The function \(s\mapsto\rho(E_s,n)\) increases strictly on
\([0,s_*(n)]\) and decreases strictly on \([s_*(n),s_c(n)]\). Its maximum on
\([0,s_0)\) is unique, and
\[
\begin{aligned}
  \rho(E_s,n)&>\rho(\D,n) &&(0<|s|<s_c(n)),\\
  \rho(E_s,n)&=\rho(\D,n) &&(|s|=s_c(n)),\\
  \rho(E_s,n)&<\rho(\D,n) &&(s_c(n)<|s|<s_0).
\end{aligned}
\]
Set \(\eta=|n-N|^{1/3}\) and \(\tau=\operatorname{sign}(n-N)\).
For \(d_1=1\) and \(d_{-1}=1/2\), the crossing satisfies
\begin{equation}\label{br:first-crossing}
  s_c(n)=\frac{2d_\tau a}{\alpha}\eta+O(\eta^2).
\end{equation}
For real \(K\), let \(r(K)>0\) solve
\begin{equation}\label{br:positive-cubic}
  r^3+\tfrac32\alpha^2 K^2r=a^3 .
\end{equation}
Then, uniformly on compact real \(K\)-intervals,
\begin{equation}\label{br:scaled-profile}
  \rho(E_{\eta K},N+\tau\eta^3)
  =\alpha+\eta\min\{-d_\tau r(K),-\alpha|K|/2\}+O(\eta^2).
\end{equation}

For \(0\le s<s_*(n)\), the active eigenfields are even under inversion.
The least modulus comes from a simple positive real eigenvalue above
\(N\) and a simple nonreal conjugate pair below \(N\).
For \(s_*(n)\le s\le s_c(n)\), an odd eigenfield attains the least
modulus. Its positive real eigenvalue is simple for
\(s_*(n)<s\le s_c(n)\). At the maximum above \(N\), the common
positive eigenvalue has algebraic and geometric multiplicity two,
with one state of each inversion parity. At the maximum below \(N\),
three distinct, algebraically simple values have the same least modulus.

At \(n=N\) one has
\(\rho(E_s,N)=\alpha-\alpha|s|/2+O(s^2)\).
The characteristic value \(\alpha\) of the resonant disk has geometric
multiplicity three and algebraic multiplicity five.
\end{theorem}

\begin{proof}
\emph{Radial and angular branches at the disk.}
For \(n>N\), take \(\eta=(n-N)^{1/3}\). Lemmas~\ref{lem:radial-cubic}
and~\ref{dh:disk-root} give the simple active radial root
\begin{equation}
  \ell(n)=\alpha-a\eta+O(\eta^2).
  \label{eq:ellipse-disk-cubic}
\end{equation}
Let \(f(r)=J_0(\sqrt{\lambda}\,r)\) and
\(g(r)=J_0(\sqrt{n\lambda}\,r)\).
Lemma~\ref{dh:resonant-disk} excludes \(m\ge2\) at \(\alpha\).
The matching matrix has rank one in both remaining orders.
For \(m=0\) this follows from the nonzero radial derivatives of
\(f,g\) at resonance. For \(m=1\) the two boundary values are
nonzero and the common Robin value is \(-1\). Thus the kernel
has one radial state and one first-angular state for each of
cosine and sine.

\emph{Analytic reduction on the fixed disk.}
Pulling back by \(M_s\) gives the complex-bilinear form on
\(H_0^2(\D;\mathbb C)\)
\begin{align*}
  Q_{\lambda,n,s}(u,v)
  ={}&\int_\D
    (e^s u_{xx}+e^{-s}u_{yy})(e^s v_{xx}+e^{-s}v_{yy})\\
  &-(n+1)\lambda\int_\D(e^s u_xv_x+e^{-s}u_yv_y)
    +n\lambda^2\int_\D uv .
\end{align*}
The form depends holomorphically on \((\lambda,n,s)\). For real
\(n,s\), conjugating the test field gives the clamped pencil
in \eqref{eq:q}. The form is invariant under inversion and the coordinate
reflections. Reflection across the horizontal axis separates
the two first-angular states in the inversion-odd space.
We thus have three spaces, each with a one-dimensional kernel
at \((\alpha,N,0)\). At the base point the pencil is self-adjoint
for the Laplacian inner product and is the identity plus a compact
operator. On the orthogonal complement of each kernel, the block
stays invertible near the base point, including for complex
parameters. Eliminate it in each space to obtain a holomorphic
scalar Schur function whose zeros are the nearby characteristic
values in that space.

In the even space use the fixed real radial generator
\begin{equation}\label{eq:resonant-radial-generator}
  U_*(r)=\bigl(g'(1)f(r)-f'(1)g(r)\bigr)\big|_{(\lambda,n)=(\alpha,N)}
\end{equation}
and let \(Y\) be its complement. The Schur state
\(e=e_{\lambda,n,s}\) is \(U_*+y\), where \(y\in Y\) and
\(Q_{\lambda,n,s}(e,Y)=0\). Set
\(S(\lambda,n,s)=Q_{\lambda,n,s}(e,e)\).
Rotation by \(\pi/2\) exchanges \(s\) and \(-s\), fixes \(U_*\), and
preserves \(Y\), so \(S\) is even in \(s\).
To relate \(S\) to \(D_0\) at \(s=0\), define \(W=g'(1)f-f'(1)g\)
and \(v=W-D_0(\lambda,n)\).
Then \(v\) is clamped on \(\D\). Since \(W\) solves the differential
pencil equation, for every clamped \(w\) we have
\[
  Q_{\lambda,n,0}(v,w)=-D_0(\lambda,n)n\lambda^2\int_\D w .
\]
If \(p\) denotes the coefficient of \(U_*\) in the fixed
decomposition, symmetry and \(Q_{\lambda,n,0}(e,Y)=0\) give
\[
  p(v)S(\lambda,n,0)=Q_{\lambda,n,0}(v,e)
      =-D_0(\lambda,n)n\lambda^2\int_\D e .
\]
At the base point \(p(v)=1\) and
\[
  \int_\D U_*=
  \left.2\pi f'(1)g'(1)\left(\frac1\zeta-\frac1\alpha\right)
  \right|_{(\lambda,n)=(\alpha,N)}\ne0.
\]
Hence \(S(\lambda,n,0)\) is a nonvanishing analytic multiple of
\(D_0(\lambda,n)\) near the base point. If \(c_3\ne0\) denotes its
cubic coefficient at \((\alpha,N,0)\), then, uniformly for bounded
complex \(z\),
\begin{align}
  S(\alpha+\eta z,N+\eta^3,0)
       &=c_3\eta^3(z^3+a^3)+O(\eta^4), \label{eq:ellipse-even-disk}\\
  S_\lambda(\ell(n),n,0)
       &=3c_3a^2\eta^2+O(\eta^3). \label{eq:ellipse-disk-derivative}
\end{align}

In the odd space, let \(\Psi_1\) be the cosine state in
\eqref{el:trial} and let \(\Psi_2\) have the same radial factor and
angular factor \(\sin\theta\). Use the moments in \eqref{el:moments}
and the affine pullback factors in \eqref{el:affine-moments} with
\(t=e^s\). At \((\alpha,N,0)\) these give
\[
  Q_\lambda(\Psi_1,\Psi_1)=-\frac{\pi\alpha(N-1)^2}{2},\qquad
  Q_s(\Psi_1,\Psi_1)=\frac{\pi\alpha^2(N-1)^2}{4}.
\]
Let \(c_{\mathrm{ang}}=-\pi\alpha(N-1)^2/2\) be the common
spectral derivative in the two angular sectors with this normalisation.
The terms involving derivatives of the Schur state vanish at the
kernel point. Thus the implicit function theorem gives a simple
branch with \(\partial_s\lambda=\alpha/2\), the ratio of the
negative \(s\)-derivative to the \(\lambda\)-derivative above.
Conjugation makes the branch real for real \(n,s\). Rotation
exchanges the two odd reflection spaces and yields
\begin{equation}
  \lambda_\pm(n,s)=\alpha\pm\frac{\alpha}{2}s
                       +O\bigl(s^2+|n-N|\bigr),
  \qquad \lambda_-(n,s)=\lambda_+(n,-s).
  \label{eq:ellipse-odd-branches}
\end{equation}
Each branch is unique in its reflection space near \(\alpha\).

\emph{The mixed term in the even Schur function.}
Expand the even function in \(s\) as
\[
  S(\lambda,n,s)=S(\lambda,n,0)+B(\lambda,n)s^2+O(s^4)
\]
with \(B\) analytic. We find its linear term in \(\lambda-\alpha\)
from the fixed-contrast Hessian. For each fixed \(n>N\), the
simple disk root continues in the even subspace and remains
active for sufficiently small \(s\).
The centred equal-area graph of \(E_s\) has
\(h_s=-s\cos(2\theta)/2+O(s^2)\) in \(C^{2,\vartheta}\).
Thus the two Fourier coefficients at \(m=\pm2\) are
\(-s/4+O(s^2)\). Equation~\eqref{eq:fixed-graph-root} and the
upper bound in \eqref{dh:coefficient-coercivity} give the
quadratic coefficient \(\ell(n)B_2(n)/4\) for this continuation.
Substitute the expansion in \(S=0\) to obtain
\[
 B(\ell(n),n)=-S_\lambda(\ell(n),n,0)\frac{\ell(n) B_2(n)}4 .
\]
For the radial field \(U=e_{\ell(n),n,0}\), let \(b=\Delta U(1)\).
The disk dilation identity \eqref{eq:disk-dilation-derivative} gives
\(S_\lambda(\ell(n),n,0)=-\pi b^2/\ell(n)<0\).
The derivatives of the Schur state vanish from this identity at the
root. Comparison with \eqref{eq:ellipse-disk-derivative} gives \(c_3<0\).
The common boundary logarithmic derivative has the simple pole
\begin{equation}
  \kappa=-\frac{2\alpha}{a\eta}+O(1),
  \label{eq:ellipse-kappa}
\end{equation}
by \eqref{eq:ellipse-disk-cubic} and the simple zero of \(J_0\).
By \eqref{dh:B2}, \(B_2=-\kappa+O(1)\). It follows from
\eqref{eq:ellipse-disk-derivative} that
\[
 B(\ell(n),n)=-\tfrac32 c_3 a\alpha^2\eta+O(\eta^2).
\]
Analyticity and \eqref{eq:ellipse-disk-cubic} therefore give
\[
  B(\alpha,N)=0,\qquad B_\lambda(\alpha,N)=\tfrac32 c_3\alpha^2 .
\]
Set \(u=\lambda-\alpha\) and \(v=n-N\). The Taylor expansion gives
\begin{equation}\label{br:schur-taylor}
 \frac{S(\alpha+u,N+v,s)}{c_3}
 =u^3+a^3v+\tfrac32\alpha^2us^2
  +O\bigl(|u|^4+|uv|+|v|^2+|u|^2|s|^2+|v||s|^2+|s|^4\bigr).
\end{equation}
In particular, under \(u=\eta z\), \(v=\tau\eta^3\) and
\(s=\eta K\), the normalised function is
\begin{equation}\label{eq:ellipse-even-normal-form}
 \frac{S(\alpha+\eta z,N+\tau\eta^3,\eta K)}{c_3\eta^3}
 =z^3+\tfrac32\alpha^2K^2z+\tau a^3+O(\eta).
\end{equation}
The quotient extends holomorphically through \(\eta=0\) for bounded
\(z,K\). This follows from the powers of \(\eta\) in the Taylor series.

\emph{Comparison of the full least moduli.}
Choose \(R>\alpha\) so that the resonant disk has just the
value \(\alpha\) in \(\{|\lambda|\le R\}\), by
Lemma~\ref{dh:resonant-disk} and discreteness. Remove a small open
disk about \(\alpha\). On the remaining compact set the inverse
perturbation estimate gives invertibility for \(n,s\) near \(N,0\).
Inside the small disk, Rouch\'e's theorem gives three even zeros
counted with multiplicity and \eqref{eq:ellipse-odd-branches} gives
two simple zeros in their odd reflection spaces. At the resonant
disk this proves the multiplicities of \(\alpha\).

For \(p=\tfrac32\alpha^2K^2\), the cubic in
\eqref{eq:ellipse-even-normal-form} has the roots
\[
 -\tau r(K),\qquad
 \frac{\tau r(K)}2\ \pm i\sqrt{\frac{3r(K)^2}{4}+p}.
\]
On each compact real \(K\)-interval these roots are simple and
uniformly separated. The analytic implicit function theorem
gives one root of the normalised function near each of them.
Cover the interval by finitely many complex neighbourhoods.
Holomorphic dependence gives \(O(\eta)\) errors in \(C^2\)
with respect to \(K\). The roots are even in \(K\), and the
nonreal roots are conjugate for real parameters. Since
\(|\alpha+\eta z|=\alpha+\eta\operatorname{Re}z+O(\eta^2)\), the
least even modulus \(C_\tau(\eta,K)\) comes from the real root
when \(\tau=1\) and from the conjugate pair when \(\tau=-1\).
Use the positive square root of the product of the latter two
eigenvalues to extend their common modulus analytically in the real
parameters near \(\eta=0\). In both cases
\[
 H_\tau(\eta,K):=\frac{C_\tau(\eta,K)-\alpha}{\eta}
   =-d_\tau r(K)+O(\eta)
\]
in \(C^2\) on compact real \(K\)-intervals. At \(K=0\) the least even modulus is
the disk value by Lemma~\ref{dh:disk-root} and
Theorem~\ref{uc:active-pair}. The odd branches agree at \(s=0\)
and their derivatives keep opposite signs near the base point.
By \eqref{eq:ellipse-odd-branches}, for \(K\ge0\) the smaller odd
value is
\[
 L_\tau(\eta,K):=\lambda_-(N+\tau\eta^3,\eta K)
   =\alpha-\tfrac{\alpha}{2}\eta K+O(\eta^2).
\]
The least modulus must come from the five roots inside the contour.
For \(K\ge0\) in each fixed bounded interval we therefore have
\(\rho(E_{\eta K},N+\tau\eta^3)=\min\{C_\tau,L_\tau\}\).
A quarter-turn gives \eqref{br:scaled-profile} for \(K<0\).

The even modulus rises strictly from the disk value. Indeed,
\[
 \frac{-r'(K)}{K}
 =\frac{3\alpha^2r(K)}{3r(K)^2+\tfrac32\alpha^2K^2}>0,
\]
with limit \(\alpha^2/a\) at zero. Integrating \(\partial_{KK}H_\tau\)
from zero and using evenness shows that
\(\partial_K H_\tau/K\) converges to \(-d_\tau r'/K\) uniformly
on each compact \(K\)-interval. The lower odd branch decreases
strictly on \(0\le s<s_0\), since its derivative at resonance is
\(-\alpha/2\), and remains positive for small \(s_0\).
Choose \(K_0>2a/\alpha\). For small \(\eta\) the odd value starts
above the disk value at \(K=0\), and falls below it by \(K=K_0\).
As the even modulus rises, the two meet at a unique \(s_*(n)\).
The odd value then crosses the disk value at \(s_c(n)\). The equality
\[
 -\tfrac{\alpha}{2}s_c(n)+O(\eta^2)
  =-d_\tau a\eta+O(\eta^2)
\]
gives \eqref{br:first-crossing}. For \(s_c(n)<s<s_0\) the lower odd
value bounds \(\rho(E_s,n)\) from above and has already crossed below
the disk value. This also gives uniqueness of the maximum on
\([0,s_0)\).

At the switch above \(N\), the real even and lower odd branches
coincide. Each is simple in its invariant space and the other roots
are separated from their common value. Below \(N\), the even conjugate
pair and the odd value have equal moduli and are distinct. The
remaining two values have strictly larger moduli at the switch.

At \(n=N\), use the same analytic coefficients with
\(\sigma=|s|\) and \(\lambda=\alpha+\sigma z\). Then
\[
  \frac{S(\alpha+\sigma z,N,s)}{c_3\sigma^3}
     =z^3+\tfrac32\alpha^2 z+O(\sigma)
\]
uniformly for bounded \(z\). Its limiting zeros
\(0,\ \pm i\sqrt{3/2}\,\alpha\) are simple and have zero real part.
Rouch\'e's theorem on circles of radius \(C\sigma\) about these
simple roots, for sufficiently large fixed \(C\), gives errors
\(O(\sigma)\) in \(z\).
The even characteristic values therefore have modulus
\(\alpha+O(s^2)\).
By \eqref{eq:ellipse-odd-branches}, the smaller odd modulus is
\(\alpha-\alpha|s|/2+O(s^2)\), giving the endpoint expansion.
\end{proof}

\subsection{Uniform stability at the resonance scale}
\label{sec:uniform-resonance-stability}

At resonance the first angular values meet the active radial value.
The ellipse symmetries let us follow these branches separately.
A general graph can couple their eigenfields, so near \(N\) we keep
the radial state and both first angular states in the same reduction.

\begin{proof}[Proof of Theorem~\ref{main:two-sided-radius}]
Let \(\eta=|n-N|^{1/3}>0\) and \(\tau=\operatorname{sign}(n-N)\),
so \(n=N+\tau\eta^3\). Set \(\varepsilon=\|h\|_{C^{2,\vartheta}}\), \(L=\|h\|_{L^2}\), and
\(H=\|h\|_{H^{1/2}}\) with the circle norm
\eqref{main:half-norm}. We use
\begin{equation}\label{eq:resonance-graph-constraints}
 \int_0^{2\pi}(h+h^2/2)\dd\theta=0,\qquad
 \int_0^{2\pi}e^{i\theta}(1+h)^3\dd\theta=0,\qquad
 H^2\le C\varepsilon L .
\end{equation}
The first two identities express the area and centroid constraints.
The last bound follows by interpolating \(L^2\) and \(H^1\).
In particular,
\(\bigl|\int_0^{2\pi} e^{i\theta}h\dd\theta\bigr|\le C L^2\).

\emph{A fixed complement and trace corrections.}
Let \(Q_h=Q_h(\lambda,n)\) be the complex bilinear form from
\eqref{eq:q}, with the conjugation removed. We use the integrals
on \(H^2(\Omega_h)\) so that we can evaluate the form before
correcting the clamped traces. To keep the complementary space
fixed, pull the fields back to \(H^2(\D)\) by
\(\Phi_h(r,\theta)=(r+\chi(r)h(\theta),\theta)\) in polar coordinates,
where \(\chi\) equals one near \(r=1\) and vanishes off a fixed
collar. As in the proof of Theorem~\ref{uh:local}, the pullback
preserves the clamped spaces and gives
\(\|Q_h-Q_0\|_{H^2\times H^2}\le C\varepsilon\) uniformly near
\((\lambda,n)=(\alpha,N)\). We use the same notation for the
pulled-back forms and fields.

Let \(Y\subset H_0^2(\D;\mathbb C)\) be the orthogonal complement of
the full resonant kernel in the Laplacian inner product. That kernel
is spanned by \(U_*\) in \eqref{eq:resonant-radial-generator} and the
two first-angular fields \(\Psi_1,\Psi_2\) from the proof of
Theorem~\ref{thm:ellipse-resonance}, with angular factors
\(\cos\theta,\sin\theta\). On \(Y\), the compact-operator representation and
self-adjointness give invertibility at resonance. The block remains
uniformly invertible for small perturbations, including complex \(\lambda\).
For an \(H^2\) field \(E\), let \(\Pi_h E\in Y\) solve
\(Q_h(\Pi_h E,y)=Q_h(E,y)\) for all \(y\in Y\). Eliminating
\(Y\) leaves the form \(Q_h(E,F)-Q_h(\Pi_h E,\Pi_h F)\) on
a complementary basis of clamped fields. The operator \(\Pi_h\)
is uniformly bounded from \(H^2\) into \(Y\). At the same spectral parameters,
\(\|\Pi_h-\Pi_0\|_{H^2\to H^2}\le C\varepsilon\) by the inverse
identity and the pulled-back form bound.

For \(\lambda=\alpha+\eta z\), with \(z\) in a fixed bounded complex
set, take the radial solution \(U=g'(1)f-f'(1)g\) from the proof of
Theorem~\ref{thm:ellipse-resonance}. Set \(F=\Delta U\) and \(b=U''(1)\).
The boundary values are \(U(1)=D_0(\lambda,n)\) and \(U'(1)=0\).
Lemma~\ref{lem:radial-cubic} gives \(D_0=O(\eta^3)\). Since \(b=0\)
at resonance and the radial solution is analytic, \(b=O(\eta)\). All fixed-order
derivatives on a fixed neighbourhood of \(\overline\D\) are bounded.
At \((\alpha,N)\), \(F_*=\Delta U_*\) satisfies
\(F_*'(1)=(\zeta-\alpha)f'(1)g'(1)\ne0\).
Use the rotation-equivariant trace lift \(\mathcal L\) from the proof
of Theorem~\ref{uh:local}. To correct both traces of \(U\) on
\(\Omega_h\), define the pullback of \(Z\) by
\[
 Z=D_0+\mathcal L\bigl(U(1+h)-D_0,\,U'(1+h)\bigr).
\]
Since \(\partial_r\Phi_h=e_r\) at the circle, the two traces
match. The value trace of \(U-Z\) vanishes, and hence so does
its tangential derivative. The radial direction is transverse
to the graph, so \(U-Z\) is clamped. For \(\varepsilon\le\eta\),
\begin{equation}\label{eq:resonance-radial-lift}
 \|Z-D_0-b\mathcal L(0,h)\|_{H^2}\le C\varepsilon H,\qquad
 \|Z\|_{H^2}\le C(\eta^3+\eta H).
\end{equation}
Indeed \(U'(1+h)-bh=h^2 A(h)\) for a smooth function \(A\) with
uniformly bounded derivatives. Its \(H^{1/2}\) norm is at most
\(C\varepsilon H\) by multiplication by \(h A(h)\) in \(C^1\).
The value difference has the same \(L^2\) bound, and its angular
derivative is \(h\cdot h'[b+hA(h)]\). The coefficient in brackets
together with \(h'\) has \(C^1\) norm \(O(\varepsilon)\), giving the
\(H^{3/2}\) bound for the value. Correct the two physical \(\Psi_i\)
in the same way by lifts \(Z_i\), of \(H^2\) norm at most \(CH\).
Their value and radial derivative traces at \(r=1+h\) have
factors \(h^2\) and \(h\), respectively, each times a smooth
function of \((\theta,h)\) with bounded derivatives.
Differentiate the value trace and apply the same \(C^1\) multiplier
bound.
All radial constructions are holomorphic in \(\lambda\). The three
clamped fields \(U-Z,\Psi_1-Z_1,\Psi_2-Z_2\) are transverse to \(Y\)
by convergence in \(H^2\) to the three resonant generators.
They give a holomorphic symmetric Schur matrix \(S_h\) after
eliminating \(Y\). Zeros of its determinant count the characteristic
values with algebraic multiplicity.

\emph{Counting characteristic values near resonance.}
Apply Green's identity to the smooth solution \(U\). The identity
extends to \(H^2\) tests by the trace theorem and gives \(Q_h(U,y)=0\)
for clamped \(y\). Since \(Z\) has the traces of \(U\), we also have
\(Q_h(U,Z)=Q_h(U,U)\). Thus the radial diagonal of \(S_h\) is
\begin{equation}\label{eq:resonance-radial-diagonal}
 (S_h)_{00}=-Q_h(U,U)+Q_h(Z,Z)-Q_h(\Pi_h Z,\Pi_h Z).
\end{equation}
On the disk \(Q_0(U,U)=-2\pi F'(1)D_0\), by the boundary Green
identity and \(U'(1)=0\). For the same physical \(U\), the density
in \(Q_h(U,U)\) is radial and its radial derivative on the swept
collar is \(O(\eta+\varepsilon)\), since \(F(1)=b=O(\eta)\)
and \(U'(1)=0\). The constant density contribution cancels by area,
so \(|Q_h(U,U)-Q_0(U,U)|\le C(\eta+\varepsilon)L^2\).
The last two terms of \eqref{eq:resonance-radial-diagonal} are
\(O((\eta^3+\eta H)^2)\). It follows that, for
\(\varepsilon\le c_0\eta\),
\[
 \eta^{-3}(S_h)_{00}=c_3(z^3+\tau a^3)+O(\eta+c_0^2).
\]
Here \(c_3=2\pi F_*'(1)c_D\), with \(c_D\) from
Lemma~\ref{lem:radial-cubic}. This is the coefficient in
\eqref{eq:ellipse-even-disk}, since on the disk the Schur state
of the ellipse proof and the field \(U-D_0\) after eliminating \(Y\)
differ by a normalisation tending to one and hence have the same
leading radial diagonal term.

Before elimination the angular block differs from the disk form
on \(\Psi_1,\Psi_2\) by \(O(\varepsilon)\). The physical fields
solve the differential pencil at \((\alpha,N)\). On \(Y\), the
spectral shift contributes \(O(\eta)\) and the trace corrections
contribute \(O(H)\), giving a residual of \(O(\eta+H)\).
Thus the angular block of \(S_h\), divided by \(\eta\), is
\(c_{\mathrm{ang}} z \mathrm{Id}_{\mathbb C^2}+O(\eta+c_0)\).
For the mixed entries,
\(Q_h(U-Z,\Psi_i-Z_i)=-Q_h(Z,\Psi_i-Z_i)\).
Their absolute values after elimination are \(O(\eta^3+\eta H)\)
by \eqref{eq:resonance-radial-lift}, the bounded form, and the
residual bounds. Since \(H\le C\varepsilon\) and
\(\varepsilon\le c_0\eta\), we obtain
\begin{equation}\label{eq:resonance-scaled-matrix}
 T_\eta^{-1}S_h T_\eta^{-1}
   =\operatorname{diag}\bigl(c_3(z^3+\tau a^3),c_{\mathrm{ang}}z,
                                  c_{\mathrm{ang}}z\bigr)
       +O(\eta+c_0),
 \qquad T_\eta=\operatorname{diag}(\eta^{3/2},\eta^{1/2},\eta^{1/2}).
\end{equation}

Take small, fixed, disjoint circles about the three roots of
\(z^3+\tau a^3\) and about zero. The limiting determinant is
bounded away from zero on each circle. For small \(c_0,\eta\),
Rouch\'e's theorem gives one zero inside each of the three circles
about the cubic roots and two inside the circle about zero.
Choose \(R>\alpha\) so that \(\alpha\) is the only disk value
in \(\{|\lambda|\le R\}\) at \(n=N\). Outside a small fixed disc
about \(\alpha\), the collar pullback bound and continuity in \(n\)
give invertibility in this region. On the fixed disc the block on
\(Y\) stays invertible and the corrected fields stay transverse to
\(Y\), by continuity at \((\lambda,n,h)=(\alpha,N,0)\). The determinant
of the unscaled Schur matrix is holomorphic there. At \(n=N\) and
\(h=0\) its zero at \(\alpha\) has order five by
Theorem~\ref{thm:ellipse-resonance}. Rouch\'e's theorem preserves
this count on the fixed disc, so the scaled zeros exhaust it.

For \(\tau=1\), the circle about \(-a\) lies strictly to the left
of the other three. Conjugation fixes its unique zero \(z\), so \(z\)
is negative real. The characteristic value \(\lambda=\alpha+\eta z\)
is positive for small \(\eta\), since \(\alpha>0\) and \(z\) is bounded.
For \(\tau=-1\), the circles about
\(a e^{\pm 2\pi i/3}\) lie strictly to the left of those about
\(a\) and zero. Their zeros form a nonreal conjugate pair.
In both cases the leftmost circles give the least modulus, since
\(\left|\alpha+\eta z\right|=\alpha+\eta\Rea z+O(\eta^2)\)
uniformly on the scaled disks. Each selected circle contains
just one root counted with multiplicity, so its value is simple.

Let \(z_0=-a\) for \(\tau=1\) and \(z_0=a e^{2\pi i/3}\) for
\(\tau=-1\). Let \(\lambda_0\) and \(\lambda_h\) be the disk and
perturbed values whose scaled coordinates \(z=(\lambda-\alpha)/\eta\)
lie near \(z_0\). Then
\(\lambda_0=\alpha+\eta z_0+O(\eta^2)\).
By \eqref{eq:resonance-scaled-matrix} the angular block is invertible
on a fixed scaled disk about \(z_0\). Eliminate it to define the
radial Schur function \(\sigma_h\). Its scaled value is
\[
 \eta^{-3}\sigma_h(\alpha+\eta z)
   =c_3(z^3+\tau a^3)+O(\eta+c_0)
\]
there. On a smaller disk, Cauchy's estimate gives a derivative bound
in the scaled variable \(z\). Choose the counting circle there.

\emph{The weighted form estimate at the disk value.}
At \(\lambda=\lambda_0\) we have \(D_0=0\) and
\(F'(1)=\kappa b\), where
\[
 \kappa=\frac{\sqrt{\lambda_0}J_0'(\sqrt{\lambda_0})}
               {J_0(\sqrt{\lambda_0})}
       =\frac{2\alpha}{\eta z_0}+O(1).
\]
The first identity follows from the common radial logarithmic
derivative, and the second from the simple zero at \(\alpha\).
Since \(F'(1)\to F_*'(1)\ne0\), we have \(|b|\asymp\eta\).
On both sides of resonance \(\Rea(-\kappa)\asymp\eta^{-1}\).
The radial density in \(Q_h(U,U)\)
has value \(b^2\) and derivative \(2bF'(1)\) at \(r=1\).
Integrate its Taylor expansion over the swept collar against
\(r\,\dd r\,\dd\theta\). The area constraint cancels the constant
term, and the disk form is zero. Hence
\[
 -Q_h(U,U)=-bF'(1)L^2+O(\varepsilon L^2).
\]
Define \(\mathcal E_n(h)=Q_0(E,E)-Q_0(\Pi_0 E,\Pi_0 E)\)
for \(E=\mathcal L(0,h)\), at \(\lambda=\lambda_0\).
By \eqref{eq:resonance-radial-lift} and the operator bounds,
\begin{equation}\label{eq:resonance-weighted-remainder}
 (S_h)_{00}=-bF'(1)L^2+b^2\mathcal E_n(h)
           +O(\varepsilon L^2+\eta\varepsilon H^2).
\end{equation}
Indeed replacing \(Z\) by \(bE\) costs \(O(\eta\varepsilon H^2)\)
in the two quadratic terms of \eqref{eq:resonance-radial-diagonal},
and replacing \(Q_h,\Pi_h\) by \(Q_0,\Pi_0\) then costs
\(O(\varepsilon b^2H^2)\).

The quadratic form satisfies
\[
 \Rea \mathcal E_n(h)\ge cH^2-CL^2,\qquad |\mathcal E_n(h)|\le CH^2 .
\]
The bounded lift and projection give the upper bound. For the
lower bound, note that all clamped fields of angular orders
\(m\ge2\) belong to \(Y\). In each such order, eliminating
\(Y\) replaces the lift by \(V_m\) from \eqref{dh:Vm}
times the boundary mode. For nonreal \(\lambda_0\), use the continuation in
Section~\ref{uh:section}. This field has the same traces and solves the
homogeneous differential pencil. Green's identity gives \(d_m+1\),
with \(d_m=V_m''(1)\), for the energy divided by the squared
\(L^2\) norm of the boundary mode.
For \(m\ge3\), set \(A_j=j_{m,j}^2\) and
\(S_m(x,y)=\sum_j A_j/[(A_j-x)(A_j-y)]\). The Bessel product
gives \(d_m+1=(2S_m)^{-1}\), with \(x=\lambda_0\), \(y=n\lambda_0\).
Since \(\zeta<j_{3,1}^2\), the denominators stay a fixed fraction
of \(A_j\) uniformly in \(m\ge3\) near \((\alpha,\zeta)\).
At that point the sum is real positive and comparable to
\(\sum_j A_j^{-1}=1/[4(m+1)]\). Differentiating its terms
bounds the change in the sum by \(C\eta/(m+1)\). Inverting gives
\(\Rea(d_m+1)\ge c(m+1)\) for small \(\eta\).
The determinant exclusion at resonance bounds the order two term.
The uniform lift and projection estimates bound orders zero
and one on their finite-dimensional boundary spaces. We can
therefore sum over the orthogonal angular modes and use continuity
in \(H^{1/2}\).
Set \(G_n(h)=\mathcal E_n(h)-\kappa L^2\) and
\(W_\eta(h)=H^2+\eta^{-1}L^2\). Thus
\[
 \Rea G_n(h)\ge cW_\eta(h),\qquad |G_n(h)|\le CW_\eta(h)
\]
for small \(\eta\). In \eqref{eq:resonance-weighted-remainder}
the leading diagonal term is \(b^2 G_n(h)\).

It remains to bound the mixed entries more sharply at \(\lambda_0\).
Green's identity applied with the smooth \(\Psi_i\) as the
differentiated field gives a volume term \(O(\eta\|Z\|_{H^2})\)
in \(Q_h(Z,\Psi_i)\). In the boundary term with \(\partial_\nu Z\),
use \(\partial_\nu Z=U'(1+h)\nu\cdot e_r\) and
\((\nu\cdot e_r)\dd s=(1+h)\dd\theta\). The leading contribution
is \(b\int h\,\Delta\Psi_i(1,\theta)\dd\theta=O(|b|L^2)\)
by centroid and the first-angular factor. The other contributions
from this term are \(O(L^2)\), by \(U'(1+h)=bh+O(h^2)\) and
smoothness of \(\Psi_i\). The remaining flux multiplies the value
trace \(U(1+h)=O((\eta+\varepsilon)h^2)\) by uniformly bounded
coefficients, and is also \(O(L^2)\). Finally,
\(|Q_h(Z,Z_i)|\le C\eta H^2\), and the \(Y\)-elimination costs
at most \(C\eta H(\eta+H)\). In total the mixed row satisfies
\[
 |(S_h)_{0,\mathrm{ang}}|\le C(L^2+\eta^2H+\eta H^2)
     \le C(\varepsilon L+\eta^2H)
\]
by \eqref{eq:resonance-graph-constraints}.
At \(\lambda_0\) the inverse angular block has norm \(O(\eta^{-1})\)
by \eqref{eq:resonance-scaled-matrix}. Its contribution to the
radial Schur value has absolute value at most
\[
 C\eta^{-1}(\varepsilon L+\eta^2H)^2
 \le C(c_0^2+\eta)(\eta L^2+\eta^2H^2).
\]
Together with \eqref{eq:resonance-weighted-remainder}, this gives
\[
 \sigma_h(\lambda_0)=b^2G_n(h)+O\big((c_0+\eta)\eta^2 W_\eta(h)\big).
\]
At the disk the angular modes decouple. The derivative of its
radial scalar is \(\sigma_0'(\lambda_0)=-\pi b^2/\lambda_0\).
The disk dilation identity \eqref{eq:disk-dilation-derivative}
gives this derivative because the terms from differentiating the
Schur state vanish at the disk root.

By Cauchy's estimate on the scaled disk, the derivatives in \(z\)
of \(\eta^{-3}\sigma_h(\alpha+\eta z)\) and
\(\eta^{-3}\sigma_0(\alpha+\eta z)\) both differ from the derivative
of the limiting cubic by \(O(\eta+c_0)\) on a smaller disk.
Since \(|\sigma_0'(\lambda_0)|\asymp\eta^2\), this gives
\[
 \frac{|\sigma_h'(\lambda)-\sigma_0'(\lambda_0)|}
 {|\sigma_0'(\lambda_0)|}
 \le C\left(\eta+c_0+\frac{|\lambda-\lambda_0|}{\eta}\right).
\]
Shrink the scaled disk and \(c_0,\eta\) so that this relative error
is at most \(1/2\). The counting circle may be chosen inside this disk.
Integrating along the segment from \(\lambda_0\) to \(\lambda_h\)
first gives
\[
 |\lambda_h-\lambda_0|\le CW_\eta(h),\qquad W_\eta(h)\le Cc_0^2\eta .
\]
Substitute the displacement bound to reduce the relative
derivative error along this segment to \(O(\eta+c_0)\). It follows that
\[
 \lambda_h-\lambda_0=\frac{\lambda_0}{\pi}G_n(h)
       +O\big((\eta+c_0)W_\eta(h)\big).
\]
Taylor expansion of the modulus gives
\[
 |\lambda_h|-|\lambda_0|
   =\frac{|\lambda_0|}{\pi}\Rea G_n(h)
      +O\big((\eta+c_0)W_\eta(h)+W_\eta(h)^2\big).
\]
Choose \(c_0\) and then \(\delta_0\) small enough to absorb the errors for
\(0<|n-N|<\delta_0\).
This proves \eqref{eq:uniform-resonance-deficit}, including \(h=0\),
and gives the radius lower bound. For the upper bound, choose
\(K>2a/\alpha\) and take \(E_s\) with \(s=K\eta\).
Theorem~\ref{thm:ellipse-resonance} gives strict improvement on
both sides of \(N\). The ellipse has area \(\pi\), centroid zero
and polar graph \((e^s\cos^2\theta+e^{-s}\sin^2\theta)^{-1/2}-1\)
of \(C^{2,\vartheta}\) norm at most \(C\eta\).
\end{proof}

\begin{proof}[Proof of Theorem~\ref{main:local}]
For \(n\ne N\), Theorem~\ref{uh:local} gives the quadratic bounds for
centred graphs. Translating a sufficiently small smooth perturbation
to its centroid preserves its spectrum and gives another small graph.
At \(n=N\), Proposition~\ref{el:endpoint} gives improving ellipses
arbitrarily close to the disk. Dilation gives the result at each
prescribed area.
\end{proof}

\appendix
\section{Support rigidity and uniform quasiminimiser regularity}
\label{app:regularity}
\subsection{A uniform support comparison}

We compare each minimiser with a replacement on a ball. The
volume penalty accounts for the area the replacement adds or removes.

\begin{lemma}[Uniform comparison from a strict moment gap]
\label{lem:uniform-moment-qm}
Let \(t_j\) lie in a compact subset of \([0,\infty)\), and let
\(u_j\in\mathcal U_A(t_j)\) be envelope minimisers with \(I_1(u_j)=1\).
Suppose \(I_2(u_j)-2t_jI_0(u_j)\ge\delta>0\).
Set \(\Lambda_j=(I_2(u_j)-t_jI_0(u_j))/A\).
There are common \(r_0,C>0\) such that for every \(j\), every
\(p\in\R^2\), and every real replacement \(v\) with
\(v-u_j\in H_0^2(B_r(p))\) for \(0<r\le r_0\), using zero extension
off the ball,
\begin{equation}\label{eq:strict-moment-qm}
 I_2(u_j)+\Lambda_j A
 \le I_2(v)+\Lambda_j|\{v\ne0\}|+C\|u_j-v\|_2 .
\end{equation}
\end{lemma}

\begin{proof}
Each \(u_j\) has support area \(A\). The replacement differs from
\(u_j\) only on the ball, so \(a=|\{v\ne0\}|\) satisfies
\(|a-A|\le\pi r^2\) and \(a>0\) for small \(r\).
Dilating \(v\) to support area \(A\) gives
\[
 I_2(v)-h_A(t_j)\frac{A}{a}I_1(v)
           +t_j\frac{A^2}{a^2}I_0(v)\ge0 .
\]
Set
\[
 F_j(a)=I_2(u_j)-h_A(t_j)\frac{A}{a}I_1(u_j)
                 +t_j\frac{A^2}{a^2}I_0(u_j).
\]
The form identity at \(u_j\) gives \(F_j(A)=0\),
\(F_j'(A)=\Lambda_j\), and
\[
 F_j''(A)=\frac{2}{A^2}\big(2t_jI_0(u_j)-I_2(u_j)\big)
 \le-\frac{2\delta}{A^2}.
\]
The support Poincaré inequality bounds \(I_0(u_j)\) since
\(I_1(u_j)=1\). The envelope identity and the bound on \(h_A(t_j)\)
then bound \(I_2(u_j)\), so \(F_j'''\) is uniformly bounded near \(A\).
Taylor's formula and the strict bound on \(F_j''(A)\) give
\(F_j(a)\le\Lambda_j(a-A)\) on a common neighbourhood of \(A\).
Choose \(r_0\) so that \(|a-A|\le\pi r_0^2\) keeps \(a\) in this
neighbourhood.

Only replacements with \(I_2(v)+\Lambda_j a\le I_2(u_j)+\Lambda_j A\)
need an estimate. Since the \(\Lambda_j\) are positive and bounded,
this bounds \(I_2(v)\) uniformly. The support Poincaré inequality
and \(I_1(v)^2\le I_0(v)I_2(v)\) also bound \(I_0(v)\).
Integration by parts gives
\[
 |I_1(v)-I_1(u_j)|\le\|v-u_j\|_2\|\Delta(v+u_j)\|_2,\qquad
 |I_0(v)-I_0(u_j)|\le\|v-u_j\|_2\|v+u_j\|_2 .
\]
The form inequality after scaling gives
\(I_2(u_j)-I_2(v)\le F_j(a)+C\|v-u_j\|_2\),
which proves \eqref{eq:strict-moment-qm}.
\end{proof}

\subsection{Quasiminimisers near a positive disk profile}
\label{sec:qm-disk-input}

We use the numbering in the author version of Lamboley--Nahon
\cite{LN2026}. On a planar open set \(G\), the energy of a real
field \(u\in H^2(G)\) is
\[
 \mathcal E(u;G)=\int_G|\Delta u|^2+|\{u\ne0\}\cap G|.
\]
For \(\mu\ge0\), their class \(QM_\mu(G)\) consists of real functions
in \(H^2(G)\) satisfying
\(\mathcal E(u;G)\le \mathcal E(v;G)+\mu\|u-v\|_{L^2(G)}\)
for every \(v\in H^2(G)\) that agrees with \(u\) outside a compact subset
of \(G\). The classes \(QM(G)\) and \(M(G)\) correspond to
\(\mu=1\) and \(\mu=0\), respectively.
For \(u\in C^1\), their support is the canonical open set
\(\Omega_u=\{u\ne0\}\cup\{|\nabla u|\ne0\}\) of \eqref{eq:jet-support}.
It agrees with \(\{u\ne0\}\) up to a null set by Sobolev locality.

To use \cite[Definition~56 and Lemma~57]{LN2026}, we divide
\(u,v\) by \(\sqrt{\Lambda}\) when the volume penalty is \(\Lambda>0\).
This divides the error coefficient by \(\sqrt{\Lambda}\) and makes
the penalty one. With unit penalty and error coefficient \(\mu\),
set \(u_{p,r}(x)=r^{-2}u(p+rx)\). On returning to the physical ball,
the energy and \(L^2\) error acquire factors of \(r^2\) and \(r^3\),
respectively. The rescaled field \(u_{p,r}\) therefore has error
coefficient \(r\mu\). A compactly supported perturbation on the unit
ball gives an \(H_0^2\) perturbation on the physical ball.

\paragraph{The quasiminimal blow-up estimate.}
For flat and angular blow-ups, we use the iteration of
\cite[Proposition~66]{LN2026}. Assume \(V\in QM(B_1)\) has a blow-up
at \(0\in\partial\Omega_V\) of opening \(\Theta=\pi\) in the flat case
or \(\Theta=\omega\) in the angular case, where \(\omega\) is the root
of \(\tan\omega=\omega\) in \((\pi,3\pi/2)\).
Let \(P_0\) be a signed and rotated model of that opening.
The proof of Theorem~65 reverses the integrated inequality from
Theorem~63. We need an upper bound because the preceding estimate
in that proof subtracts the integral. Set
\(v(t,\theta)=e^{2t}V(e^{-t}(\cos\theta,\sin\theta))\) and
\(M=\|V\|_{H^1(B_1)}\). Let \(W(V,r)\) be the Weiss functional of
\cite[Eq.~(1.11)]{LN2026}, set \(W_t=W(V,e^{-t})\), and let
\(W(V,0)=\lim_{r\downarrow0}W(V,r)=\Theta/2\).
Integration of Theorem~63 with its constant
\(\lambda_0\) gives, for \(e^{-\tau}<1/2\),
\begin{align*}
 4\int_{\tau}^{\tau+1}
   \big(\|\partial_{tt}v\|_2^2+\|\partial_{t\theta}v\|_2^2\big)\,dt
 \le {}& W_\tau-W_{\tau+1}\\
       &+\lambda_0 M(1-e^{-1/2})e^{-\tau/2}.
\end{align*}
Let \(X=W_\tau-W_{\tau+1}\),
\(Y=W_{\tau+1}-\Theta/2\), and let \(J\) be the squared
\(H^1\) norm of \(\partial_t v\) on \((\tau,\tau+1)\times\mathbb S^1\).
Using the upper bound for the integral in the preceding estimate gives
\((1+D)X\ge d(Y+J)-C M e^{-\tau/2}\), with \(d>0\) and \(D\ge0\).
Consequently \(Y\le a(X+Y)-bJ+C'Me^{-\tau/2}\) for
\(a=(1+D)/(1+D+d)<1\) and \(b=d/(1+D+d)>0\).
For any \(k\) between \(\max(a,e^{-1/2})\) and one, a sufficiently
large correction \(\lambda_1 M e^{-\tau/2}\) gives
\[
 \mathcal W(\tau+1)\le k\mathcal W(\tau)-bJ,\qquad
 \mathcal W(t)=W_t-\Theta/2+\lambda_1 M e^{-t/2}.
\]
Monotonicity and \(W(V,0)\ge\Theta/2\) give
\(\mathcal W(\tau)\ge(\lambda_1-\lambda_0)Me^{-\tau/2}\).
With this lower bound, the remaining error coefficient is at most
\(C'+(k-a)\lambda_0+(e^{-1/2}-k)\lambda_1\).
In particular \(J\le C\mathcal W(\tau)\).
Integrate the same monotonicity inequality to infinity to bound
\(\int_{\tau}^{\infty}\|\partial_t\nabla_{t,\theta}v\|_2^2\,dt\)
by \(C\mathcal W(\tau)\). The bound for \(J\) controls
\(\partial_t v\) on \([\tau,\tau+1]\). On the next unit interval,
use Cauchy--Schwarz and
\(\partial_t v(t)=\partial_t v(t-1)+
\int_{t-1}^{t}\partial_{tt}v(\sigma)\,d\sigma\).
This bounds \(\partial_t v\) in \(H^1\) on the
two intervals by \(C\mathcal W(\tau)^{1/2}\). Integrating
\(\partial_t v\) from \(t\) to \(t+1\) therefore bounds
\(v(t+1,\theta)-v(t,\theta)\) in \(H^1\) on the first interval
by the same quantity. With \(r=e^{-\tau}\), the rescaled fields
\(V_{0,r}\) and \(V_{0,e^{-1}r}\) differ on \(B_1\setminus B_{e^{-1}}\)
by this time increment times the squared radial coordinate.
The coordinate change has bounded first derivatives on the fixed
annulus, so this gives the \(H^1\) increment in Theorem~65.

For the iteration in Proposition~66, suppose also that
\(\|V-P_0\|_{H^1(B_1)}\le\varepsilon\). The contraction and increment
hold whenever \(V_{0,e^{-\tau}}\) is sufficiently close to \(P_0\)
on \(B_1\setminus B_{e^{-1}}\) in \(H^1\), as required by Theorem~65.
The interior \(H^2\) estimate of Lemma~58 bounds the average
absolute value of the terms in the Weiss formula over \(1/4<r<3/8\).
By monotonicity, this bounds the corrected Weiss excess at \(r=1/4\).
Choose a fixed number \(K\) of contractions to make the excess at
\(r_*=e^{-K}/4\) sufficiently small. For the first \(K\) steps,
the rescaled errors are at most \(r_*^{-3}\varepsilon\), so those
steps apply for sufficiently small \(\varepsilon\).
From \(r_*\) onwards, the sum of the annular increments is bounded by
\(C\mathcal W(-\log r_*)^{1/2}/(1-\sqrt k)\). Choose \(K\) and then
\(\varepsilon\) so that this sum and the initial annular distance are
together below the threshold for Theorem~65 at every subsequent step.

On the annulus of radius \(e^{-j}\), scaling back multiplies
the squared \(H^1\) norm by at most \(e^{-4j}\). Summing over the
annuli gives the geometric bound on the whole ball \(B_1\).
The rescalings converge in \(H^1(B_1)\) with error \(Cr^\sigma\)
for some \(\sigma>0\) on the discrete scales. Bounded rescaling
and homogeneity of the blow-up extend this bound to the intervening
radii. The distance of the blow-up from \(P_0\) is at most
\(C(r^{-3}\varepsilon+r^\sigma)\) for every small \(r>0\).
Let \(\varepsilon\downarrow0\) at fixed \(r\), then let \(r\downarrow0\).

\begin{lemma}[Flat quasiminimiser chart]\label{lem:flat-qm-chart}
Let \(P_\nu(x)=\tfrac12(x\cdot\nu)_+^2\) for a unit vector \(\nu\)
and set \(P=P_{e_2}\), where \(e_2=(0,1)\). There are universal
\(\varepsilon_0,\sigma>0\) such that if
\(V\in QM(B_1)\) and
\(\|V-P\|_{H^1(B_1)}\le\varepsilon\le\varepsilon_0\),
then \(\Omega_V\) in \((-1/4,1/4)^2\) is the upper side of a
\(C^1\) graph whose \(C^1\) norm tends to zero with \(\varepsilon\).
At a point \(p\) of this graph let \(\nu_p\) be the inward unit normal.
With \(V_{p,s}(x)=s^{-2}V(p+sx)\),
\[
 \|V_{p,s}-P_{\nu_p}\|_{H^1(B_1)}\le C s^\sigma
\]
for all sufficiently small \(s>0\), uniformly in \(p\).
\end{lemma}

\begin{proof}
We follow the flat graph construction of
\cite[Propositions~53 and~67]{LN2026} with the quasiminimiser estimates.
Proposition~67 is stated for the exact minimiser class \(M(B_1)\).
Its proof and the proof of Theorem~8 use \(QM(B_1)\).
Lemmas~58 and~59 give interior \(H^2\) and Hessian BMO bounds.
Thus the Hessian is locally in \(L^p\) for each finite \(p\),
and Sobolev embedding gives a \(C^1\) representative.

\emph{Localisation and contacts.}
Assume \(\varepsilon>0\), since \(\varepsilon=0\) gives the model
itself. The \(H^2\) bound on a slightly larger disk and interpolation
give \(\|V-P\|_{C^0(B_{3/4})}\le C\varepsilon^{1/2}\).
Set \(\delta=\varepsilon^{1/6}\). For small enough \(\varepsilon\),
this implies \(V>0\) in \(B_{3/4}\cap\{x_2>\delta\}\).
If \(p\in B_{3/4}\) and \(p_2<-\delta\), the model vanishes on
\(B_\delta(p)\). The rescaled \(H^1(B_1)\) norm of \(V_{p,\delta}\)
is at most \(\delta^{-3}\varepsilon\). Lemma~60 excludes support
near \(p\). Thus the free boundary in \(B_{3/4}\) lies in
\(\{|x_2|\le\delta\}\).

Let \(C_-=\{(x,y):y<-|x|/2\}\).
For each \(|x|\le1/2\), let \(g(x)\) be the greatest \(y\) such that
\(((x,y)+C_-)\cap B_{3/4}\) is disjoint from \(\Omega_V\).
The strip confines \(g(x)\) to \([-\delta,\delta]\).
Choose support points in cones whose heights decrease to \(g(x)\).
The strip bounds their horizontal distance from \(x\) by \(O(\delta)\),
so they lie in \(B_{5/8}\) for small enough \(\varepsilon\).
A limit point \(q\) is a boundary contact on the closed cone based
at \((x,g(x))\). On the open cone \(V=\nabla V=0\), and continuity
gives the same values on its faces.

At a cone vertex the upper density of \(\Omega_V\) is bounded by
\((2\pi-2\arctan 2)/(2\pi)<\omega/(2\pi)\). Indeed,
\(2\pi-2\arctan 2\in(\pi,3\pi/2)\), and its tangent is \(4/3\),
which is below its argument. Since \(\tan t-t\) increases on
\((\pi,3\pi/2)\), this angle is less than \(\omega\), the root denoted
by \(t_1\) in \cite{LN2026}. At a nonvertex contact the exterior contains
a local half-plane and the upper density is at most \(1/2\).
In either case the quasiminimiser blow-up classification in
\cite[Lemmas~62 and~64]{LN2026} gives convergence of the support
indicators. The density bound excludes angular and full-density
blow-ups, leaving a flat (type-I) blow-up with limiting Weiss energy
\(\pi/2\).

Fix \(R=1/16\). The rescaling \(V_{q,R}\) belongs to \(QM(B_1)\).
The perturbation has norm at most \(R^{-3}\varepsilon\), and the
rescaled model is \(\tfrac12(x_2+q_2/R)_+^2\). Hence the distance
from \(V_{q,R}\) to \(P\) in \(H^1(B_1)\) is at most
\(C_R(\varepsilon+|q_2|)\).
The blow-up estimate now applies with limiting Weiss energy \(\pi/2\).
It gives a unique positive limit \(P_{\nu_q}\), with
\(\nu_q\to e_2\) uniformly as \(\varepsilon\to0\), and a uniform
power rate after scaling back. At a nonvertex contact the exterior
half-plane would align that blow-up with the oblique cone face.
Since \(\nu_q\) is close to \(e_2\), the contact is the vertex
\(q=(x,g(x))\).
The exterior cones at these vertices give
\(|g(x)-g(x')|\le |x-x'|/2\).

\emph{Exclusion of additional boundary points.}
Let \(G\) be this contact graph for \(|x|\le1/2\).
Suppose a boundary point \(q\) in the strip with \(|q_1|\le1/3\)
does not belong to \(G\). Take a nearest point \(p\in G\) and set
\(d=|q-p|>0\) and \(s=4d\). Since \(d\le2\delta\), the contact
blow-up estimate gives \(\|V_{p,s}-P\|_{H^1(B_1)}=o(1)\) as
\(\varepsilon\to0\), uniformly in \(p,q\).
Apply the strip estimate and the contact construction to \(V_{p,s}\).
The scaled point \((q-p)/s\) has norm \(1/4\) and vertical
coordinate \(o(1)\). By the Lipschitz bound, the original contact
point with horizontal coordinate \(q_1\) lies within the chart.
Its exterior cone remains empty on the smaller ball, so it belongs
to the scaled contact graph. Indeed, a cone based any higher would
contain the contact point in its interior. This scaled contact
point has vertical coordinate \(o(1)\) and the same horizontal
coordinate as \((q-p)/s\). Its distance from \((q-p)/s\) is
therefore \(o(1)<1/4\), contrary to the choice of \(p\).
The strip bounds identify the upper side of the graph as the
support and the lower side as its exterior.

\emph{Regularity of the graph.}
At each point \(p\), the rescaled graphs are uniformly Lipschitz.
The local \(H^2\) bound and \(H^1\) convergence give locally
uniform convergence of the fields to \(P_{\nu_p}\). Every compact
subset of its positive side therefore lies in the support at small
scales. On compact subsets strictly on the zero side, the \(H^1\)
norms tend to zero, so Lemma~60 excludes support there.
The rescaled graphs thus converge to the boundary line of
\(P_{\nu_p}\), giving the derivative at \(p\) and inward normal
\(\nu_p\).
For each fixed small \(s\), the rescalings \(V_{q,s}\) converge
to \(V_{p,s}\) in \(H^1(B_1)\) as \(q\to p\), by continuity of
translations. The uniform blow-up estimates then give
\(\limsup_{q\to p}\|P_{\nu_q}-P_{\nu_p}\|_{H^1(B_1)}\le 2Cs^\sigma\).
Let \(s\downarrow0\). The model determines its inward normal, which
therefore varies continuously.
The strip bound and uniform convergence of the normals to \(e_2\)
give the small \(C^1\) norm.
\end{proof}

\begin{lemma}[Positivity under uniform local quasiminimality]
\label{lem:uniform-qm-positivity}
Let \(U_k\to U_*\) strongly in \(H^2(\R^2)\), with real functions.
Suppose \(U_*\) is the zero extension of a smooth clamped function
that is positive in \(\D\) and has interior Laplacian trace one on
\(\partial\D\). Suppose there are \(r_0>0\) and \(0\le\mu<\infty\) such that
each \(U_k\) belongs to \(QM_\mu(B_{r_0}(p))\) for every \(p\in\mathbb R^2\).
Then \(U_k>0\) throughout \(\Omega_{U_k}\) for all large \(k\).
\end{lemma}

\begin{proof}
Rescale and apply \cite[Lemmas~58--59]{LN2026} to obtain \(C^1\)
representatives. Strong \(H^2(\mathbb R^2)\) convergence gives
uniform convergence, so \(U_k>0\) on each fixed smaller concentric
disk for all large \(k\). For \(\delta>0\) choose
\(0<r<\min\{1,r_0,\delta/2,(1+\mu)^{-1}\}\).
For a centre outside the \(\delta\)-neighbourhood of the closed disk,
\(U_*\) vanishes on \(B_r(p)\) and
\[
 \|(U_k)_{p,r}\|_{H^1(B_1)}
 \le r^{-3}\|U_k-U_*\|_{H^1(\mathbb R^2)}.
\]
The right-hand side tends uniformly to zero. Thus
\cite[Lemma~60]{LN2026} excludes support there for large \(k\),
and the boundary lies in a collar whose width tends to zero.

To cover the collar by flat charts, centre a chart at each point
of \(\partial\D\) and rotate the inward normal to \(e_2\). In these
coordinates the signed distance to the circle is \(rx_2+O(r^2)\)
on the rescaled ball. The leading term of the clamped Taylor
expansion is one half the square of its positive part. Thus the
rescaled zero extension of \(U_*\) tends to \(P\) in \(H^1(B_1)\)
uniformly along the circle. Choose one small radius
\(r\le r_0\) with \(r\mu\le1\) for which this error is below
\(\varepsilon_0/2\). The scaled \(H^1\) error of \(U_k-U_*\) is at most
\(r^{-3}\|U_k-U_*\|_{H^1}\). Lemma~\ref{lem:flat-qm-chart} applies
at every point of the circle for all large \(k\). The collar estimate
ensures that every free boundary point is in the interior of a
chart of this fixed radius.

For \(q\in\Omega_{U_k}\), let \(d(q)=\dist(q,\partial\Omega_{U_k})\).
Take \(q\) with \(d=d(q)>0\) smaller than the chart radius.
At a nearest boundary point \(p\), the vector \(q-p\) is normal
to the graph and points inward since the open segment from \(p\)
to \(q\) lies in the domain.
Rescale about \(p\) by \(2d\), so \(q\) becomes \(\nu_{\rm in}(p)/2\).
The flat blow-up estimate gives \(H^1(B_1)\) convergence to
\(P_{\nu_{\rm in}(p)}\) uniformly in \(k,p\) after restoring the
fixed chart radius.
The rescalings belong to \(QM(B_1)\), so
\cite[Lemma~58]{LN2026} gives a uniform \(H^2\) bound on
\(B_{3/4}\), and interpolation gives uniform convergence on this ball.
The model has value \(1/8\) at \(\nu_{\rm in}(p)/2\). Thus for
small enough \(d\) the rescaled field has a uniform positive lower
bound there. Scaling back gives \(U_k(q)\ge c d^2\) in a fixed
inner collar.

For the rest of the support, choose \(\delta_k\to0\) with
\(\Omega_{U_k}\subset B_{1+\delta_k}\). Comparison with the exterior
of this disk gives \(d(q)\le1+\delta_k-|q|\).
At points with \(d(q)\ge d_0>0\) the bound gives
\(|q|\le 1-d_0/2\) for large \(k\), and uniform convergence gives
positivity there.
\end{proof}

\subsection{Plate and buckling inequalities in the support class}
\label{sec:support-rigidity-input}

Recall that \(I_0(u)=\|u\|_2^2\), \(I_1(u)=\|\nabla u\|_2^2\) and
\(I_2(u)=\|\Delta u\|_2^2\) on \(\mathbb R^2\).
For a bounded open planar set, the square of \(\Gamma_{2,2}\) in
\cite[Theorem~1 and Section~7.2]{BL2026} is the first clamped-plate
eigenvalue. Here the clamped space is the closure of \(C_c^\infty(\Omega)\)
in \(H^2(\Omega)\). Taking \(p=q=2\) in their inequality gives the sharp
Rayleigh bound, with equality only for an open disk of positive area.
For buckling, Tang and Zhang~\cite[Corollary~1.3]{TZ2026} and Dai,
Sun and Zhang~\cite[Corollary~1.2]{DSZ2026} give
\[
 |\Omega|\inf_{0\ne u\in H_0^2(\Omega)}
 \frac{I_2(u)}{I_1(u)}\ge \pi j_{1,1}^2
\]
for open planar sets of finite positive area. In the equality case
of \cite[Corollary~1.2]{DSZ2026}, the exceptional set has zero
\(C_{2,2}\) capacity. In the plane every singleton has positive
\(C_{2,2}\) capacity, since point evaluation is bounded on
\(H^2(\R^2)\) by Sobolev embedding. Thus the exceptional set is empty,
and equality in either result forces an open disk.

\begin{lemma}[Sharp inequalities and equality for finite support]
\label{lem:support-plate-buckling}
For \(s\in\{0,1\}\) and \(A>0\), the infimum of \(I_2/I_s\) over
nonzero real \(H^2(\mathbb R^2)\) functions with
\(|\{u\ne0\}|\le A\) is the first plate eigenvalue for \(s=0\) and the
first buckling eigenvalue for \(s=1\), in each case on the area-\(A\) disk.
Each equality state is the zero extension of a first mode on a
translated disk of area \(A\).
For the plate inequality this equality statement also holds for
complex states. A minimising sequence normalised by \(I_s=1\) has a subsequence
converging strongly in \(H^2\) after translations.
\end{lemma}

\begin{proof}
Let \(b\) be the functional infimum and set \(p=2-s\).
The support Poincaré bound \(I_0\le C A I_1\) follows, for example,
by applying \(\|\widehat u\|_\infty\le\sqrt A\,\|u\|_2/(2\pi)\)
on a frequency ball of area \(2\pi^2/A\) and bounding the mass
outside by \(I_1\). Together with \(I_1^2\le I_0I_2\) it gives
\(b>0\). A disk test function gives finiteness.
Normalise a minimising sequence by \(I_s(u_k)=1\).
The sequence is bounded in \(H^2\). Its \(L^2\) norm is bounded
below by normalisation for \(s=0\) and by \(I_0\ge1/I_2\)
for \(s=1\). The form \(Q=I_2-bI_s\) is
nonnegative on the support class and \(Q(u_k)\to0\).
Lemma~\ref{lem:common-support-compactness} gives a nonzero limit
with \(Q(u)=0\). Its support area is \(A\), since otherwise
dilating to area \(A\) would strictly improve \(I_2/I_s\).
The same lemma now gives strong \(H^2\) convergence.

Let \(u\) be a real attainer. For \(v=u+h\) with
\(h\in H_0^2(B_r(x))\) and bounded \(I_2(h)\), set \(a=|\{v\ne0\}|\).
Scaling \(v\) to area \(A\) gives
\(I_2(v)\ge b(A/a)^p I_s(v)\), while \(|a-A|\le\pi r^2\).
Hence \(Q(v)\ge-Cr^2\) uniformly in the centre for small \(r\).
Set \(f=bu\) for \(s=0\) and \(f=-b\Delta u\) for \(s=1\).
Then \(f\in L^2\) and
\[
 2[J_f(v)-J_f(u)]=Q(v)-Q(u)+b I_s(h),\qquad
 J_f(w)=\tfrac12 I_2(w)-\int fw .
\]
We apply \cite[Definition~16 and Theorem~20]{Leylekian} with
dimension and derivative order both equal to two to obtain
\(u\in C^{1,\vartheta}\) for \(0<\vartheta<1\).
Both \(u\) and \(\nabla u\) vanish off \(\Omega_u\), so the
clamped-space characterisation of \cite[Eq.~(8) and Lemma~10]{Leylekian}
gives \(u\in H_0^2(\Omega_u)\). This open set has area \(A\).

We need \(\Omega_u\) to be bounded to apply plate rigidity.
For this we use a local comparison with a volume penalty.
Set \(\Lambda=p I_2(u)/A\) and \(F(a)=I_2(u)[1-(A/a)^p]\).
For a local replacement with energy
\(I_2(v)+\Lambda a\le I_2(u)+\Lambda A\), the moment \(I_2(v)\)
is bounded. The support Poincaré estimate bounds \(I_0(v)\), since
\(a\le A+\pi r^2\), and integration by parts gives
\(\left|I_s(v)-I_s(u)\right|\le C\|v-u\|_2\).
The scaled inequality and \(F(a)\le F'(A)(a-A)=\Lambda(a-A)\)
then yield
\[
 I_2(u)+\Lambda A\le I_2(v)+\Lambda a+C\|v-u\|_2.
\]
Competitors of higher energy already satisfy this comparison.
Normalise and rescale at one fixed sufficiently small radius.
By \cite[Lemma~60]{LN2026}, a ball of that radius centred at a support
point contains a uniformly positive amount of \(H^1\) mass.
An unbounded support would give infinitely many disjoint such balls,
contrary to \(u\in H^1\).

The first eigenvalue on \(\Omega_u\) is \(b\), since \(Q\ge0\)
for every clamped state there with equality at \(u\).
The area inequality bounds \(b\) from below and the disk trial
bounds it from above. Equality in the area inequality forces
\(\Omega_u\) to be a disk.
For buckling, regular angular solutions are combinations of
\(J_m(j_{1,1}r)\) and \(r^m\) on the unit disk. The two clamped
conditions impose \(J_{m+1}(j_{1,1})=0\). Order monotonicity
therefore leaves only \(m=0\). The radial mode is a multiple of
\(J_0(j_{1,1}r)-J_0(j_{1,1})\), which is strictly positive for \(r<1\)
since \(J_0'=-J_1<0\) on \((0,j_{1,1})\).
For a complex plate attainer, additivity of the quadratic form
shows that each nonzero real component attains the real bound.
Each mode is analytic and nonzero almost everywhere on its disk
of area \(A\). The two disks must coincide because the union of the
two nonzero sets has area at most \(A\).

The same compactness argument applies to complex plate sequences,
since the scaling and the support constraint also give full area
for their nonzero limits.
\end{proof}

\begin{lemma}[Functional Faber--Krahn equality]
\label{lem:functional-fk-rigidity}
Suppose \(F\in H^1(\mathbb R^2)\) is nonnegative with
\(0<|\{F>0\}|<\infty\). If \(I_1(F)=\pi\alpha I_0(F)/|\{F>0\}|\),
then \(\{F>0\}\) agrees with a disk up to a null set.
\end{lemma}

\begin{proof}
Equality in the P\'olya--Szeg\H{o} inequality and the disk Rayleigh
quotient identify the symmetric decreasing rearrangement \(F^*\)
as a first Dirichlet mode of the disk of area \(|\{F>0\}|\).
Set \(\mu(t)=|\{F>t\}|\).
The disk profile is smooth and strictly decreasing in the
interior, so \(-\mu'(t)>0\) for
\(0<t<\operatorname*{ess\,sup}F\).
The finite support measure and level-set locality give \(F\in W^{1,1}\).
At almost every positive level, coarea bounds the integral of
\(1/|\nabla F|\) on the reduced boundary by \(-\mu'(t)\).
Coarea and Cauchy--Schwarz then give
\[
 \int|\nabla F|^2\ \ge\
 \int_0^{\operatorname*{ess\,sup}F}
       \frac{P(\{F>t\})^2}{-\mu'(t)}\,dt
 \ \ge\ \int|\nabla F^*|^2 ,
\]
where \(P\) is perimeter and the second inequality is isoperimetry
at each level. The inequalities are equalities for this \(F\).
Thus almost every positive superlevel set agrees with a disk up
to a null set. Take a sequence of these levels decreasing to zero.
Nesting up to null sets implies nesting of the open disks. Their
radii increase to the radius for area \(|\{F>0\}|\), and their
centres converge since the distance between two centres is at
most the difference of the radii. The union agrees with the
limiting disk up to a null set.
\end{proof}

\section{The nonnegative calibration above resonance}
\label{app:finite-large-calibration}

For \(n>N\), we compare a one-signed real eigenfield with the disk
by relating its pencil form to a Dirichlet Rayleigh quotient.
We adapt the calibration of Tang and Zhang~\cite{TZ2026}. The
Robin parameter stays in a finite interval even as the contrast
tends to infinity, so the sign checks take place on a compact
rectangle.

\begin{proposition}\label{prop:large-positive-comparison}
Let $n>N$, let $\Omega\subset\R^2$ be open with finite positive area,
and suppose that a nonzero one-signed real field
$u\in H_0^2(\Omega)$ satisfies the transmission pencil at a real
nonzero eigenvalue $\tau$. Then
\begin{equation}\label{eq:all-positive-comparison}
 \tau\ge
 \frac{\ell(n)}{\alpha}
       \lambda_1^D(\Omega)
 \ge \frac{\pi}{|\Omega|}\ell(n).
\end{equation}
Here \(\ell(n)\) is the radial disk value from Lemma~\ref{dh:disk-root},
and \(\lambda_1^D(\Omega)\) is the Dirichlet Rayleigh infimum, also
for unbounded \(\Omega\) of finite area.
Equality in the area bound for $\tau$ is attained only by open disks.
For the support version, let \(U\in H^2(\mathbb R^2)\) be nonnegative and
nonzero, with \(S=|\{U\ne0\}|<\infty\). If its scalar pencil
form vanishes at a real \(\tau>0\), then
\[
  \tau\ge \frac{\pi}{S}\ell(n).
\]
In the equality case, \(U\) is a positive multiple of the radial
disk state dilated to area \(S\) and translated.
\end{proposition}

\subsection{A regular parameter for the whole radial branch}

Set \(E(z)=J_0(\sqrt z)+\sqrt zJ_1(\sqrt z)\).
For \(\eta\in[0,1]\), let \(\lambda(\eta)\in[0,\alpha]\)
and \(\mu(\eta)\in[\beta,\zeta]\) be the two branches of the Robin
equation
\[
 (1-\eta)J_0(\sqrt z)-\eta\sqrt zJ_1(\sqrt z)=0 .
\]
The radial logarithmic derivative in Remark~\ref{dh:contrast}
gives both branches. As \(\eta\) increases from zero to one,
\(\lambda\) goes from \(\alpha\) to \(0\) and \(\mu\) from
\(\zeta\) to \(\beta\). The endpoint roots are simple in \(z\), including
\(z=0\) at \(\eta=1\) since \(\sqrt z J_1(\sqrt z)=z/2+O(z^2)\).
The implicit function theorem therefore gives analyticity there.
In the interior each branch \(x\) satisfies
\[
 x_\eta=-\frac{2x}{(1-\eta)^2+x\eta^2},
\]
and therefore
\[
 \frac{\dd}{\dd\eta}\log\frac{\mu}{\lambda}
 =\frac{2(\mu-\lambda)\eta^2}
 {[(1-\eta)^2+\lambda\eta^2][(1-\eta)^2+\mu\eta^2]}>0.
\]
Thus \(n=\mu/\lambda\) runs through \((N,\infty)\) exactly once,
with \(\lambda=\ell(n)\). The two Bessel factors have the same
logarithmic derivative $\kappa=1-1/\eta$. The profile
\begin{equation}\label{eq:all-profile}
 \bar u(r)=\frac1{\mu-\lambda}
 \left\{\frac{J_0(\sqrt\lambda r)}{E(\lambda)}
       -\frac{J_0(\sqrt\mu r)}{E(\mu)}\right\}
\end{equation}
is jointly analytic up to $\eta=0,1$ and satisfies
\[
 \bar u(1)=\bar u'(1)=0,\qquad
 \bar u''(1)=\eta,\qquad \bar u'''(1)=-1,
\]
\[
 \Delta^2\bar u+c\Delta\bar u+d\bar u=0,
 \qquad c=\lambda+\mu,\quad d=\lambda\mu.
\]
For \(0<\eta<1\), the equality \(\eta/J_0(\sqrt x)=1/E(x)\)
on the Robin curve gives \(\bar u=\eta u_{\mathrm{rad}}\), where
\(u_{\mathrm{rad}}\) is the profile in \eqref{dh:radial-profile} with
unit second derivative at the boundary. The bounds on \(E(\lambda)\)
and \(E(\mu)\) below justify the analytic extension of \(\bar u\) to
both endpoints.

The interval estimates in Section~3.1 of the \CompSupplement{} give
\[
 E(\lambda)>\tfrac12,\qquad E(\mu)<-\tfrac14,
 \qquad \mu-\lambda>8,\qquad \sqrt\mu<6.
\]
The same estimates give \(\sqrt\alpha J_1(\sqrt\alpha)>1\).
These bounds and the integral representation of \(J_0\) give, for
every integer \(j\ge0\),
\begin{equation}\label{eq:all-uniform-derivatives}
 |\bar u^{(j)}(r)|\le6^j,\qquad
 |\phi^{(j)}(r)|\le3^j,
 \qquad
 \phi(r)=\frac{J_0(\sqrt\alpha r)}{\sqrt\alpha J_1(\sqrt\alpha)}.
\end{equation}
The bound for \(\bar u\) is for the combined profile
\eqref{eq:all-profile}. Both profiles enter the interval
enclosures in Section~3.3 of the \CompSupplement.

\subsection{The calibration and its exact identities}

For $0<r<1$ define
\begin{gather*}
 p=-\bar u',\quad A=-p'/p,\quad C=-1/r,\quad
 t=\bar u/p,\quad T=tA-1,\\
 H(r)=\int_0^r s\bar u(s)\dd s,\quad R=-dH/(rp),\\
 f=\eta\phi/p,\quad w=\eta\phi'/p,\quad
 z=(w+Af)/T,\quad g=f-tz,\quad a=1-g^2,\\
 G=r^2\{w^2-Cfw+\alpha f^2-A_r-(1+Ct)R+dt^2\},\\
 b=-tR-A-GC-fw,\quad D=2G-tG_r/T.
\end{gather*}
Subscripts \(r\) denote radial differentiation. Fix \(0<\eta<1\).
By the sign \(T<0\) in \eqref{eq:all-PSD}, proved below, \(t\)
decreases strictly. The centre and boundary expansions give
\(t\to\infty\) as \(r\downarrow0\) and \(t\to0\) as \(r\uparrow1\).
We can therefore regard the coefficients as functions of \(t\)
and use subscripts \(t\) for differentiation in that variable.
This lets us evaluate the disk coefficients at \(t=U/|\nabla U|\)
for a general field where \(U>0\) and \(|\nabla U|>0\).
The radial equations are
\begin{gather*}
 A_r=R+A^2+AC+c-C^2,\quad C_r=C^2,\quad t_r=T,\quad
 R_r=(A+C)R-dt,\\
 f_r=w+Af,\qquad w_r=(A+C)w-\alpha f.
\end{gather*}
Substituting these radial equations gives
\begin{align}
 G_r&=(2A-C)G+2C-A-tR-fw=b+2AG+2C,\nonumber\\
 b&=-G_t-DA-2C,\nonumber\\
 -2b+tb_t-2aA-DC&=-2zg,\label{eq:all-identities}\\
 aA^2+C^2+DAC-b_t&=-c+dt^2-z^2+\alpha f^2.\nonumber
\end{align}
The square completion uses the inequalities
\begin{equation}\label{eq:all-PSD}
 \bar u,p,\phi>0,\qquad T<0,\qquad
 a>0,\qquad 4a-D^2>0\qquad(0<r<1).
\end{equation}

\subsection{Certified signs for the calibration}

The first Dirichlet profile \(\phi\) is positive for \(r<1\).
We check the other signs in \eqref{eq:all-PSD} with the rational
interval estimates in Section~3.3 of the \CompSupplement.
At the centre we use \(v=r^2\), \(V(v)=\bar u(r)\) and \(T_0=vT\).
The estimates give \(V,-V',-T_0>0\), \(a>87/1000\) and
\(4a-D^2>3/10000\). At the boundary we use \(s=1-r\) and factor
\(\bar u=s^2U_{\partial}\), \(p=sP_{\partial}\) and
\(\phi=sF_{\partial}\), and set
\(Z=P_{\partial}^2-U_{\partial}(P_{\partial}+s\partial_s P_{\partial})
=-P_{\partial}^2T\).
In each boundary chart we remove the vanishing factors before
checking positivity.

\begin{center}
\begin{tabular}{@{}lccr@{}}
\toprule
Chart & Certified signs & Degree & Rectangles\\
\midrule
\(0\le v\le9/16,\ 0\le\eta\le1\) & Centre bounds above & 30 & 27167\\
\(s=\eta x,\ 0\le x\le1,\ 0\le\eta\le1/4\)
    & \(a/x^2,\ (4a-D^2)/x^2>0\) & 48 & 433\\
\(0\le s\le1/4,\ 1/4\le\eta\le1\)
    & \(a/s^2,\ (4a-D^2)/s^2>0\) & 38 & 1574\\
\(0\le s\le1/4,\ 1/16\le\eta\le1/4\)
    & \(a/s^2,\ (4a-D^2)/s^2>0\) & 38 & 773\\
\(0\le s\le1/4,\ \eta=s\delta\le1/16,\ 0\le\delta\le1\)
    & \(a,\ 4a-D^2>0\) & 38 & 2073\\
\bottomrule
\end{tabular}
\end{center}

The centre and boundary charts meet at \(r=3/4\).
The charts \(s=\eta x\) and \(\eta=s\delta\) resolve the corner
\((\eta,s)=(0,0)\). At chart edges we test the limits of the
quotients. The regular boundary charts cover a further 68
rectangles from the last partition. For rectangles crossing
\(\eta=1/16\), we enclose the Robin roots for \(\eta\le1/16\)
and use the regular charts for the rest. The closed charts
therefore cover \([0,1]\times[0,1]\) in \((\eta,r)\), giving
\eqref{eq:all-PSD} for \(0<\eta<1,\ 0<r<1\).

\subsection{Integration, approximation, and comparison}

\begin{proof}[Proof of Proposition~\ref{prop:large-positive-comparison}]
Testing the pencil with its eigenfield gives $\tau>0$.
Choose the sign so that the field is nonnegative.
Fix a nonnegative \(U\in C_c^\infty(\R^2)\) and set \(P=|\nabla U|\).
Where \(P>0\), choose an orthonormal frame with first vector
\(\nabla U/P\) and denote the Hessian in this frame by
\(\left(\begin{smallmatrix}X&Z_h\\Z_h&Y\end{smallmatrix}\right)\).
Set \(t=U/P\) and
\[
 F_U=Pf(t),\qquad
 \mathcal F=-b(t)P\nabla U+(1-G(t))\cof(D^2U)\nabla U.
\]
The chain rule and the two-dimensional cofactor identity give
\begin{align*}
 |\nabla F_U|^2&=g^2(X^2+Z_h^2)+2zgPX+z^2P^2,\\
 \operatorname{div}(bP\nabla U)
   &=b_tP^2+(2b-tb_t)PX+bPY,\\
 \operatorname{div}((1-G)\cof(D^2U)\nabla U)
   &=(2-D)(XY-Z_h^2)-G_tPY.
\end{align*}
Substituting \eqref{eq:all-identities} gives
\begin{equation}\label{eq:positive-square}
 \begin{split}
 &(\Delta U)^2-cP^2+dU^2-(|\nabla F_U|^2-\alpha F_U^2)\\
 &\quad=a(X-AP)^2+(Y-CP)^2+D(X-AP)(Y-CP)\\
 &\qquad\quad+(2-g^2-D)Z_h^2+\operatorname{div}\mathcal F .
 \end{split}
\end{equation}
The signs in \eqref{eq:all-PSD} make the quadratic form in
\(X-AP\) and \(Y-CP\) positive definite, and
$2-g^2-D=1+a-D\ge(1-\sqrt a)^2\ge0$.

To integrate this identity, we need to control the flux where
\(\nabla U=0\).
Fix \(0<\eta<1\). At the boundary, with \(s=1-r\), the clamped
data give \(p=\eta s+s^2/2+O(s^3)\) and \(t=s/2+O(s^2)\).
Integrating the radial equation gives \(dH(1)=1-\eta\).
The boundary factorisation of \(G\) in Section~3.3 of the
\CompSupplement{} gives \(G=O(s)\). Also \(f=1+\kappa s/2+O(s^2)\).
The simple poles
in \(-A-fw\) cancel, and
\[
 -tR-A-fw=\frac{1-\eta}{2\eta}
           +1-\frac1\eta+\frac\kappa2+O(s)=\kappa+O(s).
\]
Thus \(f,G,b\) are analytic at \(t=0\), with values \(1,0,\kappa\).
At the centre, \(p/r\) is analytic in \(r^2\) and has a positive
limit by the bound on \(-V'\). The variables \(rt\) and \(rf\)
are analytic in \(r^2\), with positive limits. The expression
for \(G\) is analytic in \(r^2\), as is \(rb\). Consequently
\[
 f(t)=c_f t+O(t^{-1}),\qquad
 G(t)=G_\infty+O(t^{-2}),\qquad b(t)=c_b t+O(t^{-1}),
\]
with termwise differentiated expansions at infinity.
The homogeneous maps
\begin{align*}
 \mathcal H(s,p)&=|p|f(|s|/|p|),&
 \mathcal B(s,p)&=|p|b(|s|/|p|),\\
 \mathcal T(s,p)&=(1-G(|s|/|p|))p
\end{align*}
are globally Lipschitz for scalar \(s\) and vector \(p\), with
their continuous limits at \(p=0\). The expansions bound
\(f'\), \(f-tf'\), \(b'\), \(b-tb'\), \(G\), \(G'\) and \(tG'\).
These quantities bound the first derivatives of the maps where
\(s,p\ne0\), and continuity across \(s=0\) and \(p=0\) gives the
global bounds. Thus \(F_U=\mathcal H(U,\nabla U)\) is defined on
the critical set too. The flux \(\mathcal F\) is locally Lipschitz
and compactly supported, so its divergence integrates to zero.
The first and second derivatives vanish almost everywhere on
\(\{U=0\}\). On \(\{U>0,\nabla U=0\}\), apply locality to each gradient
component to get \(D^2U=0\) almost everywhere. The flux vanishes
there, so its divergence vanishes almost everywhere by locality.
Since \(F_U=c_fU\) on this set, \(\nabla F_U=0\) almost everywhere
there as well. The left-hand side of the square completion therefore
contributes \((d+\alpha c_f^2)U^2\ge0\) on the positive critical set.
Integrate using the pointwise identity at \(\nabla U\ne0\) to obtain
\begin{equation}\label{eq:large-positive-calibration}
 I_2(U)-cI_1(U)+dI_0(U)
 \ge I_1(F_U)-\alpha I_0(F_U)\qquad(U\ge0).
\end{equation}

For a nonnegative \(U\in H^2(\R^2)\), approximate in \(H^2\) by
using nonnegative cutoffs and then convolving with a nonnegative
mollifier. The Lipschitz bound on \(\mathcal H\) gives convergence
of the transforms to \(F_U\) in \(L^2\) and a uniform \(H^1\)
bound. Weak lower semicontinuity gives
\eqref{eq:large-positive-calibration} for \(U\).
For \(U\in H_0^2(\Omega)\) we apply the same transform to its zero
extension. To obtain the boundary condition on \(F_U\), approximate
\(U\) in \(H^2\) by smooth fields compactly supported in \(\Omega\).
The absolute value in \(\mathcal H\) permits signed approximants.
Their transforms lie in \(H_0^1(\Omega)\), so weak closure gives
\(\mathcal H(U,\nabla U)\in H_0^1(\Omega)\).
For a nonnegative \(H^2(\R^2)\) field, \(\nabla U=0\) almost everywhere
on \(\{U=0\}\). On \(\{U>0\}\) the transform is positive since
\(f>0\) and \(c_f=\eta\phi(0)/\bar u(0)>0\). Thus \(F_U\) and \(U\)
have the same nonzero set up to a null set.
If \(S=|\{U\ne0\}|<\infty\), the functional Faber--Krahn inequality
gives $I_1(F_U)\ge(\pi\alpha/S)I_0(F_U)$.

Let \(\ell=\ell(n)\). For the support version, take
\(s=\sqrt{\tau/\ell}\) and define \(V(x)=U(x/s)\).
The scaled scalar form vanishes at \(\ell\), and
\(|\{V\ne0\}|=s^2 S\). Therefore
\[
  0\ge I_1(F_V)-\alpha I_0(F_V)
     \ge \alpha\left(\frac{\pi}{s^2 S}-1\right)I_0(F_V).
\]
Since \(F_V\ne0\), this implies \(s^2 S\ge\pi\).
At equality, \(F_V\) attains the functional Faber--Krahn bound.
By Lemma~\ref{lem:functional-fk-rigidity}, its nonzero set agrees
with a unit disk up to null sets. The same holds for \(V\),
which lies in the clamped space of that disk by the zero-extension
characterisation for smooth domains. By Lemma~\ref{dh:disk-root},
the form at \(\ell\) is nonnegative and has a simple radial kernel.
Polarising at \(V\) identifies it with the radial mode up to a
scalar. Undoing the dilation gives the equality case.

To prove the Dirichlet comparison, suppose a one-signed real
eigenfield on $\Omega$ has $\tau<\ell\lambda_1^D(\Omega)/\alpha$.
Dilation by \(\sqrt{\tau/\ell}\) gives an eigenfield at \(\ell\)
on a domain whose first Dirichlet eigenvalue exceeds $\alpha$.
This contradicts \eqref{eq:large-positive-calibration}, since the
left-hand side vanishes and the right-hand side is strictly
positive. Faber--Krahn then gives the area comparison in
\eqref{eq:all-positive-comparison}.
At equality in the area comparison, the support bound forces
\(|\{u\ne0\}|=|\Omega|\). The support equality case identifies the
continuous zero extension with the signed radial disk profile, whose
nonzero set is that entire open disk. Since the extension vanishes
on \(\Omega^c\), the disk is contained in \(\Omega\). Openness and
equality of areas give equality of sets. The radial profile attains
the area bound on every disk.
\end{proof}

\section*{Computational material}
The exact inputs, interval enclosures and verification code are available
in the tagged companion release~\cite{CompRelease2026}.
The \CompSupplement{} gives the trial coefficients and the details
of the determinant, Hessian and radial sign estimates. The
\CompFile{checker-map.md}{certificate index} identifies
the calculation for each estimate. The
\href{\CompRepo/tree/\CompTag/figures}{plotting data} give the boundaries
in Figure~\ref{fig:candidate}.

\section*{AI declaration}

We used AI tools (ChatGPT 6 and Codex) for parts of this paper. For the endpoint cone bounds, they helped us track the Bessel-series tails after cancelling the cubic factor in the radial determinant. In the stability proof near resonance, they helped us bound the coupling to the first angular modes in the Schur complement and control the remainder after division by a spectral derivative that vanishes quadratically on the resonance scale. For the radial calibration, they helped us work through the two scalings near the boundary and develop the interval sign checks after factoring out the zeros. They also helped develop and test the exact-arithmetic code for the trial on \(\Omega_{12}\). We take responsibility for the proofs and computations.

\end{document}